\documentclass[prl,aps,twocolumn,preprintnumbers, showpacs, nofootinbib,superscriptaddress,notitlepage]{revtex4-1}
\usepackage{hyperref}
\usepackage{graphicx}
\usepackage{amsmath}
\usepackage{bm}
\usepackage{amssymb}
\usepackage{slashed}
\usepackage{amsfonts}
\usepackage{xcolor}
\usepackage{multirow}
\usepackage{array}
\usepackage{mwe}
\usepackage{mathrsfs}
\usepackage{comment}
\usepackage{placeins}

\begin{document}

\title{Lattice QCD Determination of Isovector Nucleon Unpolarized TMDPDF and Its EIC Lepton-Jet Signatures}

\author{Jin-Xin Tan}
\affiliation{State Key Laboratory of Dark Matter Physics, Key Laboratory for Particle Astrophysics and Cosmology (MOE), Shanghai Key Laboratory for Particle Physics and Cosmology, School of Physics and Astronomy, Shanghai Jiao Tong University, Shanghai 200240, China}
\affiliation{Tsung-Dao Lee Institute, Shanghai Jiao Tong University, Shanghai 201210, China}

\author{Zhi-Chao Gong}
\affiliation{State Key Laboratory of Dark Matter Physics, Key Laboratory for Particle Astrophysics and Cosmology (MOE), Shanghai Key Laboratory for Particle Physics and Cosmology, School of Physics and Astronomy, Shanghai Jiao Tong University, Shanghai 200240, China}
\affiliation{Tsung-Dao Lee Institute, Shanghai Jiao Tong University, Shanghai 201210, China}

\author{Jun Hua}
\affiliation{State Key Laboratory of Nuclear Physics and Technology, Institute of Quantum Matter, South China Normal University, Guangzhou 510006, China}
\affiliation{Guangdong Basic Research Center of Excellence for Structure and Fundamental Interactions of Matter, Guangdong Provincial Key Laboratory of Nuclear Science, Guangzhou 510006, China}

\author{Xiangdong Ji}
\affiliation{Tsung-Dao Lee Institute and School of Physics and Astronomy, Shanghai Jiao Tong Unviersity, Shanghai 200240, China}

\author{Zheyuan Peng}
\affiliation{State Key Laboratory of Dark Matter Physics, Key Laboratory for Particle Astrophysics and Cosmology (MOE), Shanghai Key Laboratory for Particle Physics and Cosmology, School of Physics and Astronomy, Shanghai Jiao Tong University, Shanghai 200240, China}

\author{Andreas Sch\"afer}
\affiliation{Institut f\"ur Theoretische Physik, Universit\"at Regensburg, D-93040 Regensburg, Germany}

\author{Han-Zhang Wang}
\affiliation{State Key Laboratory of Dark Matter Physics, Key Laboratory for Particle Astrophysics and Cosmology (MOE), Shanghai Key Laboratory for Particle Physics and Cosmology, School of Physics and Astronomy, Shanghai Jiao Tong University, Shanghai 200240, China}
\affiliation{Zhiyuan College, Shanghai Jiao Tong University, Shanghai 200240, China}

\author{Wei Wang}
\email{Corresponding author: wei.wang@sjtu.edu.cn}
\affiliation{State Key Laboratory of Dark Matter Physics, Key Laboratory for Particle Astrophysics and Cosmology (MOE), Shanghai Key Laboratory for Particle Physics and Cosmology, School of Physics and Astronomy, Shanghai Jiao Tong University, Shanghai 200240, China}
\affiliation{Southern Center for Nuclear-Science Theory (SCNT), Institute of Modern Physics, Chinese Academy of Sciences, Huizhou 516000, Guangdong Province, China}

\author{Jun Zeng}
\affiliation{College of Physics and Electronic Engineering, Hainan Normal University, Haikou 571158, Hainan, China}
\affiliation{State Key Laboratory of Dark Matter Physics, Key Laboratory for Particle Astrophysics and Cosmology (MOE), Shanghai Key Laboratory for Particle Physics and Cosmology, School of Physics and Astronomy, Shanghai Jiao Tong University, Shanghai 200240, China}

\author{Jian-Hui Zhang}
\affiliation{School of Science and Engineering, The Chinese University of Hong Kong, Shenzhen 518172, China}

\author{Jia-Lu Zhang}
\affiliation{Tsung-Dao Lee Institute, Shanghai Jiao Tong University, Shanghai 201210, China}

\author{Qi-An Zhang}
\email{Corresponding author: zhangqa@buaa.edu.cn}
\affiliation{School of Physics, Beihang University, Beijing 102206, China}

\begin{abstract}
We present a systematic lattice-QCD determination of the isovector unpolarized quark and antiquark TMDPDFs of the nucleon. Using five $N_f=2+1$ ensembles, including a physical-pion-mass ensemble, with three lattice spacings and nucleon momenta up to $3.0~{\rm GeV}$, we perform a joint extrapolation to the continuum, physical-pion-mass, and infinite-momentum limits. The resulting quark TMDPDF provides first-principles constraints up to $b_\perp\simeq1~{\rm fm}$, where substantial differences remain among phenomenological extractions. We identify the proton--neutron difference in laboratory-frame winner-take-all lepton--jet production at the future Electron--Ion Collider (EIC) as a particularly clean and sensitive channel for testing these differences. We predict both the absolute angular spectrum and the normalized distribution using the lattice-determined TMDPDFs and those from phenomenological extractions as nonperturbative inputs. The resulting predictions exhibit distinguishable differences that can be tested by future EIC measurements. These observables probe complementary aspects of the isovector transverse structure, providing a direct experimental test of competing TMDPDF determinations and an important benchmark for first-principles QCD calculations.
\end{abstract}

\maketitle

\textit{Introduction.}--
Understanding how quarks and antiquarks are distributed in longitudinal and transverse momentum is essential for a three-dimensional picture of the nucleon's partonic structure. This information is encoded in transverse-momentum-dependent parton distributions (TMDPDFs)~\cite{Collins:1984kg,Collins:2002kn,Bacchetta:2006tn,Collins:2011zzd,Boussarie:2023izj}, whose determination is an important part of the nucleon imaging program at the future Electron--Ion Collider (EIC)~\cite{Accardi:2012qut,AbdulKhalek:2021gbh}. At present, global analyses of scattering data have made substantial progress in extracting these distributions~\cite{Moos:2023yfa,Moos:2025sal,Bacchetta:2024qre,Bacchetta:2025ara,JAMCollaborationTMDAnalysisGroup:2025mss}, but their nonperturbative transverse dependence remains less well constrained, particularly at large transverse separations $b_\perp$, where different extractions yield noticeably different results.

Jet production in semi-inclusive deep-inelastic scattering (SIDIS) provides a way to probe the TMDPDFs of the incoming nucleon with reduced sensitivity to final-state nonperturbative effects. For jets defined with a recoil-free winner-take-all (WTA) axis, the nonperturbative TMD fragmentation function appearing in conventional hadron SIDIS is replaced by a perturbatively calculable TMD jet function~\cite{Gutierrez-Reyes:2018qez,Gutierrez-Reyes:2019vbx,Fang:2023thw,Fang:2024auf}. In the isospin limit, the proton--neutron cross-section difference further isolates the charge-even isovector combination,
\begin{equation}
d\sigma_p-d\sigma_n\propto(e_u^2-e_d^2)
\left[f_1^{u-d}+f_1^{\bar u-\bar d}\right]\otimes J .
\label{eq:pn_intro}
\end{equation}
Both quark and antiquark distributions contribute with the same weight, making this difference a useful observable for testing lattice determinations of the isovector TMDPDFs at the EIC.

Physical TMDPDFs are defined through light-front correlations, whereas lattice QCD provides equal-time Euclidean matrix elements. Large-momentum effective theory (LaMET) connects them through factorization for boosted hadrons~\cite{Ji:2013dva,Ji:2014gla,Ji:2019ewn,Ji:2020ect,Ebert:2022fmh,Zhao:2023ptv,Lin:2026sxj}. Substantial progress has been made in determining the nonperturbative ingredients required for TMD calculations, particularly the Collins--Soper (CS) kernel and intrinsic soft function~\cite{Shanahan:2020zxr,LatticeParton:2020uhz,Schlemmer:2021aij,LatticePartonLPC:2022eev,Shu:2023cot,LatticePartonLPC:2023pdv,Avkhadiev:2023poz,Avkhadiev:2024mgd,Bollweg:2024zet,Bollweg:2025iol,Alexandrou:2025xci,Tan:2025ofx}. Recent lattice studies have also explored the unpolarized TMDPDFs of the nucleon and pion~\cite{LatticePartonCollaborationLPC:2022myp,Bollweg:2025iol}, the time-reversal-odd Boer--Mulders functions~\cite{LatticeParton:2024mxp,LatticeParton:2025eui}, the ratios of helicity to unpolarized nucleon TMDPDFs~\cite{Bollweg:2025ecn}, and the pion TMD wave function~\cite{LatticeParton:2023xdl}. Despite these advances, direct lattice determinations of TMD distributions remain preliminary, with incomplete control of lattice spacing, unphysical pion-mass, finite momentum effects and so on. A systematic treatment of these uncertainties is therefore needed to establish quantitatively reliable TMD distributions.

In this Letter, we present a systematic lattice QCD determination of the unpolarized isovector quark and antiquark TMDPDFs of the nucleon, $f_1^{u-d}$ and $f_1^{\bar u-\bar d}$. Using high-statistics calculations on five lattice ensembles, we perform a joint extrapolation to the continuum, physical-pion-mass, and infinite-momentum limits. We then use these distributions to predict the proton--neutron difference in laboratory-frame lepton--jet production at the EIC and compare the resulting angular spectra with predictions from global TMD analyses. With a recoil-free jet axis, this observable avoids nonperturbative fragmentation functions and isolates the charge-even isovector TMDPDFs, providing a particularly direct experimental test of their nonperturbative transverse structure. Future EIC measurements can thus confront lattice-QCD and phenomenological determinations within the same observable.

\textit{Theoretical framework.}--
We construct the unpolarized quasi-TMDPDF from the nucleon matrix element of a spatial staple-shaped quark bilinear~\cite{Hagler:2009mb,Musch:2010ka,LatticePartonCollaborationLPC:2022myp},
\begin{align}
\widetilde h_{\gamma^t}^{0}(z,b_\perp,P^z,L,a)
&=\langle P^z|\widetilde O_{\gamma^t}(z,b_\perp,L)|P^z\rangle,
\nonumber\\
\widetilde O_{\gamma^t}(z,b_\perp,L)
&=\bar\psi(z\hat n_z,\boldsymbol b_\perp)
\gamma^t U_{\sqsubset,L}\psi(0),
\end{align}
where $z$ and $b_\perp$ denote the longitudinal and transverse quark separations, respectively, $L$ is the staple length, and the staple-shaped gauge link $U_{\sqsubset,L}$ follows the convention of Ref.~\cite{LatticePartonCollaborationLPC:2022myp}.
After removing the linear divergence and pinch-pole singularity through Wilson-loop subtraction and renormalizing the remaining ultraviolet divergence in the $\overline{\rm MS}$ scheme~\cite{Ji:2017oey,Ji:2019ewn,Shanahan:2019zcq,Zhang:2022xuw,LatticePartonLPC:2021gpi}, we obtain the quasi-TMDPDF,
\begin{align}
\widetilde f_1(x,b_\perp,P^z,\mu)
&=\lim_{L\to \infty}\int\frac{dz\,P^z}{2\pi}e^{ixzP^z}\nonumber\\
&\quad\times
\frac{\widetilde h_{\gamma^t}^{0}(z,b_\perp,P^z,L,a)}
{\sqrt{Z_E(2L+z,b_\perp,a)}Z_O(1/a,\mu)} .
\label{eq:quasiTMD}
\end{align}
Here $Z_E$ denotes the Wilson-loop subtraction factor and $Z_O$ the remaining ultraviolet renormalization factor.

The physical TMDPDF is then obtained through the LaMET factorization relation~\cite{Ji:2019ewn,Ji:2020ect,Ebert:2022fmh},
\begin{align}
\widetilde f_1(x,b_\perp,&\mu,\zeta_z)
\sqrt{S_I(b_\perp,\mu)}
=H\left(\frac{\zeta_z}{\mu^2}\right)
e^{\frac12K(b_\perp,\mu)\ln(\zeta_z/\zeta)}
\nonumber\\
&\times f_1(x,b_\perp,\mu,\zeta)
+\mathcal O\left(
\frac{\Lambda_{\rm QCD}^2}{\zeta_z},
\frac{M^2}{(P^z)^2},
\frac{1}{b_\perp^2\zeta_z}
\right),
\label{eq:LaMETTMD}
\end{align}
where $\zeta_z=(2xP^z)^2$. We employ the NNLO hard coefficient $H$~\cite{delRio:2023pse,Ji:2023pba} and the nonperturbatively determined intrinsic soft function $S_I$ and CS kernel $K$~\cite{Tan:2025ofx,LPC:2026yzr}. The latter two are calculated on the same gauge ensembles with same quasi-TMD matrix elements, allowing their statistical correlations to be retained in the matching. The power corrections in Eq.~(\ref{eq:LaMETTMD}) restrict the extraction to an intermediate-$x$ region and motivate an explicit extrapolation of the residual finite-momentum dependence.

\textit{Lattice calculation.}--
We use five $N_f=2+1$ CLQCD ensembles~\cite{CLQCD:2023sdb,CLQCD:2024yyn}, spanning three lattice spacings $a=0.0689$--$0.1053~{\rm fm}$ and pion masses $m_\pi=136$--$303~{\rm MeV}$, including the physical point. The ensemble parameters are summarized in Table~\ref{tab:ensemble}. Three ensembles near $m_\pi\simeq300~{\rm MeV}$ allow us to constrain discretization effects, while three pion masses at the coarsest lattice spacing constrain the quark-mass dependence. Multiple nucleon momenta on each ensemble, reaching $P^z\simeq3.0~{\rm GeV}$, further allow us to study finite-momentum effects. Together, these ensembles provide the basis for a joint extrapolation to the continuum, physical-pion-mass, and infinite-momentum limits. In the calculation, we employ momentum smearing and HYP-smeared gauge links to improve the quality of the lattice signals~\cite{Bali:2016lva,Hasenfratz:2001hp,LatticeParton:2024zko,Han:2024fkr,Zhang:2025hyo,LPC:2026vyv,LPC:2026ffe,Reitinger:2026hta}.

\begin{table}[ht]
    \centering
    \renewcommand{\arraystretch}{1.5}
      \setlength{\tabcolsep}{0.6mm}
    \begin{tabular}{c c c c c}
        \hline\hline
        Ensemble & $a~\rm (fm)$   & $m_{\pi}$ (MeV)  &$P^z$ (GeV) & $N_{\mathrm{cfg}}\times N_{\mathrm{meas}}$ \\
         \hline
        C32P29  & 0.1053  & 292 & ~1.84, ~2.21, ~2.58  & $1000\times 4$ \\
        C32P23 & 0.1053 &228 & 1.84, ~2.21, ~2.58 &$1000\times4$\\
        C48P14 & 0.1053 &136 & 1.23, ~1.47, ~1.72 &$300\times8$\\       
        F32P30  & 0.0775  & 300  &2.00, ~2.50, ~3.00 & $1000\times 4$\\
        G36P29  & 0.0689  & 297  &2.00, ~2.50, ~3.00 & $500\times 8$\\
        \hline
    \end{tabular}
    \caption{Parameters of the lattice ensembles and the nucleon momenta used in this calculation. $N_{\mathrm{cfg}}$ and $N_{\mathrm{meas}}$ denote the numbers of gauge configurations and measurements per configuration, respectively.}
\label{tab:ensemble}
\end{table}

We extract the bare matrix elements from ratios of nucleon three- and two-point correlation functions, using simultaneous fits at multiple source--sink separations and operator insertion times to control excited-state contamination. For the time-reversal-even unpolarized channel, the two staple orientations are constrained to share a same ground-state matrix element, while their excited-state amplitudes are fitted independently.

After Wilson-loop subtraction and ultraviolet renormalization~\cite{LatticePartonCollaborationLPC:2022myp,Ji:2017oey,Zhang:2022xuw,Ishikawa:2017faj,Green:2017xeu,Shanahan:2019zcq,Ji:2021uvr,Su:2022fiu}, we reconstruct the large-$|z|$ behavior of the coordinate-space matrix elements using the asymptotic form before Fourier transforming to obtain the quasi-TMDPDFs~\cite{Ji:2020brr,Ji:2026vir}. This smooth continuation reduces artifacts associated with truncating the matrix elements at finite longitudinal separation. We shift the lower boundary of the long-distance fit window by $\pm a$ and repeat the continuation and subsequent extraction to estimate the associated systematic uncertainty. Details of the correlator analysis, renormalization, and long-distance extrapolation are given in the Supplemental Material, Secs.~\ref{sec:ground-state-fits}--\ref{sec:large-z-extrapolation}.

The resulting quasi-TMDPDFs are matched to the physical TMDPDFs at NNLO~\cite{delRio:2023pse,Ji:2023pba} using Eq.~(\ref{eq:LaMETTMD}). The positive- and negative-$x$ regions determine the quark and antiquark distributions, respectively, with $f_1^{\bar u-\bar d}(x,b_\perp)=-f_1^{u-d}(-x,b_\perp)$ for $x>0$.

\begin{figure}[ht]
    \centering
    \includegraphics[width=0.98\linewidth]{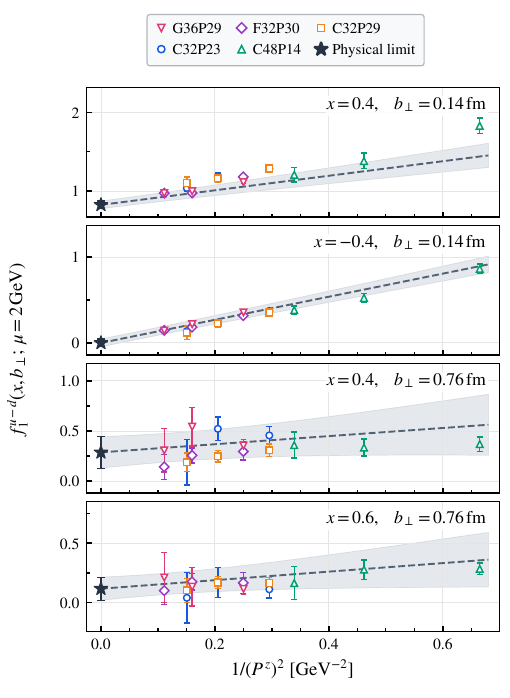}
    \caption{Joint extrapolation of the isovector unpolarized TMDPDF at four representative $(x,b_\perp)$ values. Symbols denote results from individual ensembles at their simulated lattice spacings and pion masses. Dashed curves and shaded bands show the joint fit as a function of $1/(P^z)^2$, with $a=0$ and $m_\pi=m_{\pi,\mathrm{phys}}$. Stars mark the extrapolated physical-limit results at $P^z\to\infty$. The negative-$x$ distribution is related to the antiquark TMDPDF by $f_1^{u-d}(-x,b_\perp)=-f_1^{\bar u-\bar d}(x,b_\perp)$ for $x>0$.}
\label{fig:physical_extrapolation}
\end{figure}

At each combination of $(x,b_\perp)$, we jointly extrapolate the matched TMDPDFs to the continuum, physical-pion-mass, and infinite-momentum limits using
\begin{align}
f_1^\chi(a,m_\pi,P^z)
&=f_{1,\rm phys}^\chi+\frac{A_\chi}{(P^z)^2}
+B_\chi a^2 \nonumber\\
&\quad+C_\chi(m_\pi^2-m_{\pi,\rm phys}^2),
\label{eq:physical_extrapolation}
\end{align}
where $\chi=u-d$ or $\bar u-\bar d$, respectively. All results are quoted at $\mu=2~{\rm GeV}$ and $\zeta=4~{\rm GeV}^2$. In this joint extrapolation, we find that the most pronounced dependence arises from variations in the nucleon momentum. We therefore illustrate the joint fit in Fig.~\ref{fig:physical_extrapolation} as a function of $1/(P^z)^2$, corresponding to the leading LaMET power correction. The lattice data are well described by this dependence over the simulated momentum range. At comparable momenta, results from ensembles with different lattice spacings and pion masses are generally consistent within uncertainties, indicating relatively mild discretization and pion-mass effects. 

We estimate the systematic uncertainties arising from both the joint physical extrapolation and the preceding lattice analysis. Discretization sensitivity is assessed by adding an $(aP^z)^2$ term to Eq.~(\ref{eq:physical_extrapolation}). We test the finite-momentum extrapolation by omitting the lowest momentum on each ensemble and by comparing with the largest-momentum results. Comparisons with the C48P14 and G36P29 results extrapolated to infinite momentum probe the combined sensitivity to lattice spacing, pion mass, and data selection. The long-distance reconstruction uncertainty is estimated by varying the lower fit boundary. The uncertainties of the intrinsic soft function $S_I$ and CS kernel $K$~\cite{Tan:2025ofx,LPC:2026yzr} are propagated through the LaMET matching using correlated bootstrap samples on each ensemble. Further details of the physical extrapolation and systematic uncertainty analysis are provided in the Supplemental Material, Secs.~\ref{sec:physical-limits} and~\ref{sec:Systematic-uncertainty}.

\begin{figure}[th]
\centering
\includegraphics[width=\linewidth]{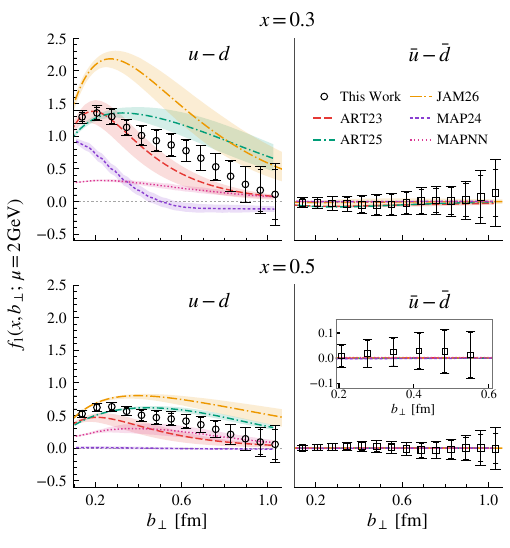}
\caption{Isovector quark (left panel) and antiquark (right panel) TMDPDFs at $x=0.30$ (upper) and $x=0.50$ (lower), with $\mu=2~{\rm GeV}$ and $\zeta=4~{\rm GeV}^2$. Black symbols denote the lattice results, with inner and outer error bars denoting statistical and total uncertainties, respectively. Colored curves show the ART23, ART25, JAM26, MAP24, and MAPNN global extractions~\cite{Moos:2023yfa,Moos:2025sal,JAMCollaborationTMDAnalysisGroup:2025mss,Bacchetta:2024qre,Bacchetta:2025ara}. The inset enlarges the antiquark distribution at $x=0.50$.}
\label{fig:unpol_pheno}
\end{figure}

\textit{Physical-limit TMDPDFs.}--
Combining both statistical and systematic uncertainties, we obtain the final results of the isovector quark and antiquark TMDPDFs in the physical limits, shown as black symbols in Fig.~\ref{fig:unpol_pheno}. The inner and outer error bars represent statistical and total uncertainties, respectively. For comparison, we also show recent global extractions based on experimental scattering data~\cite{Moos:2023yfa,Moos:2025sal,JAMCollaborationTMDAnalysisGroup:2025mss,Bacchetta:2024qre,Bacchetta:2025ara}. 

The quark distributions, shown in the left panels, exhibit an overall suppression at larger transverse separations. Our lattice results provide first-principles constraints extending to $b_\perp\simeq1~{\rm fm}$, where the global extractions show substantial differences in their nonperturbative transverse profiles. At smaller $b_\perp$, the lattice results are basically consistent with ART23 and ART25~\cite{Moos:2023yfa,Moos:2025sal}, while differences in the transverse falloff become more pronounced at larger separations. The spread among phenomenological extractions~\cite{Moos:2023yfa,Moos:2025sal,JAMCollaborationTMDAnalysisGroup:2025mss,Bacchetta:2024qre,Bacchetta:2025ara}, which employ different experimental data sets and parametrizations, highlights the need for independent constraints on the nonperturbative transverse structure from first-principles.

The antiquark distributions, shown in the right panels, are considerably smaller than their quark counterparts, with substantially larger relative uncertainties. The global extractions also yield small antiquark distributions in this kinematic region, consistent with the lattice results within the current uncertainties.


\textit{Prediction for proton--neutron lepton--jet cross-section difference.}--
The differences between the lattice results and existing global extractions, particularly in the moderate-to-large-$x$ region, motivate an experimental benchmark at the future EIC. Since our lattice calculation determines the isovector quark and antiquark TMDPDFs, we focus on the proton--neutron cross-section difference, which isolates the corresponding charge-even isovector combination in the isospin limit. We consider semi-inclusive DIS with a jet in the final state, $eN\to e'+{\rm jet}+X$. In this channel, the nonperturbative TMD fragmentation function in conventional hadron SIDIS is replaced by a perturbatively calculable TMD jet function, leaving the nucleon TMDPDF as the only nonperturbative hadronic input in the kinematic region considered~\cite{Gutierrez-Reyes:2018qez,Gutierrez-Reyes:2019vbx}. Moreover, previous studies have found that a substantial fraction of the jet-SIDIS cross section comes from the low-inelasticity region~\cite{Gutierrez-Reyes:2019vbx}. Jet-SIDIS therefore provides a clean and sensitive benchmark for testing different TMDPDF determinations.

\begin{figure}[ht]
\centering
\includegraphics[width=\linewidth]{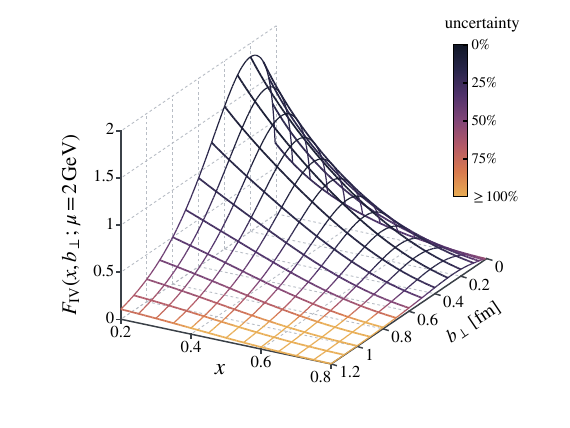}
\caption{Charge-even isovector TMDPDF $F_{\rm IV}(x,b_\perp)$ at the reference scales $\mu_0=2~{\rm GeV}$ and $\zeta_0=4~{\rm GeV}^2$. The height of the surface represents the central value, while the color indicates the relative uncertainty. The continuous distribution is obtained by fitting the lattice results with an ART25-inspired parametrization~\cite{Moos:2025sal}.}
\label{fig:3-D}
\end{figure}

The lepton--jet cross section involves a Fourier integral over the full range of $b_\perp$, requiring a continuous representation of the TMDPDFs beyond the finite range covered by the lattice data. In the nonperturbative region, we fit the lattice results over $0.2\leq x\leq0.8$ and $0.1378\leq b_\perp\leq1.0335~{\rm fm}$ using several functional forms inspired by those adopted in global analyses. Toward the perturbative small-$b_\perp$ region, we supplement the lattice constraints with the small-$b_\perp$ operator product expansion (OPE), which matches the TMDPDFs onto collinear PDFs through perturbatively calculable coefficients~\cite{Echevarria:2016scs}. Specifically, we use the MSULat20 collinear lattice PDFs~\cite{Lin:2020fsj,Ji:2026pen}, together with the corresponding perturbative matching coefficients, to constrain the small-$b_\perp$ behavior. The different parametrizations yield consistent results within uncertainties over the lattice-constrained region. For the following phenomenological predictions, we adopt the ART25-inspired parametrization, which result of the charge-even isovector combination $F_{\rm IV}=f_1^{u-d}+f_1^{\bar u-\bar d}$ is shown in Fig.~\ref{fig:3-D}.

For the proton--neutron cross-section difference, we adopt the laboratory-frame formulation of lepton--jet azimuthal decorrelation~\cite{Fang:2023thw,Fang:2024auf}. The azimuthal variable is defined as $\delta\phi=\pi-\Delta\phi_{eJ}\geq0$, with $\delta\phi\to0$ corresponding to the back-to-back limit. In this limit, the out-of-plane momentum satisfies $|k_{\rm out}|\simeq p_T\delta\phi$, where $p_T=Q\sqrt{1-y}$ at Born level. For $\delta\phi\ll R$, with a fixed jet radius $R=\mathcal O(1)$, the leading-power factorization formula reads
\begin{align}
\frac{d\Delta\sigma}{dx\,dQ^2\,d\delta\phi} &=\frac{2\pi\alpha_{\rm em}^2}{3Q^4}
[1+(1-y)^2]H_{\rm DIS}(Q,\mu) \nonumber\\
&\quad\times\frac{2p_T}{\pi} \int_0^\infty db_\perp\, \cos(b_\perp p_T\delta\phi) \nonumber\\
&\quad\times F_{\rm IV}(x,b_\perp;\mu,\zeta_F) \mathcal J_q(b_\perp;\mu,\zeta_J),
\label{eq:jet_cross_section}
\end{align}
where $\mathcal J_q$ is the soft-subtracted WTA TMD jet function and $\zeta_F\zeta_J=Q^4$.

Using the continuous lattice TMDPDFs constructed above, we evaluate the proton--neutron lepton--jet cross section with $F_{\rm IV}$ as nonperturbative input. Starting from the reference scales $\mu_0=2~{\rm GeV}$ and $\zeta_0=4~{\rm GeV}^2$, we evolve the TMDPDF and WTA jet function to $\mu=Q$ and $\zeta_F=\zeta_J=Q^2$, using the lattice-determined CS kernel~\cite{Tan:2025ofx}. For comparison, each phenomenological TMDPDF is evolved with the corresponding CS kernel used in its original extraction~\cite{Moos:2023yfa,Moos:2025sal,JAMCollaborationTMDAnalysisGroup:2025mss,Bacchetta:2024qre,Bacchetta:2025ara}. The hard and jet functions, together with the scale evolution, are evaluated at one loop~\cite{Echevarria:2016scs,Collins:1984kg,Bertone:2019nxa,Scimemi:2018xaf}, and additional jet-hadronization corrections are neglected.

\begin{figure}[ht]
\centering
\includegraphics[width=\linewidth]{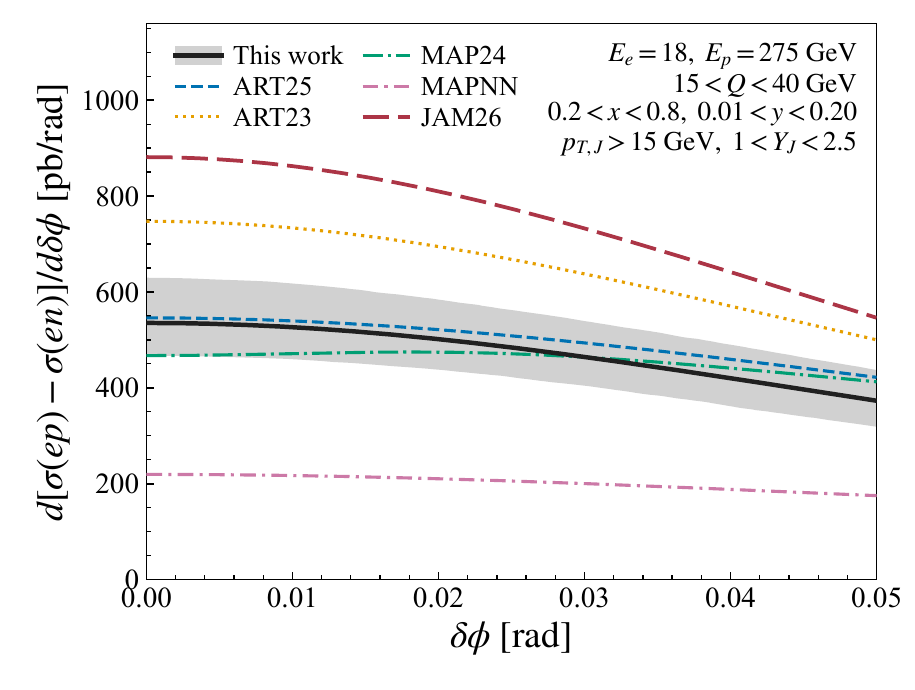}
\includegraphics[width=\linewidth]{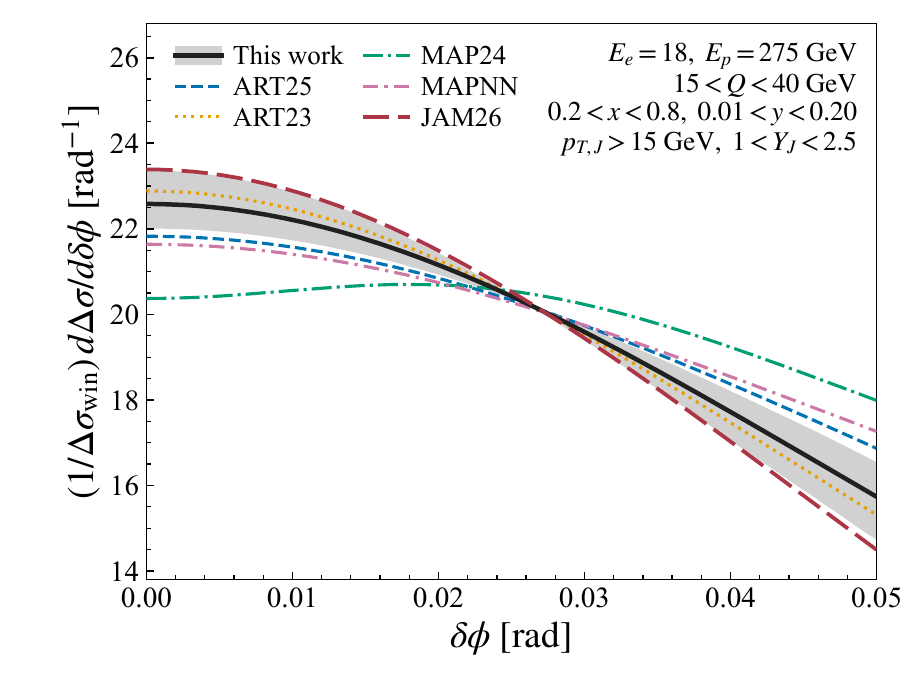}
\caption{Proton--neutron WTA lepton--jet cross-section difference in the laboratory frame for $E_e=18~{\rm GeV}$ and $E_p=275~{\rm GeV}$. The upper panel shows the absolute angular spectrum, $d\Delta\sigma/d\delta\phi$, while the lower panel shows the corresponding distribution normalized over $0\leq\delta\phi\leq0.05$. The fiducial cuts are $p_{T,J}>15~{\rm GeV}$, $1<Y_J<2.5$, $0.2<x<0.8$, $0.01<y<0.20$, and $15<Q<40~{\rm GeV}$. The gray band shows the uncertainty propagated from the TMDPDF and CS-kernel in this work. Other curves show central predictions obtained using the TMDPDFs and corresponding CS kernels from the respective phenomenological analyses (ART25, ART23, MAP24, MAPNN, and JAM26).}
\label{fig:jet_pn}
\end{figure}

For $E_e=18~{\rm GeV}$ and $E_p=275~{\rm GeV}$, we integrate the differential cross section over the fiducial kinematic region specified in Fig.~\ref{fig:jet_pn}. We consider both the absolute angular spectrum $S(\delta\phi)=d\Delta\sigma_{\rm fid}/d\delta\phi$ and its normalized distribution,
\begin{equation}
P(\delta\phi)= \frac{S(\delta\phi)} {\int_0^{\phi_m}d\varphi\,S(\varphi)},
\qquad \phi_m=0.05.
\label{eq:jet_normalized}
\end{equation}
The perturbative ingredients used in the cross-section calculation are distinct from the NNLO LaMET matching employed in the lattice extraction. Further details of the perturbative matching, uncertainty estimation, and numerical implementation are provided in the Supplemental Material, Secs.~\ref{sec:lab-perturbative-accuracy}, \ref{sec:jet-uncertainty}, and \ref{sec:lab-jet-sidis}, respectively. For completeness, we also present the corresponding Breit-frame analysis in Sec.~\ref{sec:breit-jet-sidis} of the Supplemental Material.

Fig.~\ref{fig:jet_pn} shows substantial differences among the absolute cross-section predictions obtained with different TMDPDF inputs, while the normalized angular distributions exhibit a closer, though still distinguishable, behavior. An overall rescaling of $F_{\rm IV}$ changes the absolute spectrum but cancels in the normalized distribution, whereas variations in its $x$ and $b_\perp$ dependence, together with TMD evolution, affect the angular shape. The two observables therefore provide complementary sensitivity to the normalization and transverse structure of the isovector TMDPDF. It should be noted that the global-fit curves show only their central predictions. A more complete comparison would require a consistent propagation of the full uncertainties and correlations associated with the corresponding TMDPDFs and CS kernels.

In these results, the selected kinematics cover the moderate-to-large-$x$ region, $0.2<x<0.8$, while maintaining hard scales of $15<Q<40~{\rm GeV}$. Within the measured angular range $0\leq\delta\phi\leq0.05$, the projected out-of-plane momentum satisfies $|k_{\rm out}|\lesssim2~{\rm GeV}$, providing sensitivity to the nonperturbative transverse structure of the nucleon at scales well below $Q$. Combined with the flavor selection of the proton--neutron difference, this makes the observable particularly sensitive to the isovector TMDPDFs. Future EIC measurements of this process can directly confront the lattice-QCD and phenomenological predictions, testing which descriptions of the nucleon's nonperturbative transverse structure are favored by experiment. Such a comparison would provide an important experimental benchmark for first-principles QCD calculations and establish a direct link between lattice determinations of nucleon structure and its experimental exploration at the EIC.

\textit{Summary and outlook.}--
In this Letter, we have presented a systematic lattice-QCD determination of the isovector unpolarized quark and antiquark TMDPDFs of the nucleon, with simultaneous control of the continuum, physical-pion-mass, and infinite-momentum limits using five lattice ensembles. The resulting quark distribution provides first-principles constraints extending to transverse separations of $b_\perp\simeq1~{\rm fm}$, where substantial differences remain among phenomenological extractions. To test these differences experimentally, we have predicted the proton--neutron difference in laboratory-frame WTA lepton--jet production at the future EIC, using both the lattice results and phenomenological TMDPDFs as nonperturbative inputs. The predicted absolute spectra and normalized angular distributions provide complementary sensitivity to the normalization and transverse dependence of the isovector TMDPDF. Future EIC measurements of this observable can directly test these competing predictions, providing an important experimental benchmark for first-principles QCD calculations of nucleon structure.

Compared with the earlier exploratory lattice studies~\cite{LatticePartonCollaborationLPC:2022myp,LatticeParton:2024mxp,LatticeParton:2025eui,Bollweg:2025ecn}, this work establishes a more systematic framework for precision determinations of nucleon TMDPDFs. Nevertheless, several aspects of the calculation and its phenomenological applications remain to be improved. The present calculation mainly focuses on the isovector channel, in which disconnected contributions cancel in the isospin limit. Extending the calculation to flavor-separated distributions will therefore be an important next step toward a more complete description of nucleon structure. For the lepton--jet prediction, the small-$b_\perp$ OPE currently relies on the MSULat20 lattice PDFs~\cite{Lin:2020fsj}. A more consistent treatment will require collinear PDFs calculated on the same CLQCD ensembles, with their correlations with the TMDPDFs properly propagated. Furthermore, a complete comparison with global extractions requires the full uncertainty information, including correlations between the TMDPDFs and their corresponding CS kernel, which is not available in the present analysis. Addressing these limitations will enable more stringent comparisons between first-principles calculations and global analyses, helping clarify the origin of current differences in the description of nonperturbative transverse dynamics and advancing the three-dimensional imaging of the nucleon.

\textit{Acknowledgments.}--We thank  Patrick Barry, Matteo Cerutti, Alexey Vladimirov, Alexei Prokudin and Yushan Su for providing the global fit and lattice PDF data, as well as for valuable discussions.
 We thank the CLQCD Collaboration for providing the dynamical-fermion gauge ensembles~\cite{CLQCD:2023sdb}, which were generated on the HPC Cluster of ITP-CAS, the Southern Nuclear Science Computing Center (SNSC), the Siyuan-1 cluster at Shanghai Jiao Tong University, and the Dongjiang Yuan Intelligent Computing Center.
This work was supported in part by the National Natural Science Foundation of China under Grant No. 12375069, 12575084, 12565014, 12635004, 12125503, 12305103 and 12647104 by the Fundamental Research Funds for the Central Universities.
Q.A.Z is also supported by the Fundamental Research Funds for the Central Universities. J.-X. T. is also supported by T.D. Lee scholarship. J. H is also supported by Natural Science Foundation of Guangdong Province under Grant No.2025A151501219. Jun Zeng is also supported by the Talent Research Startup Foundation of Hainan Normal University: HSZK-KYQD-202523, the Opening Foundation of Shanghai Key Laboratory of Particle Physics and Cosmology under Grant No. 22DZ2229013-5, and the Hainan Provincial Natural Science Foundation of China under Grant No. 126MS0134.
The computations in this paper were run on the Siyuan-1 cluster supported by the Center for High Performance Computing at Shanghai Jiao Tong University, and Advanced Computing East China Sub-center. The lattice QCD calculations employed the PyQUDA software suite~\cite{Jiang:2024lto} and QUDA~\cite{Clark:2009wm,Babich:2011np,Clark:2016rdz} through the HIP programming model~\cite{Bi:2020wpt}.
We acknowledge the assistance of LQCDMaster~\cite{Gao:2026cpd}, PhysMaster~\cite{Miao:2025sms,Tan:2026ier}, and LaMETAgent~\cite{He:2026kft} in preliminary code validation, testing, and data analysis during the early stages of this work.


\bibliography{ref_main}

\clearpage
\onecolumngrid

\section*{Supplemental Material}
\setcounter{subsection}{0}
\setcounter{secnumdepth}{3}
\renewcommand{\thesubsection}{\Alph{subsection}}
\renewcommand{\thesubsubsection}{\thesubsection.\arabic{subsubsection}}
\renewcommand{\theHsubsection}{SM.\Alph{subsection}}
\renewcommand{\theHsubsubsection}{SM.\Alph{subsection}.\arabic{subsubsection}}
\makeatletter
\renewcommand{\p@subsection}{}
\renewcommand{\p@subsubsection}{}
\makeatother

\subsection{Theoretical framework}
\label{sec:theory}

In transverse-coordinate space, the unpolarized TMDPDF $f(x,b_\perp,\mu,\zeta)$ describes the longitudinal momentum distribution at a transverse separation $b_\perp$, which is Fourier conjugate to the parton transverse momentum. Here $x$ denotes the longitudinal momentum fraction, while $\mu$ and $\zeta$ are the renormalization and rapidity scales, respectively. We consider the flavor-nonsinglet combination, $f^{u-d}=f^u-f^d$, for which mixing with gluon distributions is absent.

\subsubsection{Equal-time quasi-TMDPDFs}

Within the LaMET framework, light-cone parton distributions can be extracted from equal-time correlations in a boosted hadron~\cite{Ji:2013dva,Ji:2014gla,Ji:2020ect}. The quasi-TMDPDF is constructed by Fourier transforming the Wilson-loop-subtracted and renormalized spatial matrix element~\cite{LatticePartonCollaborationLPC:2022myp},
\begin{equation}
\widetilde f_\Gamma(x,b_\perp,P^z,\mu)
=\lim_{L\to\infty}
\int\frac{dz\,P^z}{2\pi}\,e^{ixzP^z}
\frac{\widetilde h^0_\Gamma(z,b_\perp,P^z,L,a)}
{\sqrt{Z_E(2L+z,b_\perp,a)}\,Z_O(1/a,\mu)}.
\label{eq:quasi-definition}
\end{equation}
Here $a$ is the lattice spacing, and $L$ denotes the staple length. The bare matrix element is defined through the gauge-invariant nonlocal quark operator~\cite{Hagler:2009mb,Musch:2010ka},
\begin{align}
\widetilde h^0_\Gamma(z,b_\perp,P^z,L,a)
&=\langle P^z|\widetilde O^0_{\Gamma,\sqsubset}(z,b_\perp,L)|P^z\rangle,
\label{eq:bare-me}\\
\widetilde O^0_{\Gamma,\sqsubset}(z,b_\perp,L)
&=\bar\psi(z\hat n_z+b_\perp\hat n_\perp)\Gamma
U_{\sqsubset,L}(z\hat n_z+b_\perp\hat n_\perp,0)\psi(0).
\label{eq:operator}
\end{align}
For the unpolarized channel, we choose $\Gamma=\gamma^t$, which corresponds to the light-cone $\gamma^+$ projection in the large-momentum limit. The matrix element follows the spin-averaged normalization of the projected correlator ratios used in the lattice calculation. With this convention, $\widetilde h_{\gamma^t}^{0,\mathrm{tree}}=e^{-izP^z}$, giving $\widetilde f_1^{\mathrm{tree}}(x)=\delta(1-x)$ in Eq.~\eqref{eq:quasi-definition}, without an additional factor of $1/(2E_P)$.

The staple-shaped gauge link $U_{\sqsubset,L}$ connects the quark fields through two longitudinal segments and a transverse segment at $z+L$,
\begin{align}
U_{\sqsubset,L}(z\hat n_z+b_\perp\hat n_\perp,0)
&=U_z^\dagger((z+L)\hat n_z+b_\perp\hat n_\perp,
z\hat n_z+b_\perp\hat n_\perp)
\notag\\
&\quad\times U_\perp((z+L)\hat n_z+b_\perp\hat n_\perp,
(z+L)\hat n_z)
U_z((z+L)\hat n_z,0).
\label{eq:staple}
\end{align}
For $L>|z|$, the longitudinal segments have lengths $L$ and $L+z$, giving a total extent of $2L+z$ as used in the Wilson-loop subtraction. The straight Wilson lines are defined by
\begin{align}
U_z(\xi_1^z\hat n_z+\xi^\perp\hat n_\perp,
     \xi_2^z\hat n_z+\xi^\perp\hat n_\perp)
&=\mathcal P\exp\!\left[-ig\int_{\xi_1^z}^{\xi_2^z}d\lambda\,
\hat n_z\cdot A(\lambda\hat n_z+\xi^\perp\hat n_\perp)\right],
\label{eq:long-link}\\
U_\perp(\xi^z\hat n_z+\xi_1^\perp\hat n_\perp,
         \xi^z\hat n_z+\xi_2^\perp\hat n_\perp)
&=\mathcal P\exp\!\left[-ig\int_{\xi_1^\perp}^{\xi_2^\perp}d\lambda\,
\hat n_\perp\cdot A(\xi^z\hat n_z+\lambda\hat n_\perp)\right].
\label{eq:transverse-link}
\end{align}
Here $\mathcal P$ denotes path ordering.

\subsubsection{Nonperturbative renormalization}
\label{sec:nonpert-renormalization}

The bare quasi-TMDPDF matrix element contains linear divergences from the self-energies of the spatial Wilson lines and a pinch-pole singularity associated with the interaction between the two longitudinal segments of the staple~\cite{Ji:2017oey,Ji:2019ewn,Zhang:2022xuw}. These contributions can be removed by dividing the matrix element by the square root of the corresponding rectangular Wilson loop~\cite{Zhang:2022xuw,Ji:2019ewn,LatticePartonCollaborationLPC:2022myp}. For the staple-shaped gauge links defined above, the Wilson loop has longitudinal extent $2L+z$ and transverse extent $b_\perp$. Introducing $n_z=(2L+z)/a$ and $n_\perp=b_\perp/a$, its behavior at large $n_z$ is governed by the lowest static quark--antiquark energy~\cite{Hasenfratz:2001hp},
\begin{align}
    Z_E(n_\perp,n_z)\propto e^{-V(n_\perp)n_z}
    \left[1+\mathcal{O}(e^{-n_z\Delta E})\right],
    \label{Wloop extrapolation}
\end{align}
where $V(n_\perp)$ is the static energy in lattice units, including the Wilson-line self-energy, and $\Delta E$ is the gap to the first excited state. To account for excited-state contributions at finite longitudinal extent, we fit the Wilson-loop data using
\begin{align}
    Z_E(n_\perp,n_z)
    =c_0(n_\perp)e^{-E(n_\perp)n_z}
    \left[1+c_1(n_\perp)e^{-\Delta E(n_\perp)n_z}\right].
    \label{eq:wilson-two-state}
\end{align}
Here $E(n_\perp)$ is the fitted ground-state static energy, while $c_0(n_\perp)$ and $c_1(n_\perp)$ describe the ground-state amplitude and the relative excited-state contribution, respectively. All energies are expressed in lattice units.

We fit the Wilson loops independently at each transverse separation and use the fitted functions to extend $Z_E$ to longitudinal lengths where the lattice signal becomes too noisy. HYP smearing~\cite{Hasenfratz:2001hp} is applied consistently to the gauge links in both the nonlocal operator and the Wilson loop. This improves the statistical signal while ensuring that the same smearing prescription is used in the subtraction.

After Wilson-loop subtraction, the remaining logarithmic ultraviolet divergence is removed by $Z_O(1/a,\mu)$, which also fixes the normalization in the $\overline{\rm MS}$ scheme. The renormalization of staple-shaped operators, including possible operator mixing, has been studied in Refs.~\cite{Shanahan:2019zcq,Ji:2021uvr,Zhang:2022xuw}. In this work, we determine $Z_O(1/a,\mu)$ nonperturbatively using the self-renormalization method~\cite{LatticePartonLPC:2021gpi}, as described in Sec.~\ref{sec:self-renormalization}.

\subsubsection{LaMET matching}

At large hadron momentum, the quasi-TMDPDF and the physical light-cone TMDPDF share the same collinear dynamics. Their different soft and rapidity structures are accounted for by the intrinsic soft function and Collins--Soper evolution, while the short-distance matching is perturbatively calculable~\cite{Ji:2019ewn,Ji:2020ect}. The LaMET factorization relation takes the form~\cite{Ji:2019ewn,LatticePartonCollaborationLPC:2022myp}
\begin{align}
\widetilde f_\Gamma(x,b_\perp,\zeta_z,\mu)
\sqrt{S_I(b_\perp,\mu)}
&=H\!\left(\frac{\zeta_z}{\mu^2}\right)
\exp\!\left[
\frac12\ln\!\left(\frac{\zeta_z}{\zeta}\right)
K(b_\perp,\mu)
\right]
f(x,b_\perp,\mu,\zeta)
+\mathcal O\!\left(
\frac{\Lambda_{\mathrm{QCD}}^2}{\zeta_z},
\frac{M^2}{(P^z)^2},
\frac{1}{b_\perp^2\zeta_z}
\right).
\label{eq:matching}
\end{align}
Here $S_I$ is the intrinsic soft function, $K$ is the Collins--Soper kernel, and $M$ denotes the nucleon mass. The quasi-TMDPDF rapidity scale is $\zeta_z=(2xP^z)^2$, while $\zeta$ is the rapidity scale of the physical TMDPDF. The exponential describes the Collins--Soper evolution between these two scales.

We use the hard matching coefficient $H$ at NNLO~\cite{delRio:2023pse,Ji:2023pba}. To specify the perturbative expansion, we first write its logarithm in terms of $L_z=\ln(\zeta_z/\mu^2)$,
\begin{align}
\ln H(L_z,\alpha_s)
&=\alpha_s h_1(L_z)+\alpha_s^2h_2(L_z)
+\mathcal O(\alpha_s^3),
\label{eq:matching-logH}\\
h_1(L_z)
&=\frac{C_F}{2\pi}
\left(-2+\frac{\pi^2}{12}+L_z-\frac12L_z^2\right),
\label{eq:matching-nlo}\\
h_2(L_z)
&=c_2-\frac12[\gamma_C^{(2)}+\beta_0h_1(0)]L_z
-\frac14\left(
\Gamma_{\rm cusp}^{(2)}
+\frac{\beta_0C_F}{2\pi}
\right)L_z^2
+\frac{\beta_0C_F}{24\pi}L_z^3.
\label{eq:matching-nnlo-log}
\end{align}
We use $C_F=(N_c^2-1)/(2N_c)$ and $C_A=N_c$, with $n_f$ active quark flavors. The beta-function coefficient is defined by
$d\alpha_s/d\ln\mu=-\beta_0\alpha_s^2+\mathcal O(\alpha_s^3)$,
where $\beta_0=(11C_A-2n_f)/(6\pi)$.
The cusp and noncusp anomalous dimensions are expanded as
$\Gamma_{\rm cusp}=\sum_{n\geq1}\alpha_s^n\Gamma_{\rm cusp}^{(n)}$
and
$\gamma_C=\sum_{n\geq1}\alpha_s^n\gamma_C^{(n)}$,
with coefficients
\begin{align}
\Gamma_{\rm cusp}^{(1)}
&=\frac{C_F}{\pi},
\qquad
\gamma_C^{(1)}=-\frac{C_F}{\pi},
\\
\Gamma_{\rm cusp}^{(2)}
&=\frac{C_F}{\pi^2}
\left[
\left(\frac{67}{36}-\frac{\pi^2}{12}\right)C_A
-\frac{5n_f}{18}
\right],
\\
\gamma_C^{(2)}
&=\frac{1188\zeta_3-99\pi^2-1108}{432\pi^2}C_FC_A
-\frac{36\zeta_3+6-7\pi^2}{12\pi^2}C_F^2
+\left(\frac1{24}+\frac{10}{27\pi^2}\right)C_Fn_f.
\end{align}
The finite two-loop constant is
\begin{align}
c_2\simeq
0.0725181C_F^2
-0.0840430C_FC_A
+0.0726535C_Fn_f.
\end{align}
Expanding $H=\exp(\ln H)$ consistently through NNLO gives
\begin{equation}
H_{\rm NNLO}
=1+\alpha_s h_1
+\alpha_s^2\left(h_2+\frac12h_1^2\right).
\label{eq:matching-nnlo}
\end{equation}
The term $h_1^2/2$ arises from expanding the exponential. Keeping the exponential unexpanded reproduces the NNLO result but also introduces terms beyond this order.

The matching coefficient satisfies the renormalization-group equation
\begin{equation}
\mu^2\frac{d}{d\mu^2}\ln H
=\frac12\Gamma_{\rm cusp}(\alpha_s)
\ln\frac{\zeta_z}{\mu^2}
+\frac12\gamma_C(\alpha_s).
\label{eq:hard-rge}
\end{equation}
Its natural scale is $\sqrt{\zeta_z}=2|xP^z|$, and evolution to $\mu$ resums the corresponding logarithms. At small $|x|$, however, this scale approaches the nonperturbative region and the power corrections in Eq.~\eqref{eq:matching} become enhanced~\cite{Ji:2020ect}. These effects limit the extraction to an intermediate range of momentum fractions at the nucleon momenta accessible in our calculation.

\FloatBarrier

\subsection{Lattice results for quasi-TMDPDFs}
\label{sec:quasi-results}

\subsubsection{Correlation functions and ground-state fits}
\label{sec:ground-state-fits}

We extract the bare quasi-TMDPDF matrix elements from nucleon two- and three-point correlation functions with staple-shaped nonlocal operators~\cite{Hagler:2009mb,Musch:2010ka,LatticePartonCollaborationLPC:2022myp}. We use a smeared source and a point sink, together with kinematically enhanced nucleon interpolators to improve the signal at large momentum~\cite{Zhang:2025hyo,Reitinger:2026hta}.

Denoting the smeared-source and point-sink interpolating fields by $\chi_S$ and $\chi_P$, respectively, the projected two-point function is
\begin{equation}
C_2(t_s,\bm P)
=\sum_{\bm y}e^{i\bm P\cdot\bm y}
\operatorname{Tr}\!\left[
T\,\langle\chi_P(\bm y,t_s)\bar\chi_S(\bm0,0)\rangle
\right],
\qquad T=\frac{1+\gamma_t}{2},
\label{eq:nucleon-two-point}
\end{equation}
where $\bm P=(0,0,P^z)$ and $t_s$ is the source--sink separation. The corresponding three-point function is
\begin{equation}
C_{3,\pm}^{\Gamma}(\tau,t_s;z,b_\perp,\bm P,L)
=\sum_{\bm y,\bm x}e^{i\bm P\cdot\bm y}
\operatorname{Tr}\!\left[
T\,\langle\chi_P(\bm y,t_s)
\widetilde O^0_{\Gamma,\pm}(\bm x,\tau;z,b_\perp,L)
\bar\chi_S(\bm0,0)\rangle
\right],
\qquad \Gamma=\gamma_t.
\label{eq:nucleon-three-point}
\end{equation}
Here $\tau$ is the operator insertion time, with $0<\tau<t_s$, and $\widetilde O^0_{\Gamma,\pm}$ denotes the spatially translated nonlocal operator with the staple extending in the positive or negative longitudinal direction. Both staple orientations are calculated at the same $|L|$, $z$, $b_\perp$, and $P^z$.

At fixed $(z,b_\perp,P^z,|L|)$, we construct the ratio
\begin{equation}
R_\pm(\tau,t_s)
=\frac{C_{3,\pm}^{\gamma_t}(\tau,t_s)}{C_2(t_s)}.
\label{eq:three-two-ratio}
\end{equation}
Its large-time limit gives the bare ground-state matrix element. To remove excited-state contamination, we fit the ratios at multiple source--sink separations using
\begin{equation}
R_\pm^{c}(\tau,t_s)
=\widetilde h_{\gamma_t}^{0,c}
+c_{2,\pm}^{c}
\left[
e^{-\Delta E_{\rm src}\tau}
+e^{-\Delta E_{\rm snk}(t_s-\tau)}
\right],
\qquad c\in\{\operatorname{Re},\operatorname{Im}\}.
\label{eq:ground-state-fit}
\end{equation}
The effective gaps $\Delta E_{\rm src}$ and $\Delta E_{\rm snk}$ describe excited-state contributions on the two sides of the operator insertion. We allow them to differ because the smeared source and point sink can have different overlaps with excited states. This reduced fit form retains the ground-state contribution and the leading source- and sink-transition terms, while neglecting explicit excited-to-excited contributions and excited-state corrections to the two-point denominator.

For the unpolarized TMDPDF, which is naive-time-reversal even, the ground-state matrix element is expected to be independent of the staple orientation~\cite{Collins:2002kn,Bacchetta:2006tn}. We therefore fit the $L^+$ and $L^-$ data simultaneously, imposing a common ground-state matrix element $\widetilde h_{\gamma_t}^{0,c}$ while allowing independent excited-state amplitudes $c_{2,+}^c$ and $c_{2,-}^c$.

Within each ensemble, the effective gaps are shared across nucleon momenta and operator separations, as well as between the real and imaginary components. The ground-state matrix elements and excited-state amplitudes are determined separately for each $(P^z,z,b_\perp)$ and for each component. The common gaps are a constraint of the truncated fit ansatz and do not imply that the physical excitation energies are independent of momentum. We fit all available source--sink separations using insertion times $2\leq\tau/a\leq t_s/a-2$, retaining temporal correlations within each data block.

\begin{figure}[ht]
    \centering
    \includegraphics[width=0.32\linewidth]{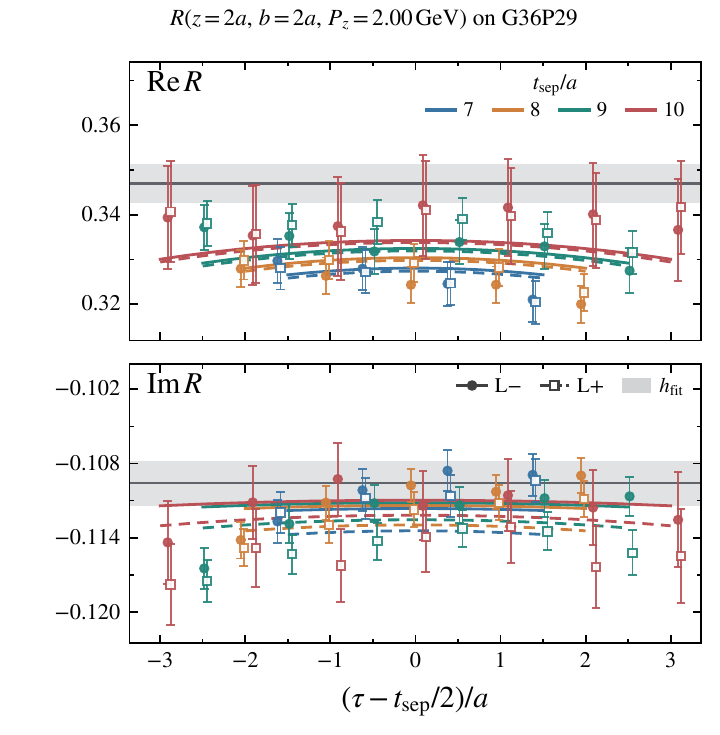}
    \includegraphics[width=0.32\linewidth]{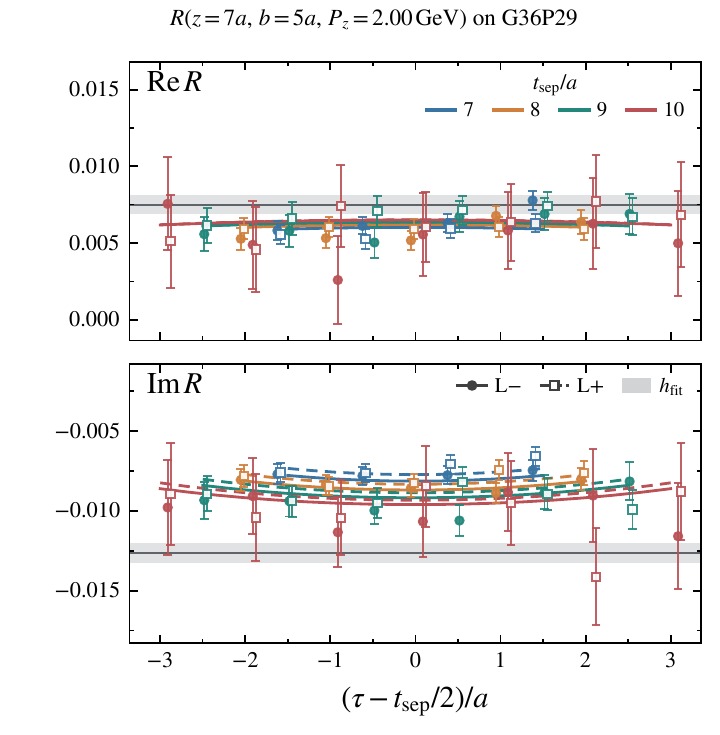}
    \includegraphics[width=0.32\linewidth]{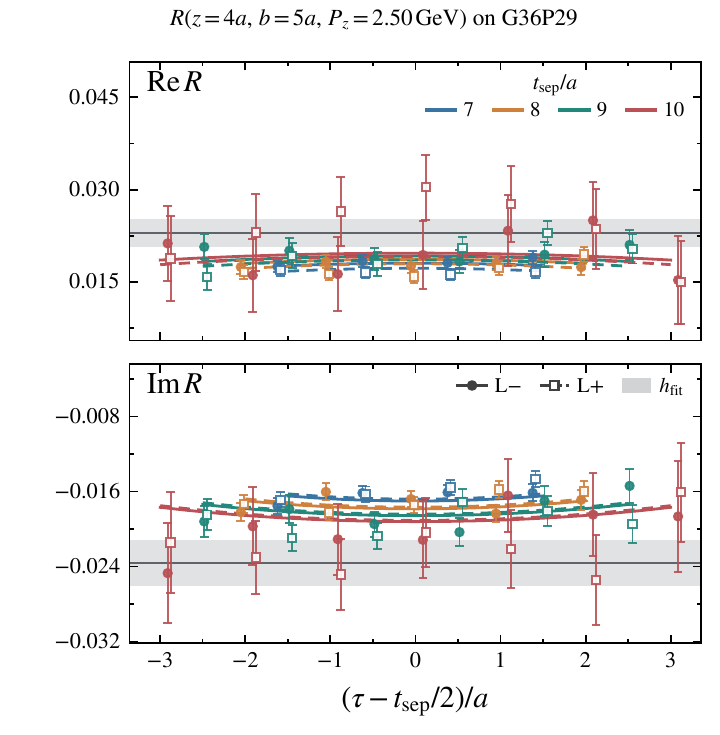} 
    \includegraphics[width=0.32\linewidth]{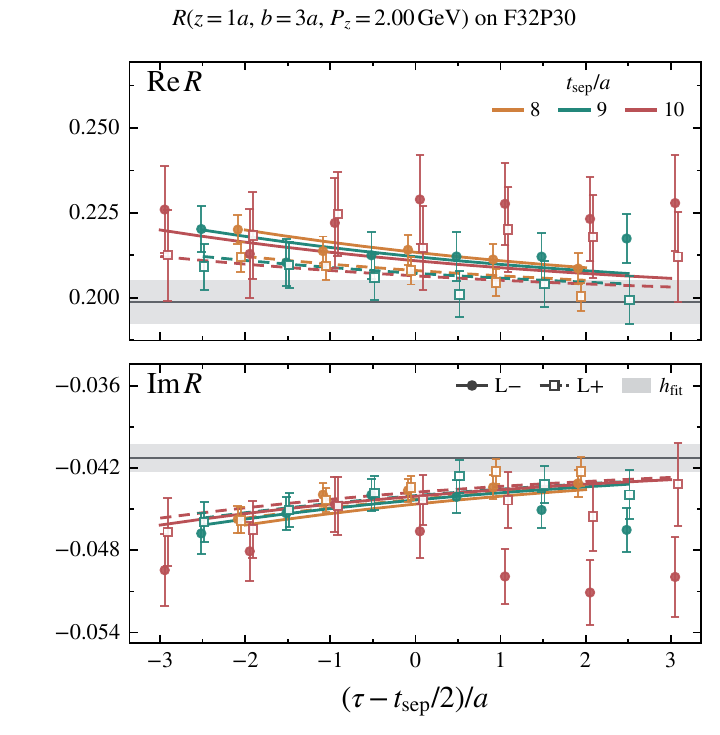} 
    \includegraphics[width=0.32\linewidth]{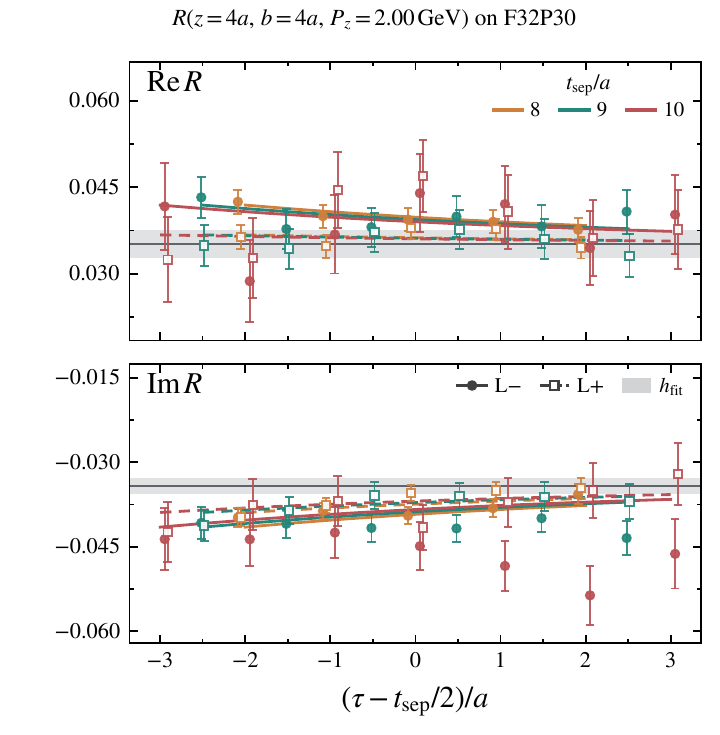} 
    \includegraphics[width=0.32\linewidth]{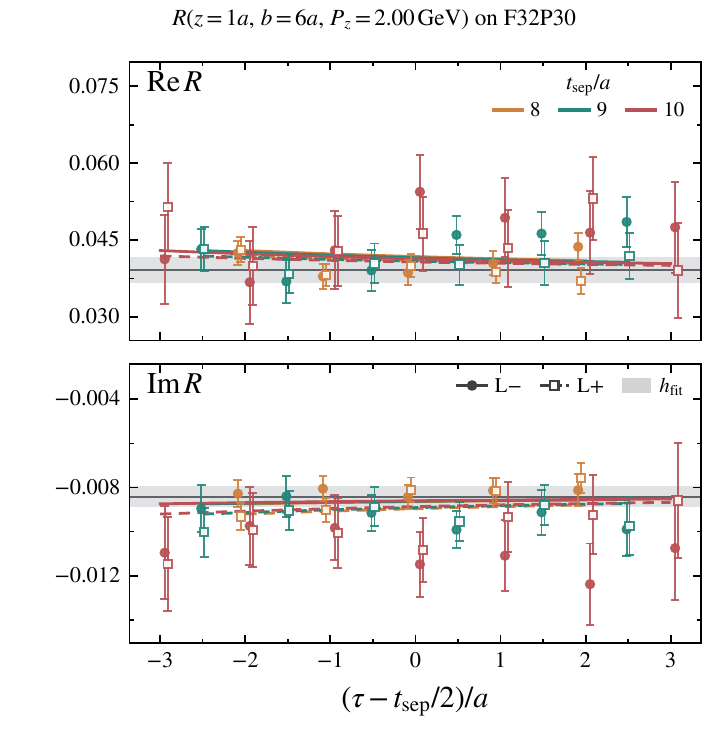} 
    \includegraphics[width=0.32\linewidth]{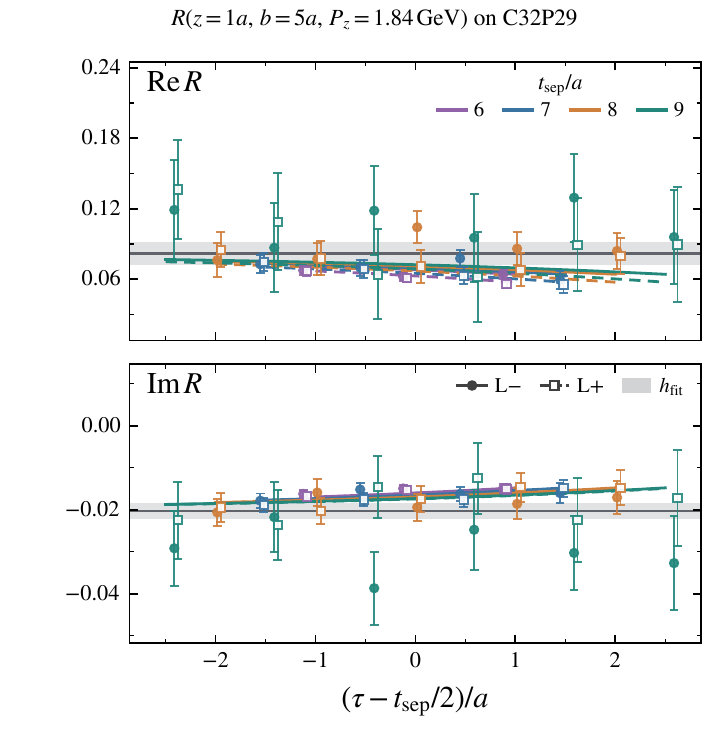} 
    \includegraphics[width=0.32\linewidth]{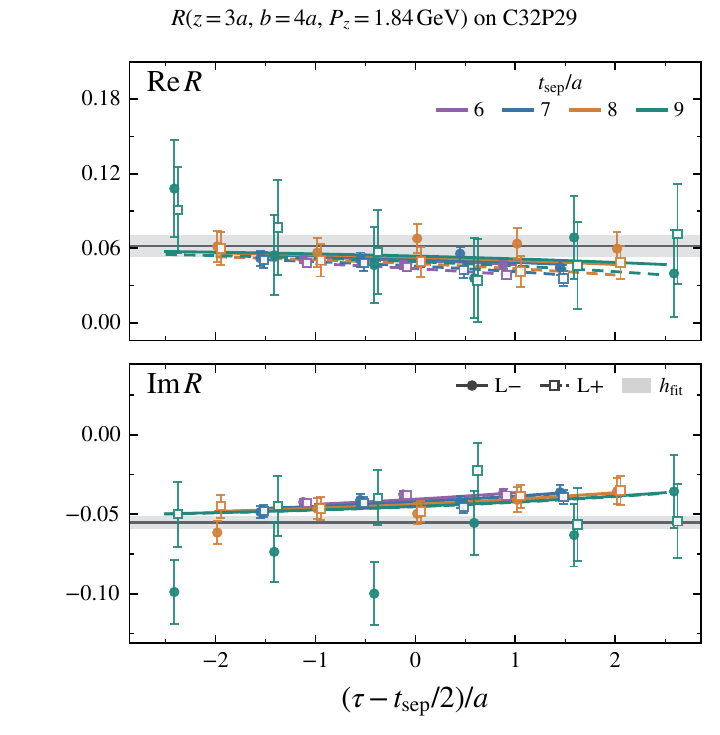}
    \includegraphics[width=0.32\linewidth]{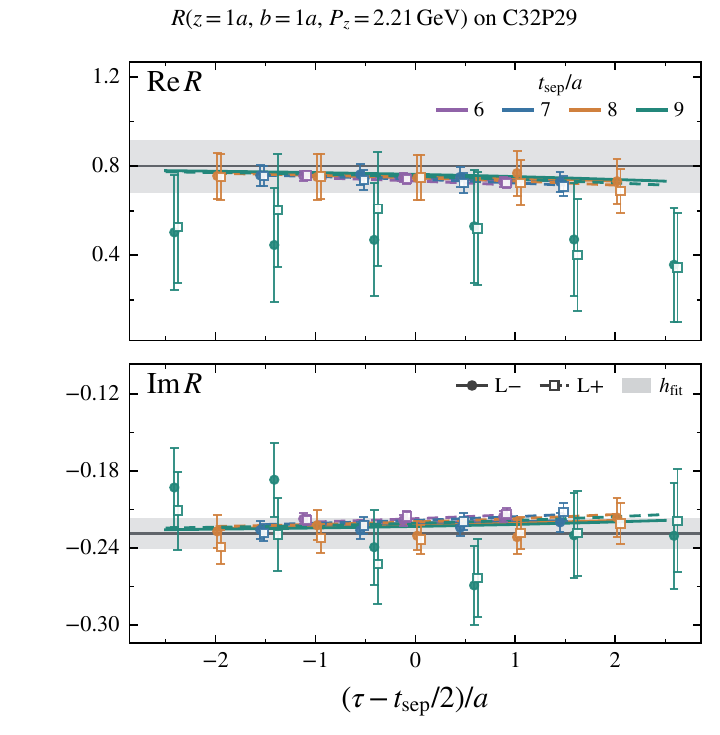}
    \includegraphics[width=0.32\linewidth]{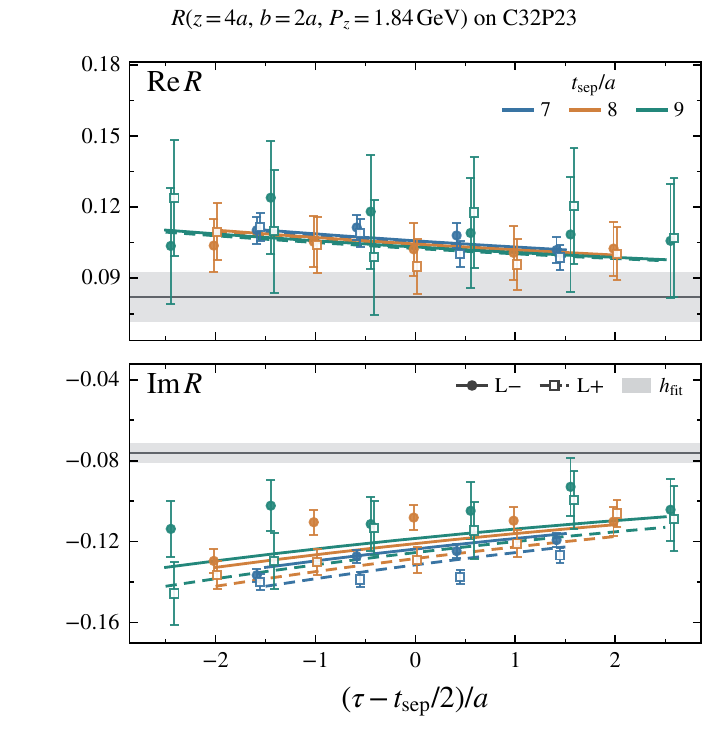} 
    \includegraphics[width=0.32\linewidth]{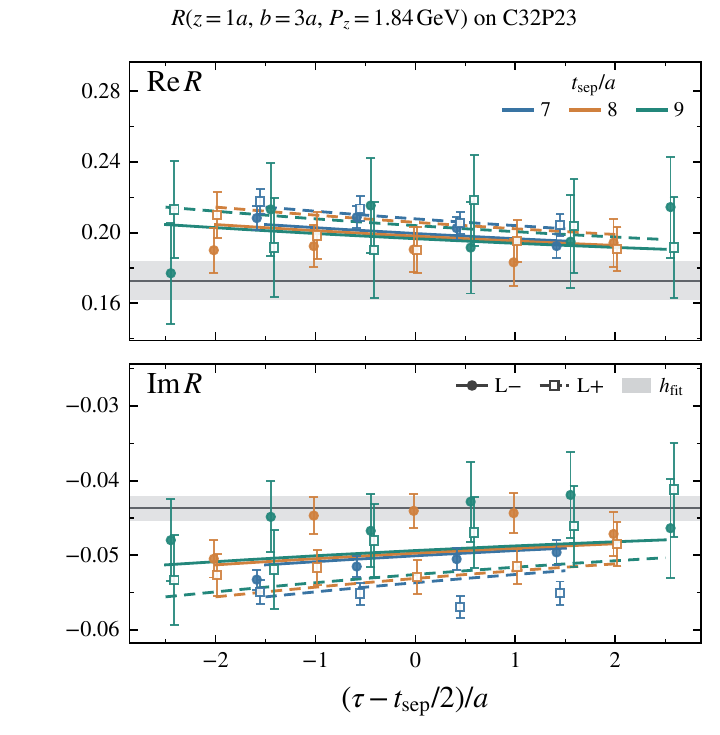} 
    \includegraphics[width=0.32\linewidth]{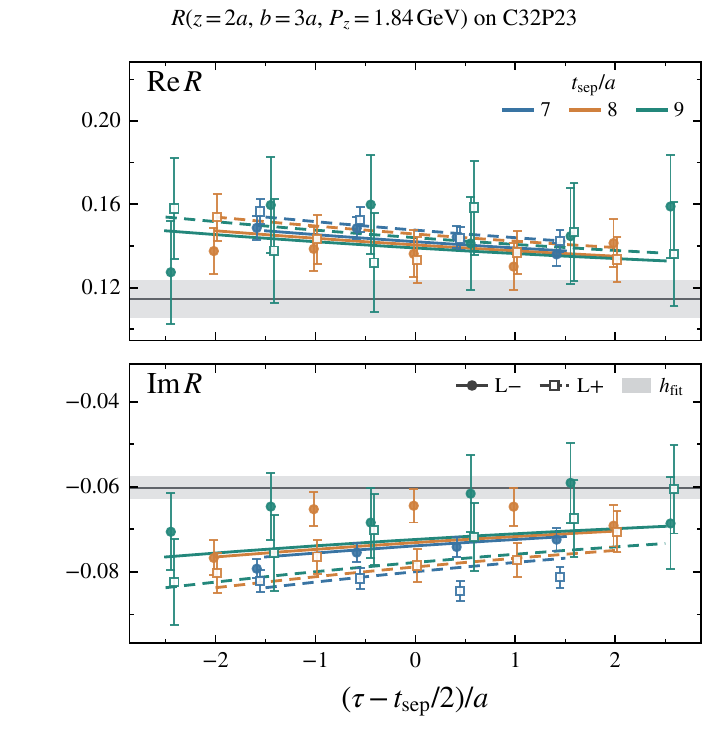}
    \caption{Joint fits to the real and imaginary parts of the three-point to two-point correlation-function ratios for G36P29, F32P30, C32P29, and C32P23 (top to bottom). Colors distinguish source--sink separations, while filled circles and open squares denote the $L^-$ and $L^+$ staple orientations, respectively. Curves show the fits, and gray bands indicate the extracted ground-state matrix elements.}
    \label{fig:ground-state-fits}
\end{figure}

\begin{figure}
    \centering
    \includegraphics[width=0.32\linewidth]{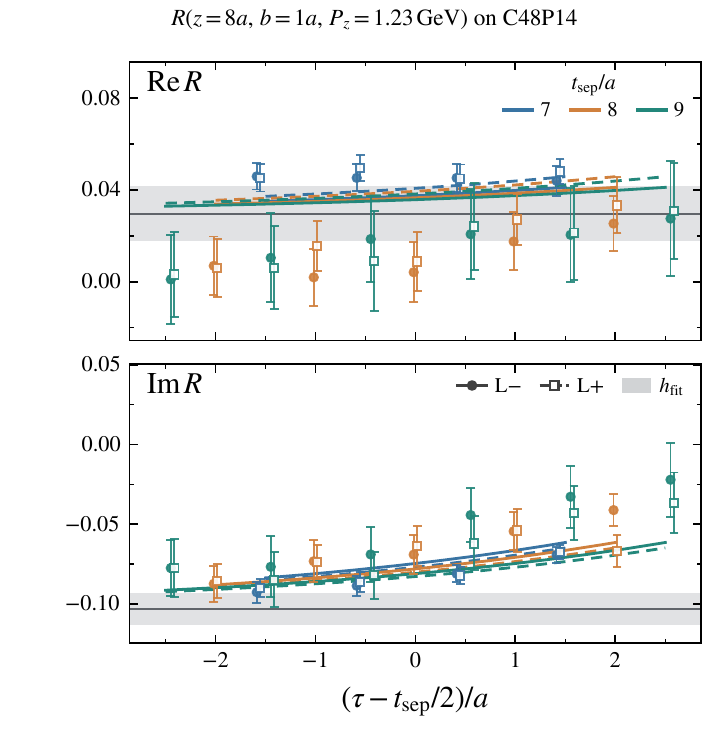}
    \includegraphics[width=0.32\linewidth]{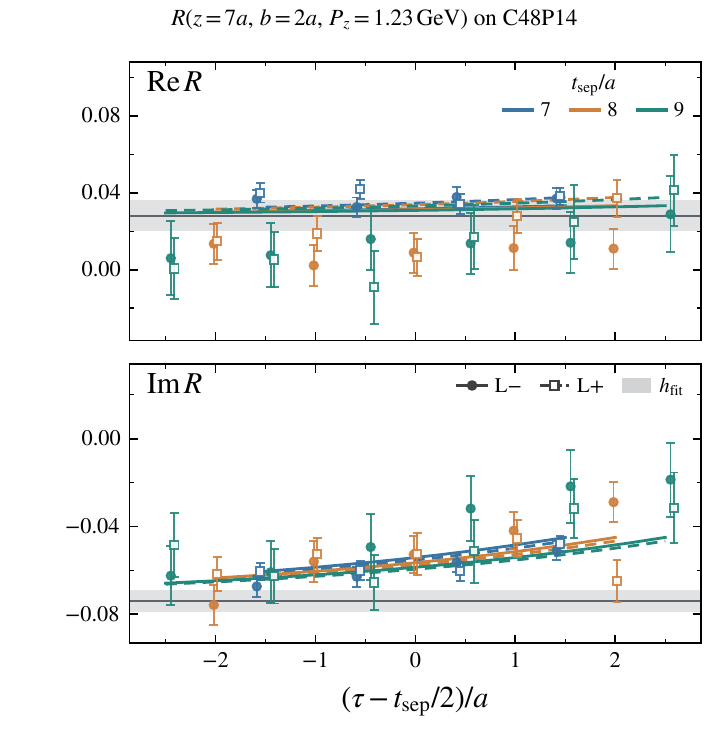}
    \includegraphics[width=0.32\linewidth]{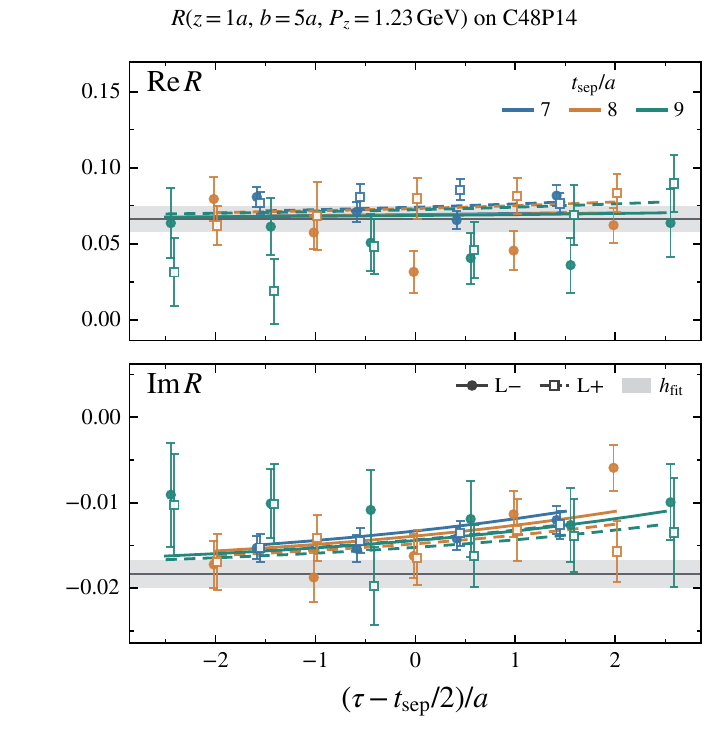}
    \caption{Same as Fig.~\ref{fig:ground-state-fits}, but for the physical-pion-mass ensemble C48P14. Curves show the joint fits to both staple orientations, and gray bands indicate the common ground-state matrix elements.}
    \label{fig:ground-state-fits-phys}
\end{figure}

Representative fits for all five ensembles are shown in Figs.~\ref{fig:ground-state-fits} and \ref{fig:ground-state-fits-phys}. The ratios exhibit visible insertion-time dependence, particularly in their imaginary parts, and are not generally symmetric about the midpoint because of the different source and sink contributions. The two staple orientations also show some differences at finite time separations. These effects are accommodated by the joint fit, which yields a common ground-state matrix element for both orientations.



\subsubsection{Wilson-loop renormalization}
\label{sec:wilson-loop-results}

\begin{figure}
    \centering
    \includegraphics[width=0.32\linewidth]{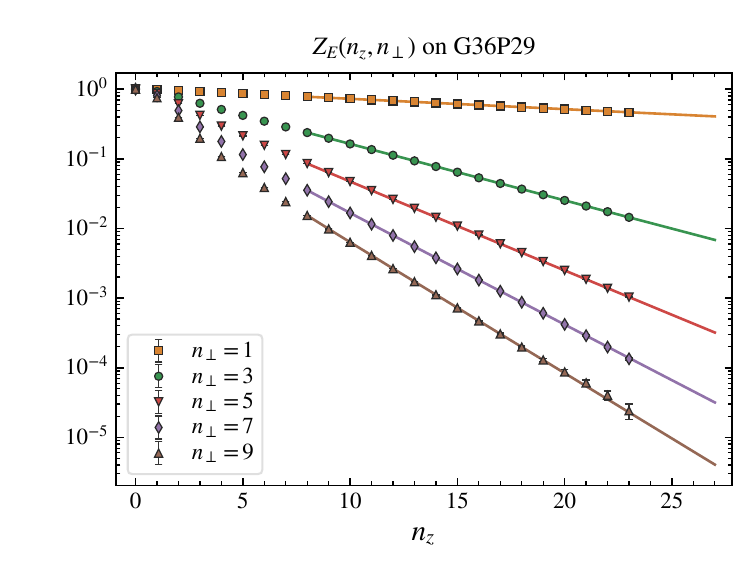}
    \includegraphics[width=0.32\linewidth]{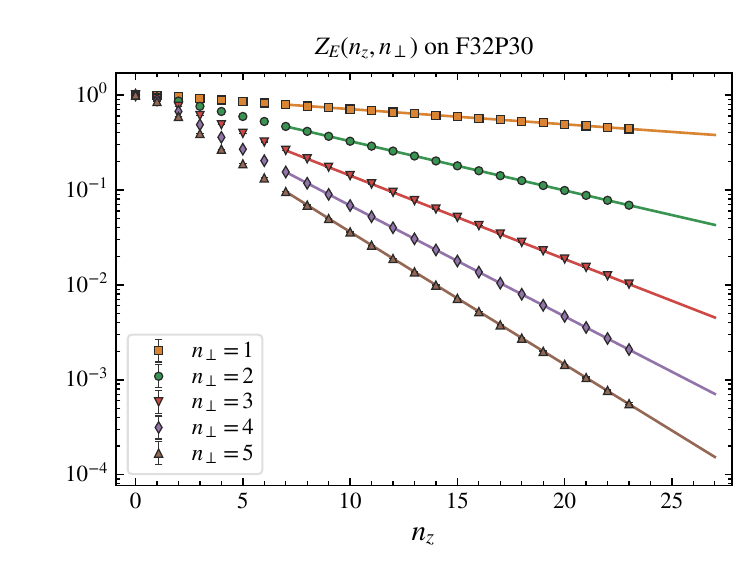}
    \includegraphics[width=0.32\linewidth]{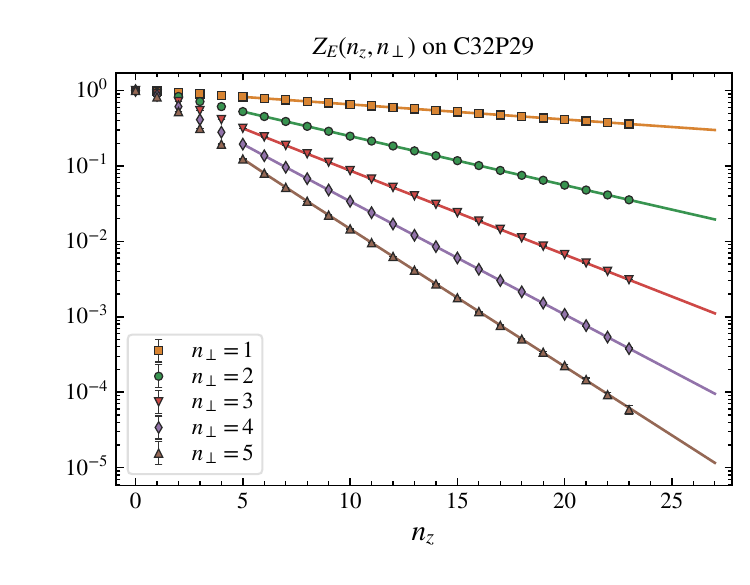}
    \includegraphics[width=0.32\linewidth]{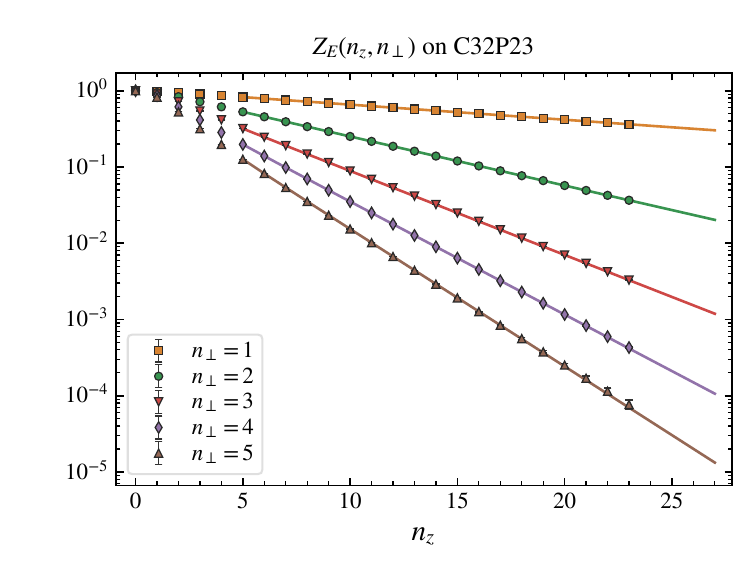}
    \includegraphics[width=0.32\linewidth]{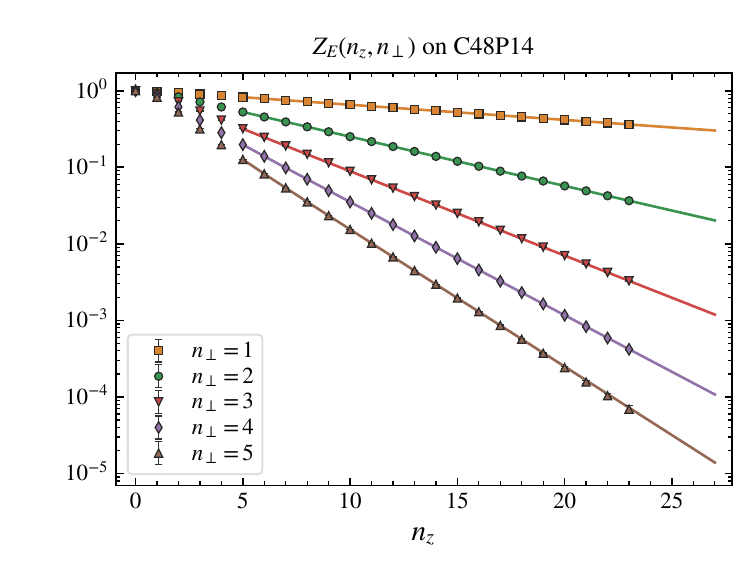}
    \caption{Numerical results of the Wilson-loop and two-state fits at different transverse separations. The upper panels show G36P29, F32P30, and C32P29, while the lower panels show C32P23 and C48P14. Symbols represent lattice data, and curves show the fits and their extrapolations to larger longitudinal extents.}
    \label{fig:wilson-loop-results}
\end{figure}

We fit the Wilson-loop data at each transverse separation using the two-state parametrization in Eq.~\eqref{eq:wilson-two-state}. The fitted functions are then used to determine $Z_E$ at larger longitudinal extents, where the direct lattice signal becomes noisy. Representative results for all five ensembles are shown in Fig.~\ref{fig:wilson-loop-results}. The Wilson loops exhibit approximately exponential decay at large longitudinal separations, with a faster falloff at larger $b_\perp$. The fits describe the lattice data and provide the Wilson-loop subtraction factor $Z_E(2L+z,b_\perp,a)$ needed to renormalize the bare quasi-TMDPDF matrix elements according to Eq.~\eqref{eq:quasi-definition}~\cite{Zhang:2022xuw}.

\subsubsection{Self-renormalization}
\label{sec:self-renormalization}

After Wilson-loop subtraction, the remaining ultraviolet divergence is removed using the self-renormalization method~\cite{LatticePartonLPC:2021gpi,Ji:2020brr}. This method determines the multiplicative renormalization factor $Z_O(1/a,\mu)$ from the lattice-spacing dependence of the matrix elements, with the finite normalization fixed by matching to the $\overline{\mathrm{MS}}$ scheme. We denote the Wilson-loop-subtracted matrix element by $\widetilde h$ and take $\Gamma=\gamma_t$ throughout this subsection. At zero external momentum, the renormalization condition reads~\cite{Zhang:2022xuw}
\begin{align}
\widetilde h(z,P^z=0,b_\perp,1/a,m)
=Z_O(1/a,\mu)\,
\widetilde h^{\overline{\mathrm{MS}}}(\mu,z,P^z=0,b_\perp,m),
\label{eq:self-ren-condition}
\end{align}
where $m$ is a finite quark mass introduced as an infrared regulator in the perturbative calculation. The corresponding one-loop expression is~\cite{Zhang:2022xuw}
\begin{align}
\widetilde h^{\overline{\mathrm{MS}}}(\mu,z,P^z=0,b_\perp,m)
&\equiv\widetilde h_0^{\overline{\mathrm{MS}}}(\mu,z,b_\perp)
\notag\\
&=1+\frac{\alpha_{\overline{\mathrm{MS}}}(\mu)C_F}{2\pi}
\left[
\frac32\ln\frac{\mu^2(z^2+b_\perp^2)}{4e^{-2\gamma_E}}
+\frac12-\frac{2z}{b_\perp}\arctan\frac{z}{b_\perp}
\right].
\label{eq:self-ren-msbar}
\end{align}

Following Ref.~\cite{LatticePartonLPC:2021gpi}, we first parametrize the lattice-spacing dependence of the subtracted matrix element as
\begin{align}
\ln\widetilde h(z,P^z=0,b_\perp,1/a)
&=\frac{\gamma_0}{\beta_0}
\ln\!\left[\ln\frac{1}{a\Lambda_{\mathrm{QCD}}}\right]
+\frac{c_1}{\ln[1/(a\Lambda_{\mathrm{QCD}})]}
+g(z,b_\perp).
\label{eq:self-ren-global-fit}
\end{align}
Here $\gamma_0$ and $\beta_0$ are the leading anomalous-dimension and beta-function coefficients in the self-renormalization convention. The first two terms describe the ultraviolet logarithmic dependence, with $c_1$ treated as a fit parameter, while $g(z,b_\perp)$ contains the lattice-spacing-independent contribution.

To perform a joint fit, we interpolate the matrix elements at the three lattice spacings onto a common physical $(z,b_\perp)$ grid with a spacing of $0.05\,\mathrm{fm}$. We take $\mu=2\,\mathrm{GeV}$ and $\Lambda_{\mathrm{QCD}}=0.2\,\mathrm{GeV}$, and use the statistical uncertainties in the fits. Fitting the data with $b_\perp\geq0.1\,\mathrm{fm}$ gives $c_1=-1.919(68)$, with $\chi^2/\mathrm{dof}=1.13$.

We next determine the finite normalization by matching to the one-loop $\overline{\mathrm{MS}}$ result at short distances. To account for discretization effects, we extend the fit form in the region $\sqrt{z^2+b_\perp^2}\leq0.2\,\mathrm{fm}$ to
\begin{align}
\ln\widetilde h(z,P^z=0,b_\perp,1/a)
&=\frac{\gamma_0}{\beta_0}
\ln\!\left[\ln\frac{1}{a\Lambda_{\mathrm{QCD}}}\right]
+\frac{c_1}{\ln[1/(a\Lambda_{\mathrm{QCD}})]}
+g'(z,b_\perp)+f(z,b_\perp)a^2.
\label{eq:self-ren-short-distance}
\end{align}
The coefficient $c_1$ is constrained by the preceding fit, while $f(z,b_\perp)$ accounts for the leading discretization correction. The lattice-spacing-independent term $g'(z,b_\perp)$ is used to determine the finite part of the renormalization factor, which we write as
\begin{align}
\ln Z_O(1/a,\mu)
&=\frac{\gamma_0}{\beta_0}
\ln\!\left[\ln\frac{1}{a\Lambda_{\mathrm{QCD}}}\right]
+\frac{c_1}{\ln[1/(a\Lambda_{\mathrm{QCD}})]}
+d'(\mu).
\label{eq:self-ren-ZO}
\end{align}
The constant $d'(\mu)$ is determined by matching the short-distance finite part to the perturbative result,
\begin{align}
\exp\!\left[g'(z,b_\perp)-d'(\mu)\right]
=\widetilde h^{\overline{\mathrm{MS}}}
(\mu,z,P^z=0,b_\perp,m).
\label{eq:self-ren-matching}
\end{align}
Fixing $c_1$ to its central value from the first fit, we obtain $d'(\mu=2\,\mathrm{GeV})=0.364(31)$. This determines $Z_O(1/a,\mu)$ at each lattice spacing through Eq.~\eqref{eq:self-ren-ZO}.

\begin{figure}
    \centering
    \includegraphics[width=0.33\linewidth]{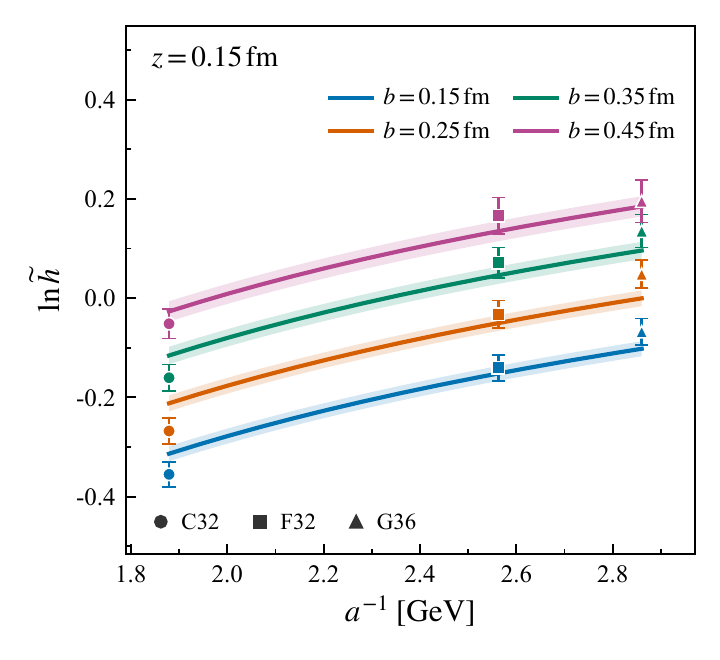}
    \includegraphics[width=0.33\linewidth]{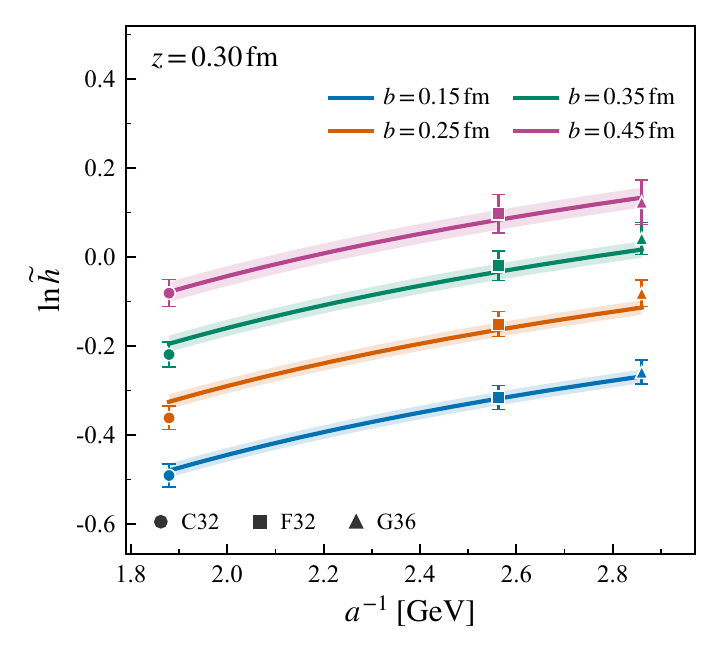}
    \includegraphics[width=0.33\linewidth]{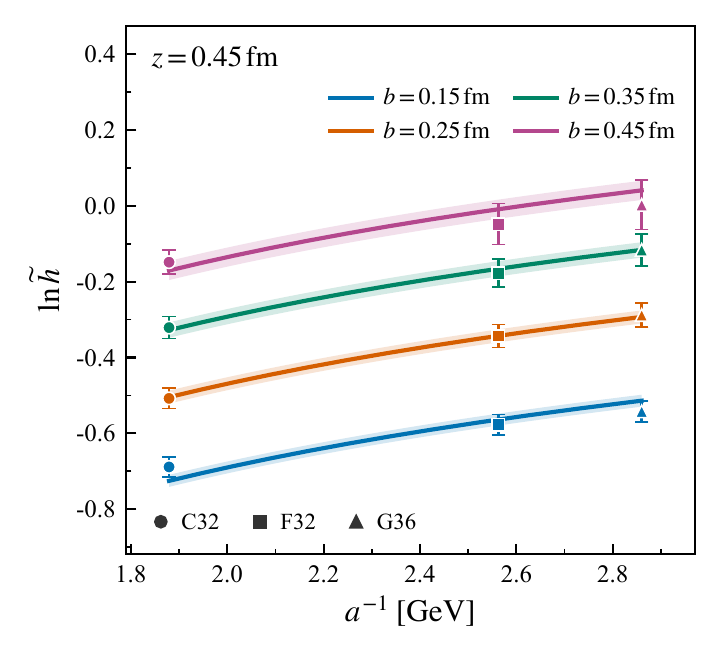}
    \includegraphics[width=0.33\linewidth]{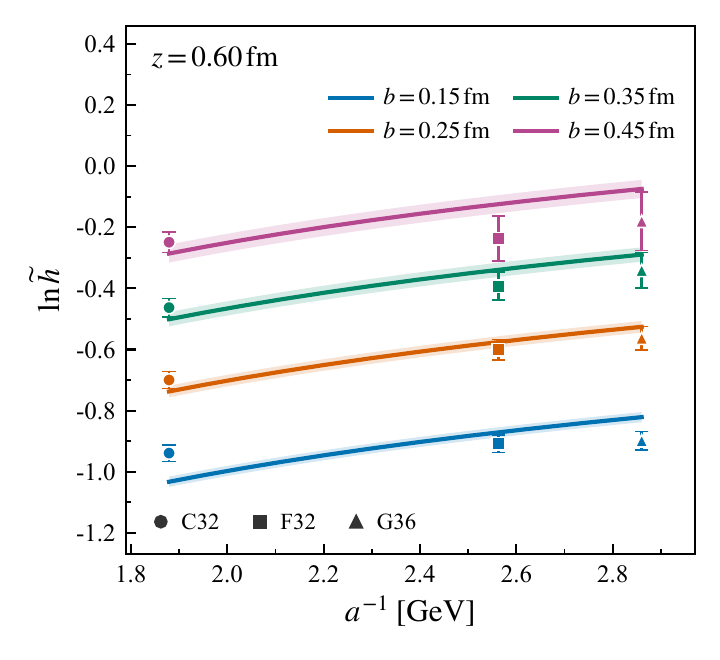}
    \caption{Self-renormalization fits of $\ln\widetilde h$ versus $a^{-1}$ at $z=0.15$, $0.30$, $0.45$, and $0.60\,\mathrm{fm}$ (upper left to lower right). Colors distinguish transverse separations, and symbols denote different lattice spacings.}
    \label{fig:self-ren-joint}
\end{figure}

\begin{figure}
    \centering
    \includegraphics[width=0.33\linewidth]{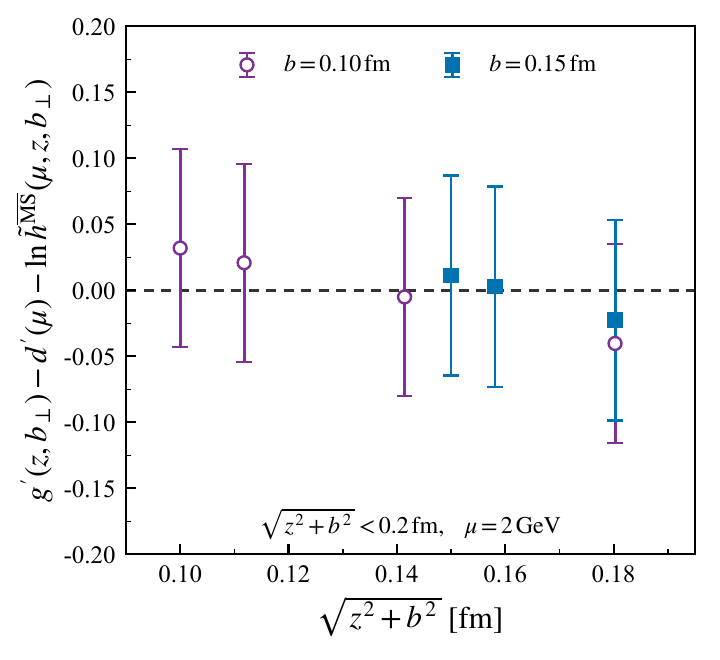}
    \caption{Residuals of the short-distance matching to the one-loop $\overline{\mathrm{MS}}$ result at $\mu=2\,\mathrm{GeV}$. Circles and squares denote $b_\perp=0.10$ and $0.15\,\mathrm{fm}$, respectively. The dashed line marks zero.}
    \label{fig:self-ren-residual}
\end{figure}

The lattice-spacing dependence of the subtracted matrix elements and the corresponding fits are shown in Fig.~\ref{fig:self-ren-joint}. The data follow a common logarithmic dependence, with different $(z,b_\perp)$ values giving different finite contributions. Fig.~\ref{fig:self-ren-residual} shows the residuals of the short-distance matching after subtracting $d'(\mu)$. They are consistent with zero within statistical uncertainties over the fitted region. The resulting renormalization factors at $\mu=2\,\mathrm{GeV}$ are listed in Table~\ref{tab:ZO-values}.

\begin{table}[htbp]
\centering
\caption{Renormalization factors $Z_O(1/a,\mu)$ at $\mu=2\,\mathrm{GeV}$ for the three lattice spacings.}
\label{tab:ZO-values}
\setlength{\tabcolsep}{15pt}
\renewcommand{\arraystretch}{1.15}
\begin{tabular}{cc}
\hline\hline
$a\,[\mathrm{fm}]$ & $Z_O(1/a,\mu)$ \\
\hline
0.0689 & $1.081(35)$ \\
0.0775 & $1.028(33)$ \\
0.1053 & $0.875(30)$ \\
\hline\hline
\end{tabular}
\end{table}


\subsubsection{Renormalized matrix elements in coordinate space}
\label{sec:coordinate-space-results}

Combining the Wilson-loop subtraction and self-renormalization, we obtain the renormalized coordinate-space matrix elements,
\begin{equation}
h_\Gamma(z,b_\perp,P^z;\mu,a,L)
=\frac{\widetilde h^0_\Gamma(z,b_\perp,P^z,L,a)}
{\sqrt{Z_E(2L+z,b_\perp,a)}\,Z_O(1/a,\mu,\Gamma)},
\qquad \Gamma=\gamma_t.
\label{eq:coordinate-renormalized}
\end{equation}
We work at $\mu=2\,\mathrm{GeV}$ and use $\lambda=zP^z$ to characterize the longitudinal separation. For brevity, the dependence on $\mu$, $a$, and $L$ is suppressed below.

\begin{figure}
    \centering
    \includegraphics[width=0.32\linewidth]{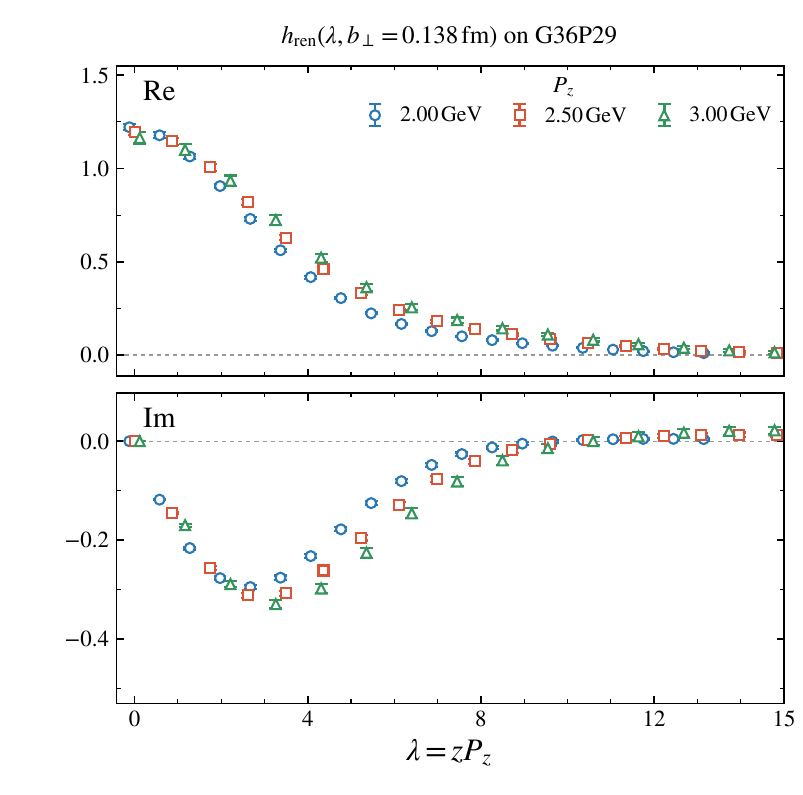}
    \includegraphics[width=0.32\linewidth]{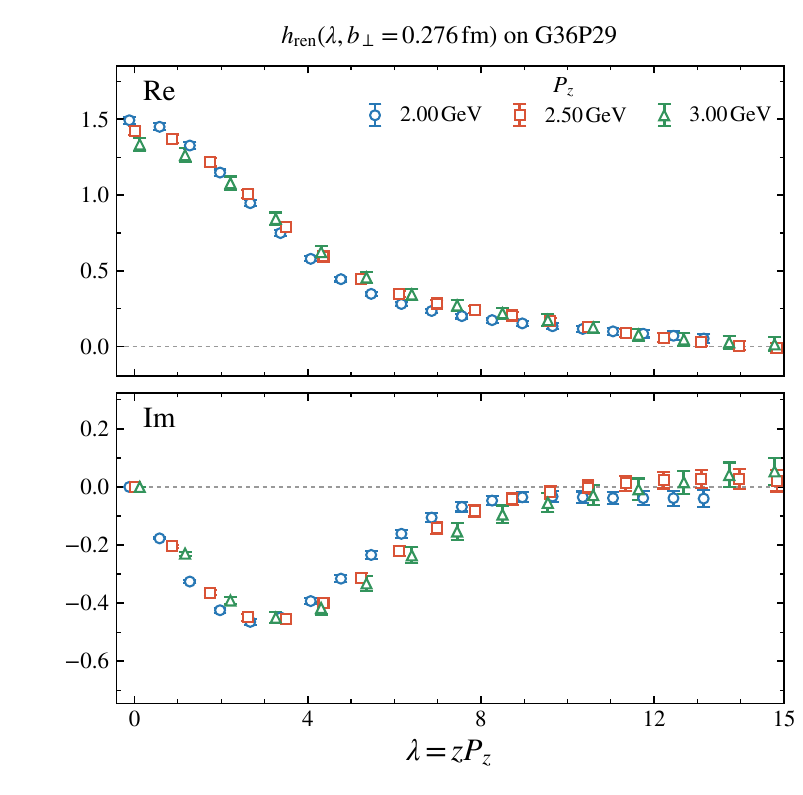}
    \includegraphics[width=0.32\linewidth]{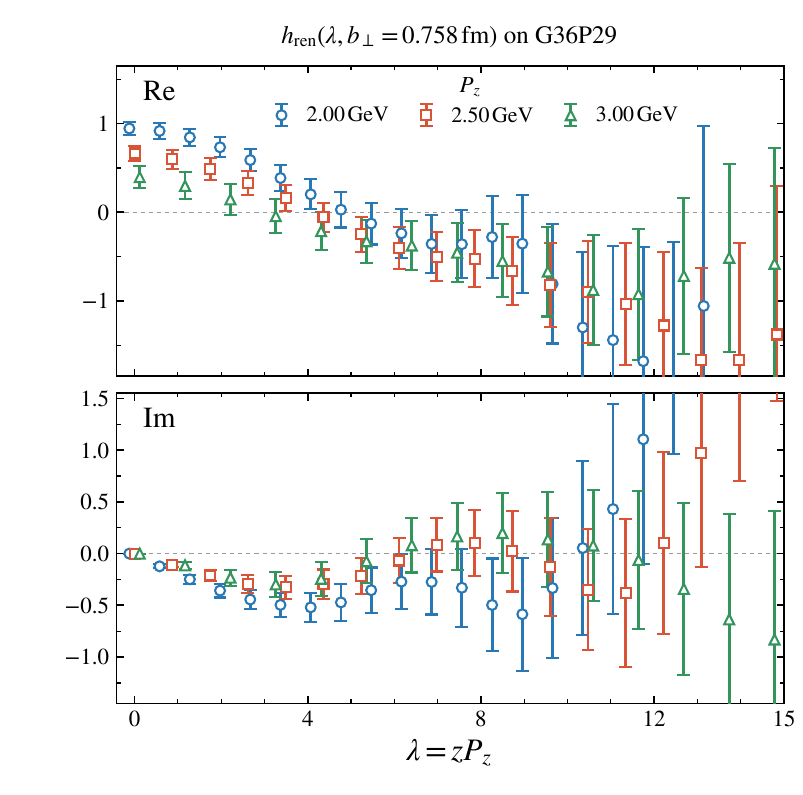}
    \includegraphics[width=0.32\linewidth]{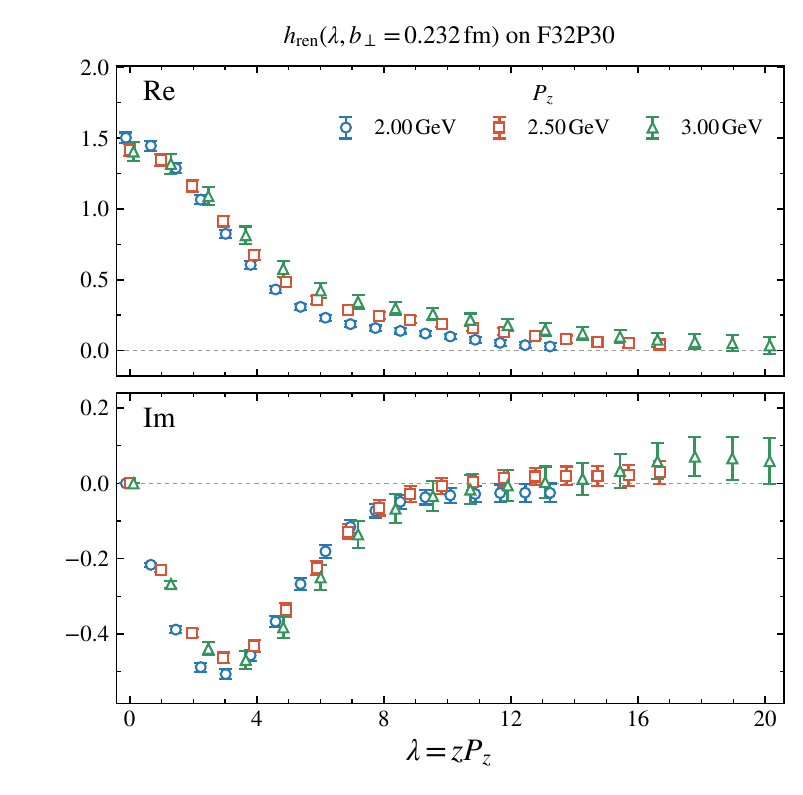}
    \includegraphics[width=0.32\linewidth]{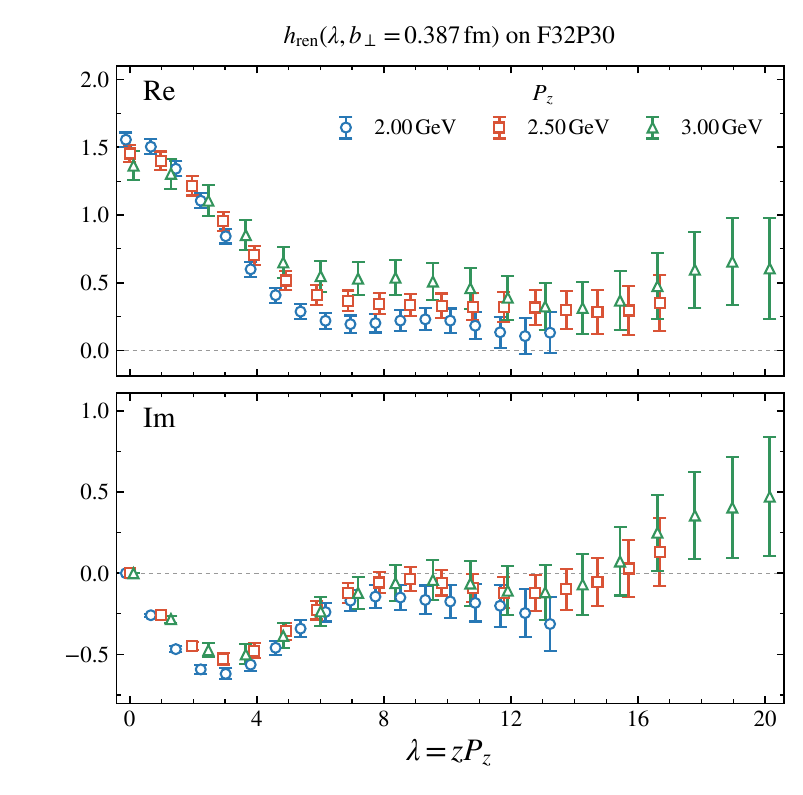}
    \includegraphics[width=0.32\linewidth]{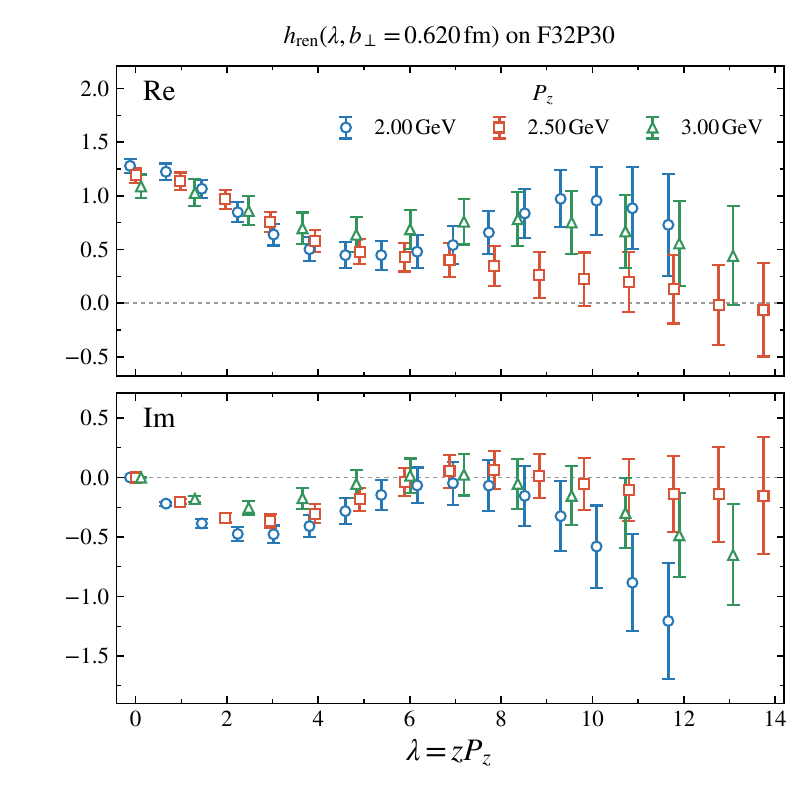}
    \includegraphics[width=0.32\linewidth]{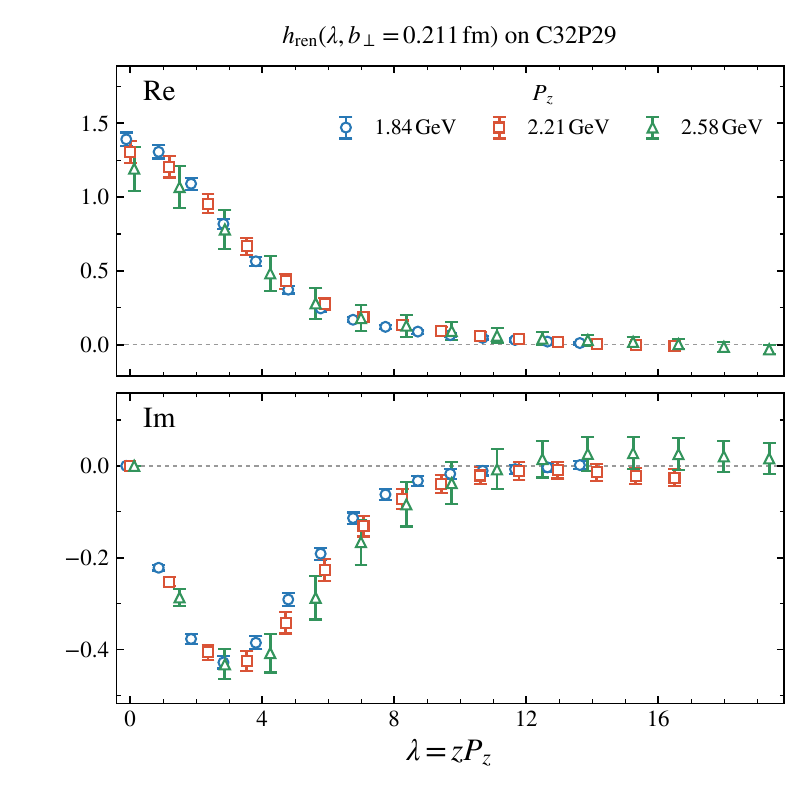}
    \includegraphics[width=0.32\linewidth]{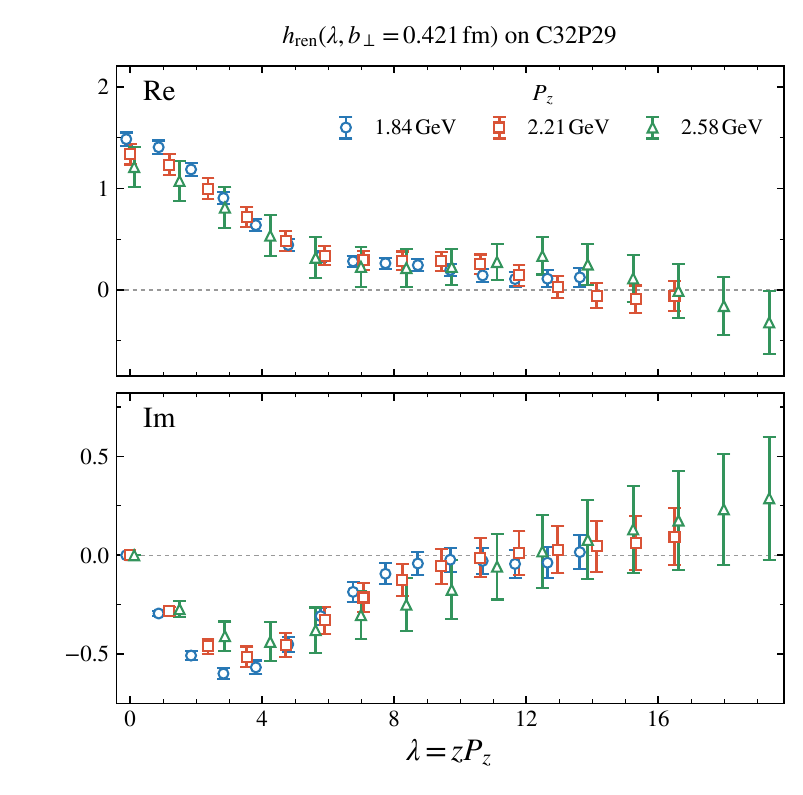}
    \includegraphics[width=0.32\linewidth]{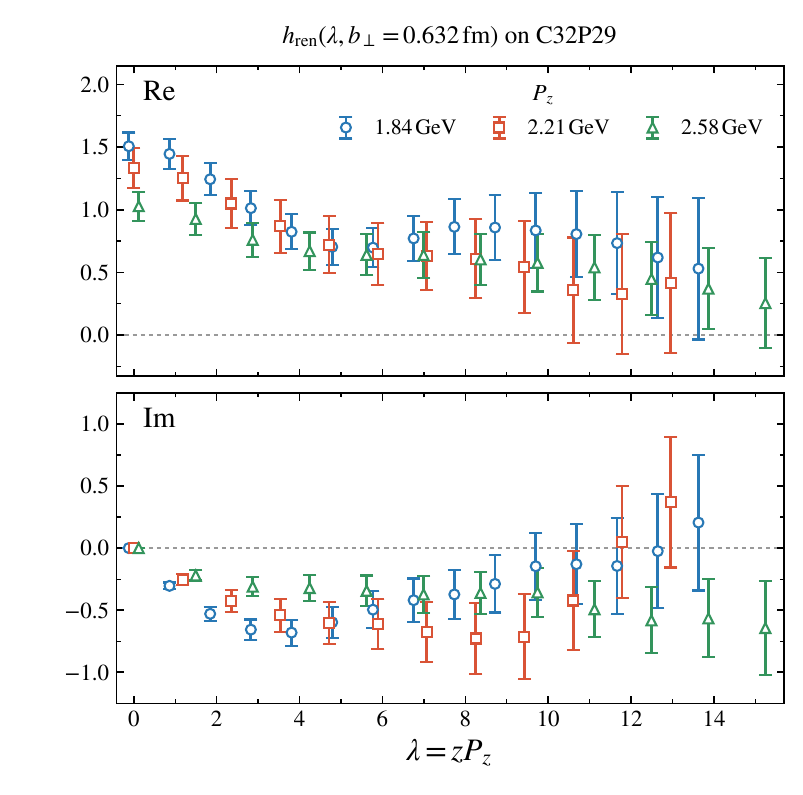}
    \includegraphics[width=0.32\linewidth]{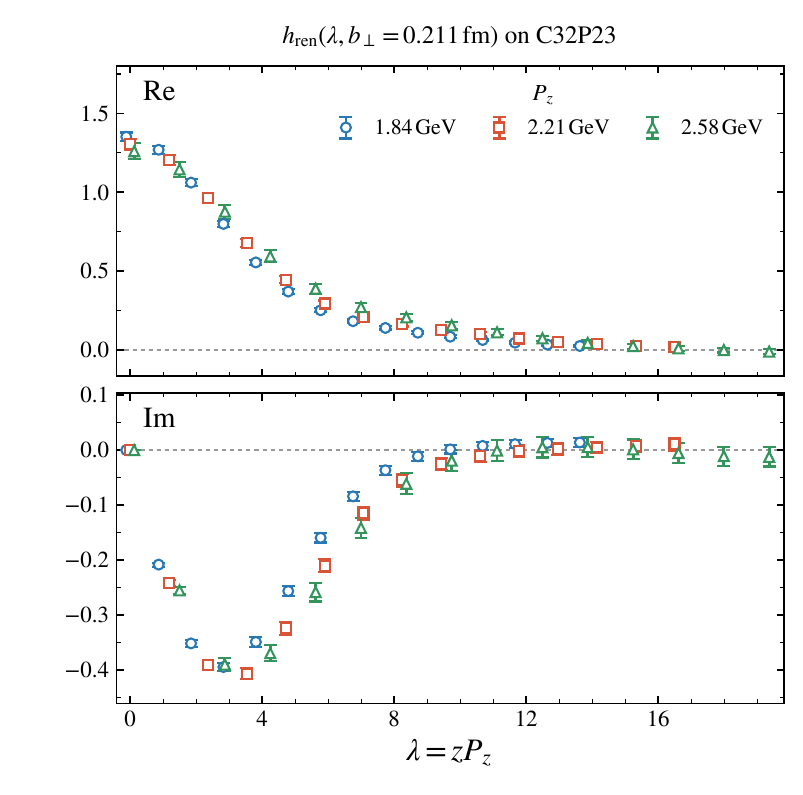}
    \includegraphics[width=0.32\linewidth]{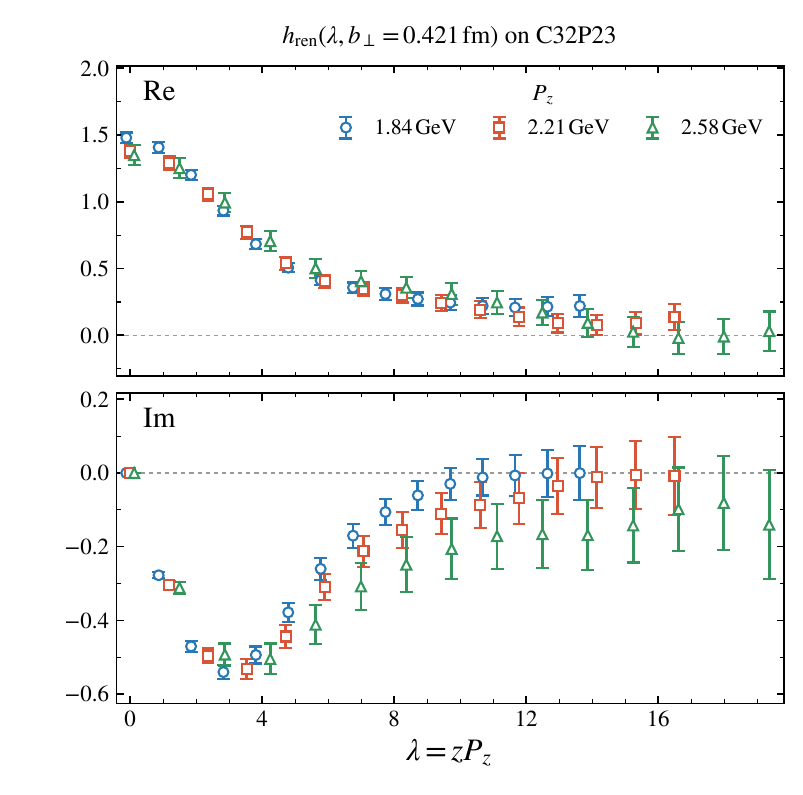}
    \includegraphics[width=0.32\linewidth]{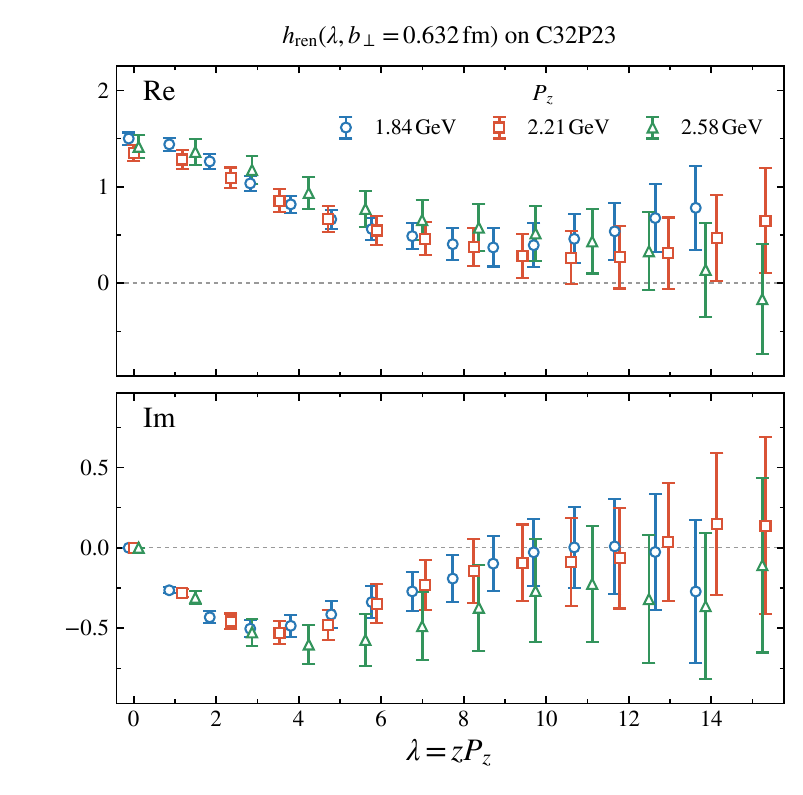}
    \caption{Real and imaginary parts of the renormalized matrix elements versus $\lambda=zP^z$ at $\mu=2\,\mathrm{GeV}$. Rows correspond to G36P29, F32P30, C32P29, and C32P23 (top to bottom). Transverse separations are indicated in the panels, and colors distinguish nucleon momenta.}
    \label{fig:renormalized-coordinate-space}
\end{figure}

\begin{figure}
    \centering
    \includegraphics[width=0.32\linewidth]{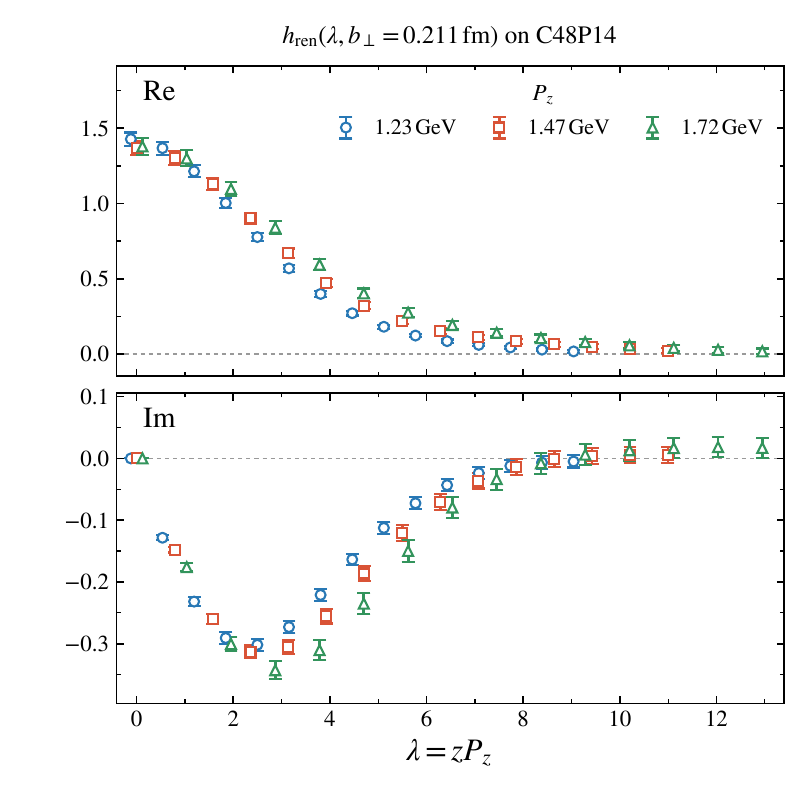}
    \includegraphics[width=0.32\linewidth]{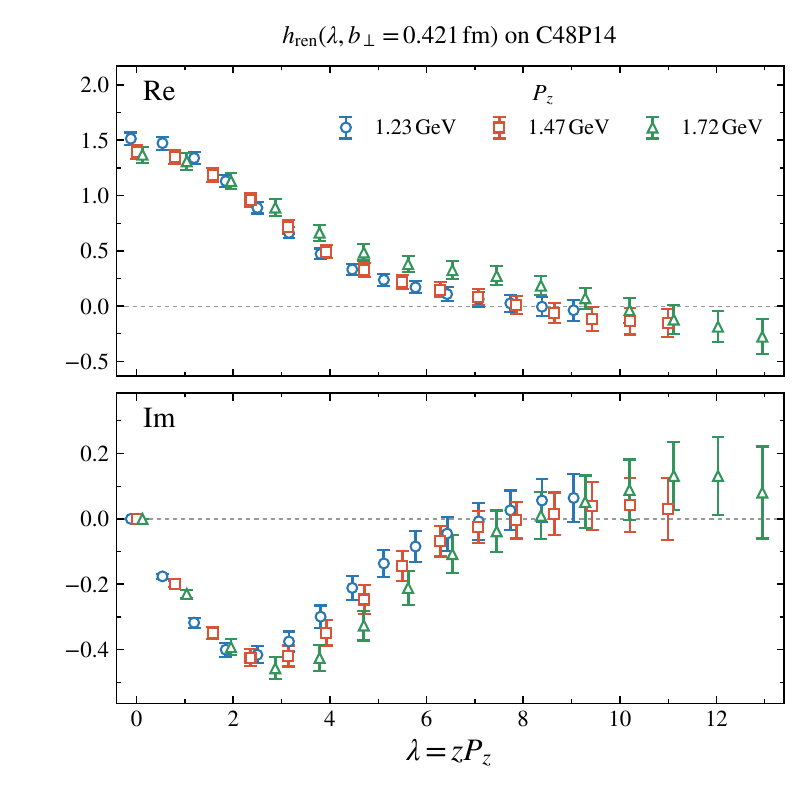}
    \includegraphics[width=0.32\linewidth]{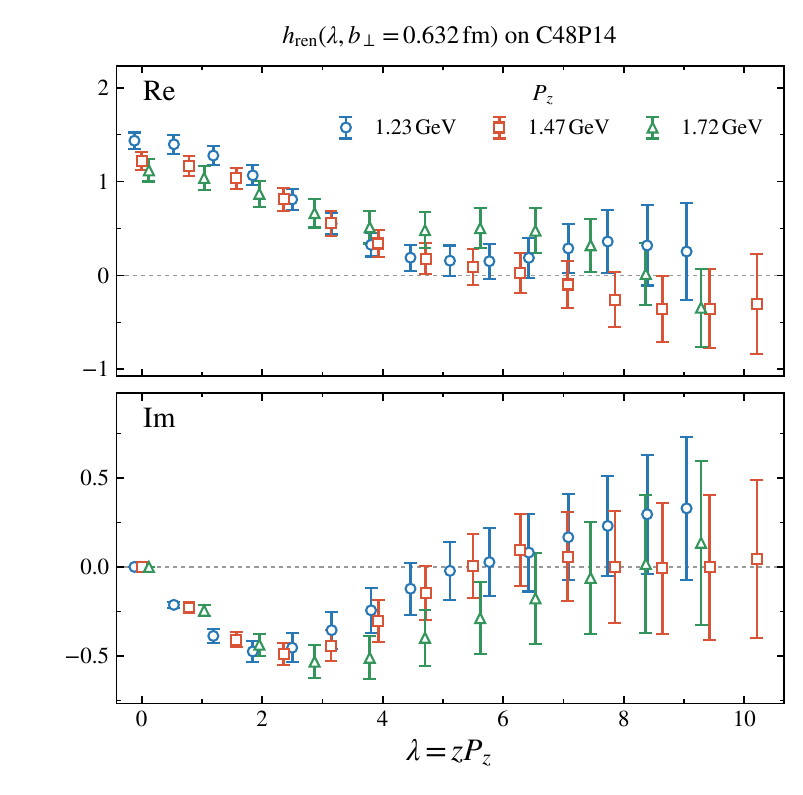}
    \caption{Same as Fig.~\ref{fig:renormalized-coordinate-space}, but for the physical-pion-mass ensemble C48P14.}
    \label{fig:renormalized-coordinate-space-phys}
\end{figure}

The real and imaginary parts of the renormalized matrix elements for all five ensembles are shown in Figs.~\ref{fig:renormalized-coordinate-space} and \ref{fig:renormalized-coordinate-space-phys}. At smaller $b_\perp$, the real part generally decreases with $\lambda$, while the imaginary part develops a negative minimum before approaching zero. Results at different nucleon momenta show broadly similar dependence on $\lambda$, with some residual momentum dependence. As $b_\perp$ and $\lambda$ increase, the statistical uncertainties become larger, making the long-distance behavior difficult to determine directly. We therefore reconstruct the large-$\lambda$ tail before performing the Fourier transform, as discussed in the next subsection.

\subsubsection{Large-$\lambda$ extrapolation and Fourier transform}
\label{sec:large-z-extrapolation}

The Fourier transform requires the renormalized matrix element over the full range of $\lambda=zP^z$. On the lattice, however, the signal becomes increasingly noisy at large $|z|$, and a sharp truncation at finite separation can introduce artificial oscillations in momentum space~\cite{Ji:2020brr,Ji:2020ect}. To extend the matrix elements beyond the region accessible in our calculation, we use the next-to-leading asymptotic (NLA) parametrization of Ref.~\cite{Ji:2026vir},
\begin{equation}
h_{\Gamma,\mathrm{NLA}}(z,P^z,b_\perp)
=
\left[
A_\Gamma e^{i\phi_\Gamma\operatorname{sgn}(z)}
+\frac{A'_\Gamma}{|z|}
e^{i\phi'_\Gamma\operatorname{sgn}(z)}
\right]
e^{-\Lambda_\Gamma|z|}.
\label{eq:nla_z}
\end{equation}
Here $A_\Gamma$, $A'_\Gamma$, $\phi_\Gamma$, $\phi'_\Gamma$, and $\Lambda_\Gamma$ are real fit parameters that depend on $P^z$ and $b_\perp$. The $1/|z|$ term accounts for the next-to-leading asymptotic contribution, while $\Lambda_\Gamma>0$ ensures that the matrix element vanishes at large distances. The sign-dependent phases preserve the Hermiticity relation $h_\Gamma(-z,P^z,b_\perp)=h_\Gamma^*(z,P^z,b_\perp)$~\cite{LatticePartonCollaborationLPC:2022myp}. We apply this parametrization only at sufficiently large $|z|$.

We fit the real and imaginary parts simultaneously over a long-distance interval where the lattice data remain statistically resolved. Beyond a chosen switching point, the fitted function is used to complete the matrix element before the Fourier transform. We estimate the associated systematic uncertainty by shifting the lower boundary of the fit interval by $\pm a$ and repeating the analysis, as summarized in Table~\ref{tab:systematic-uncertainties}.

\begin{figure}[htbp]
    \centering
    \includegraphics[width=0.32\linewidth]{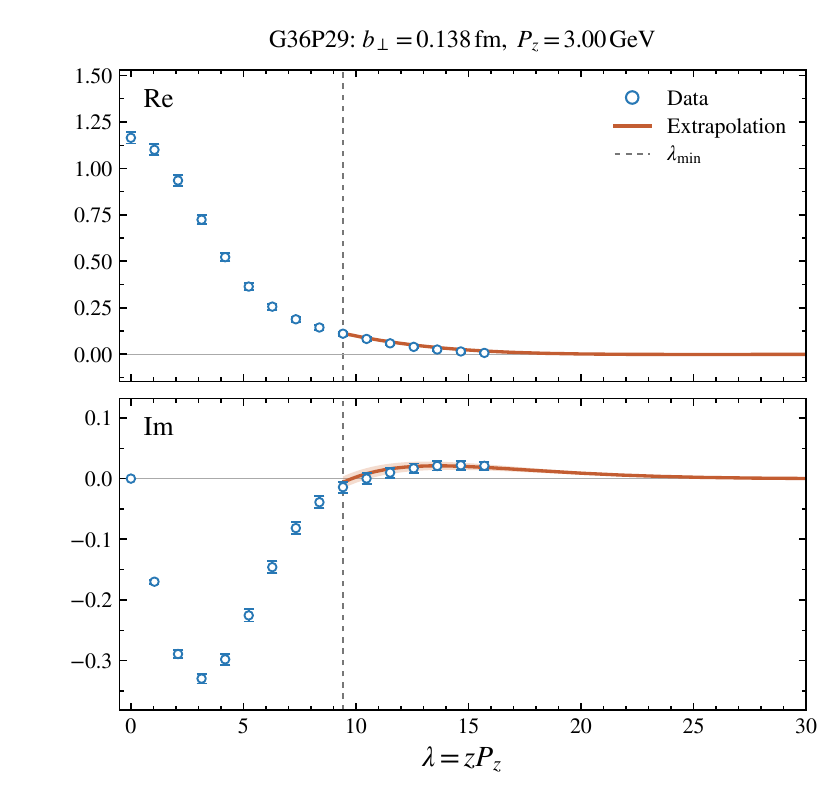}\hfill
    \includegraphics[width=0.32\linewidth]{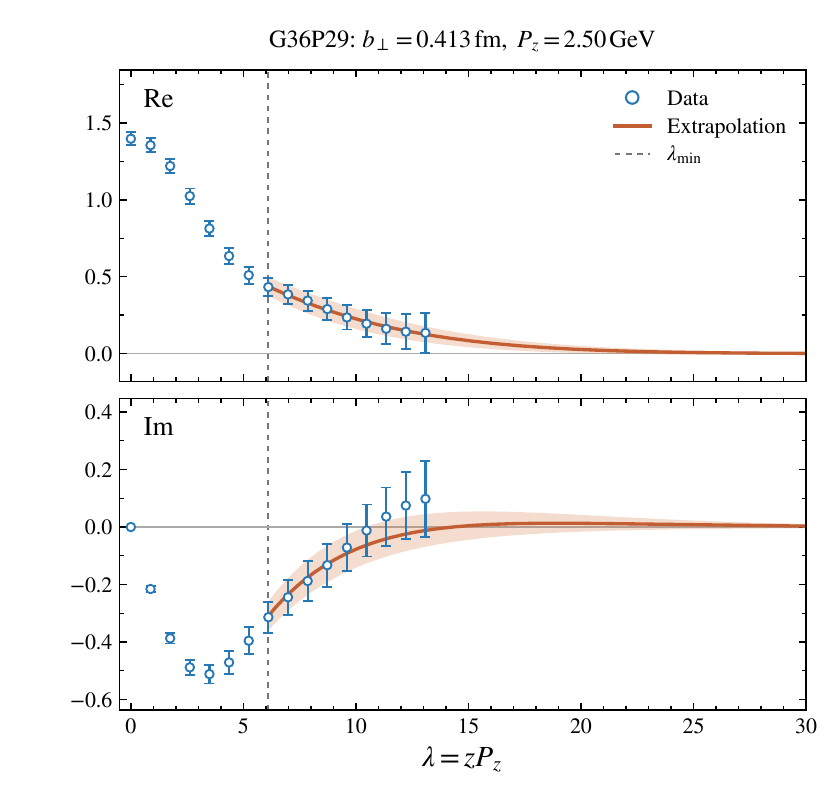}
    \includegraphics[width=0.32\linewidth]{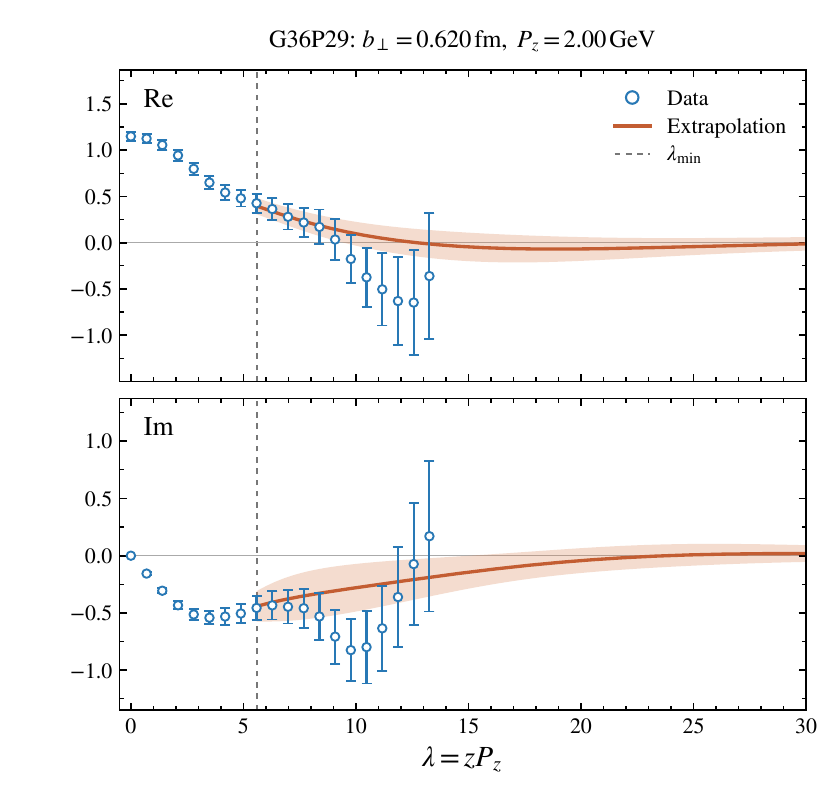}
    \includegraphics[width=0.32\linewidth]{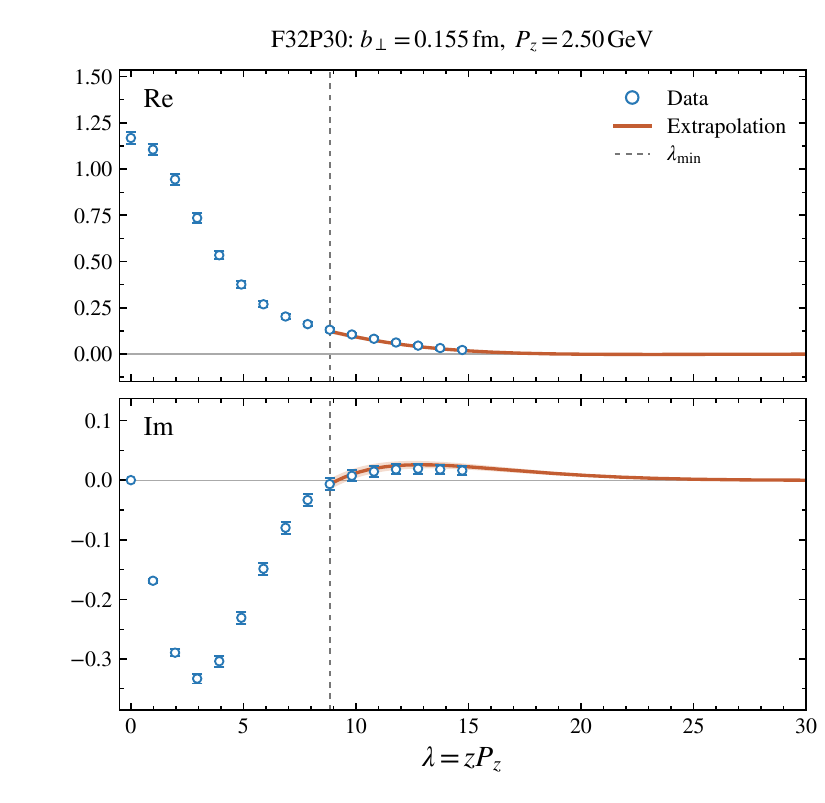}
    \includegraphics[width=0.32\linewidth]{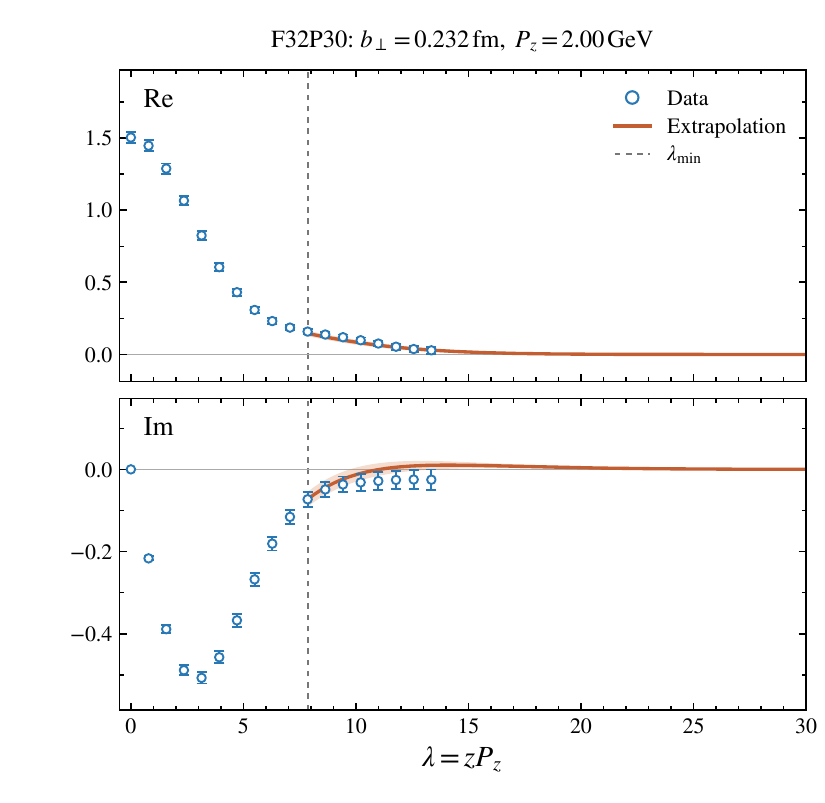}
    \includegraphics[width=0.32\linewidth]{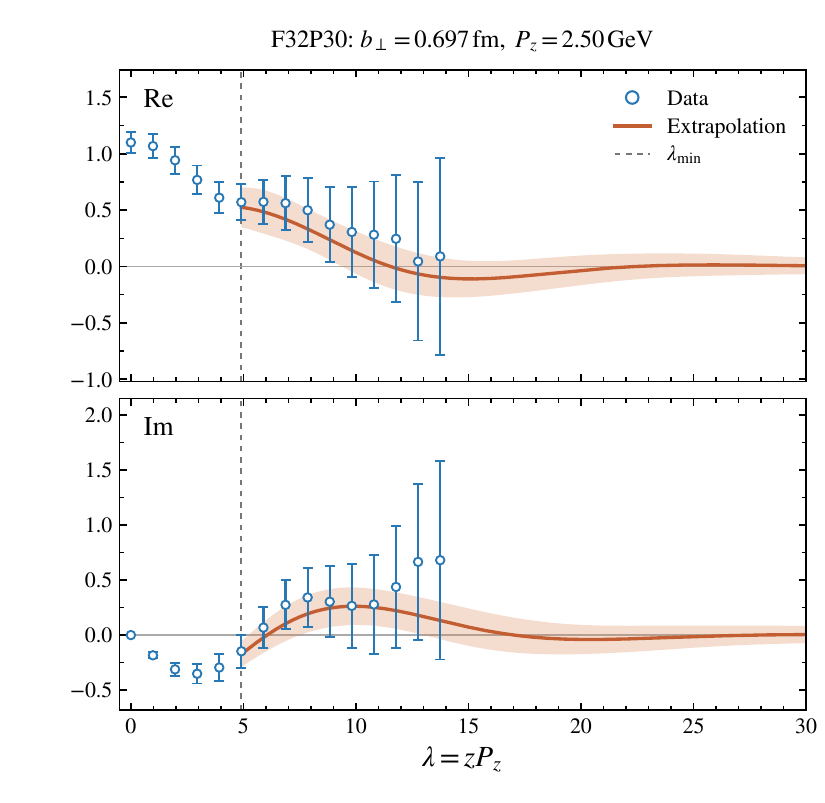}
    \includegraphics[width=0.32\linewidth]{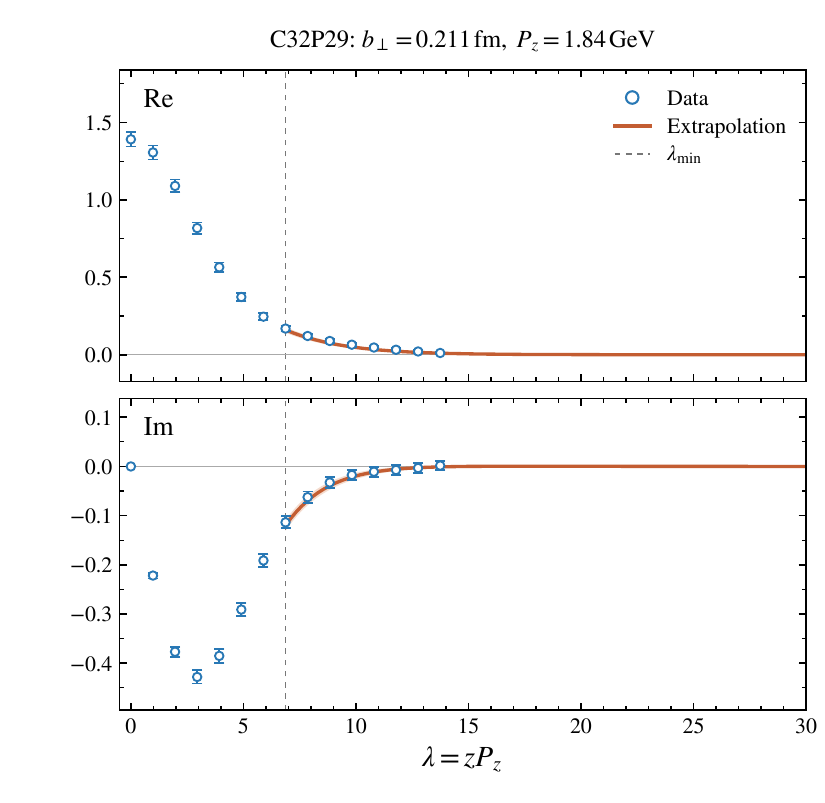}
    \includegraphics[width=0.32\linewidth]{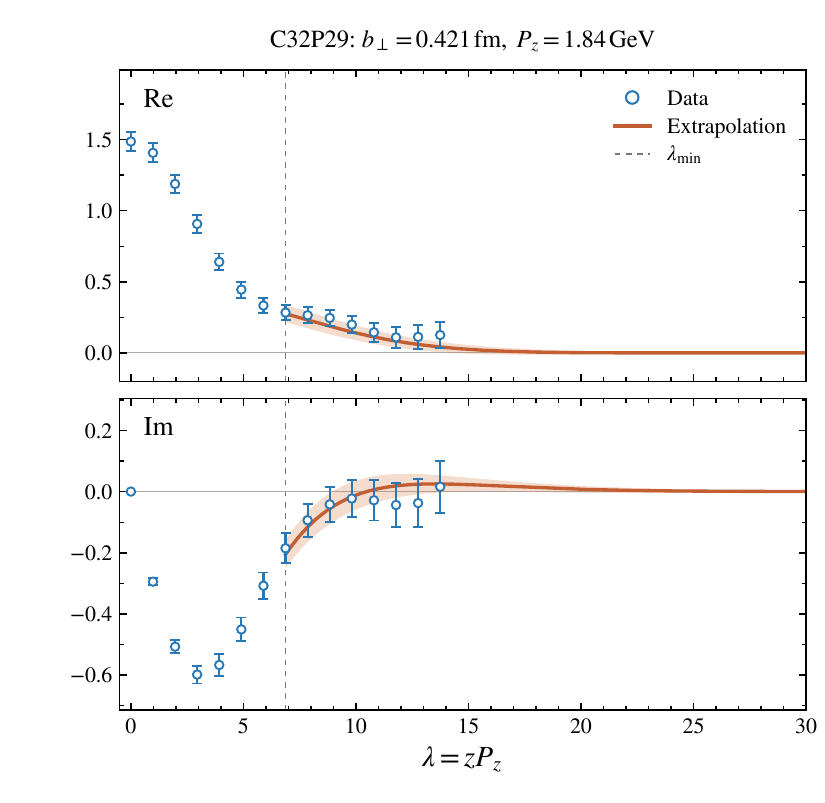}
    \includegraphics[width=0.32\linewidth]{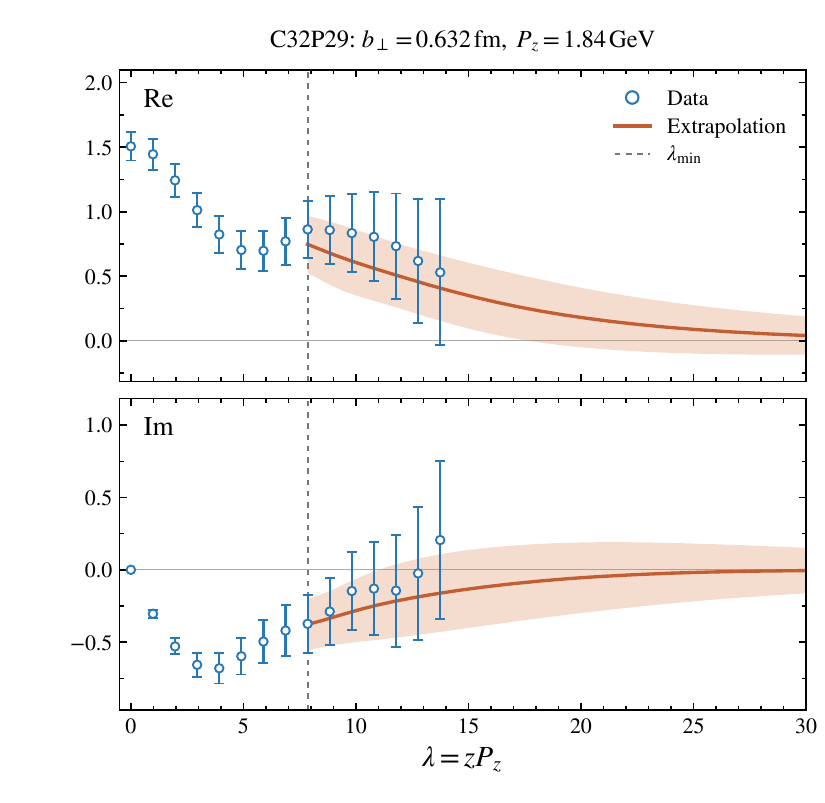}
    \includegraphics[width=0.32\linewidth]{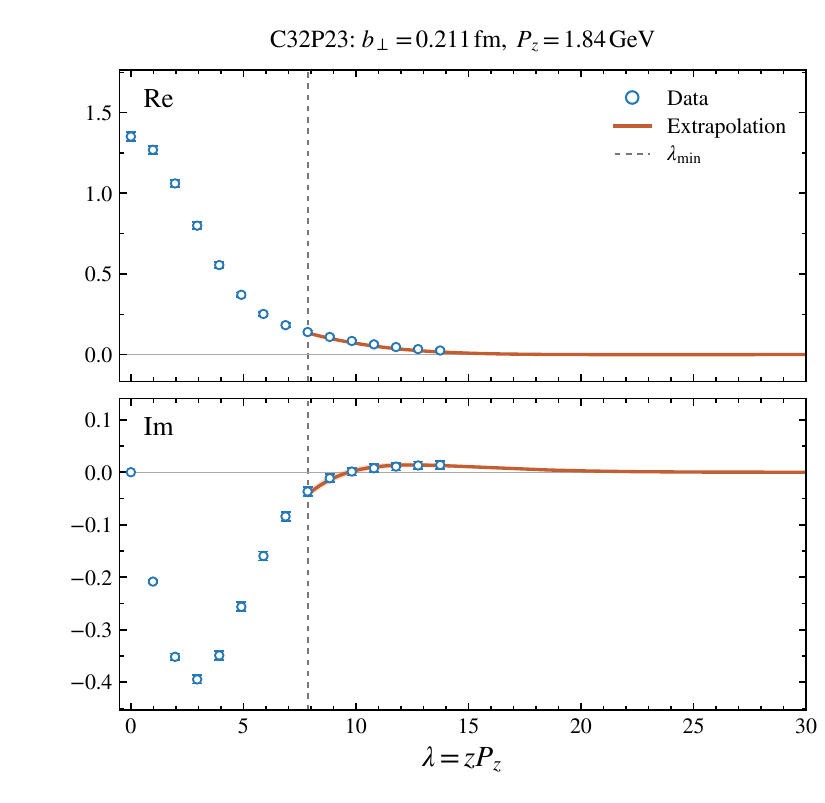}
    \includegraphics[width=0.32\linewidth]{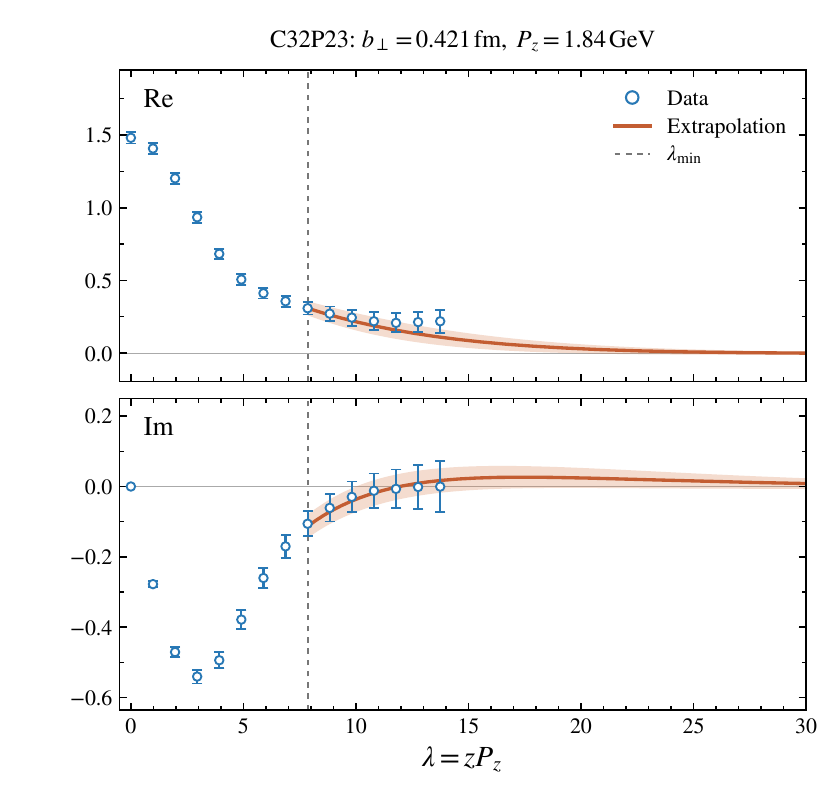}
    \includegraphics[width=0.32\linewidth]{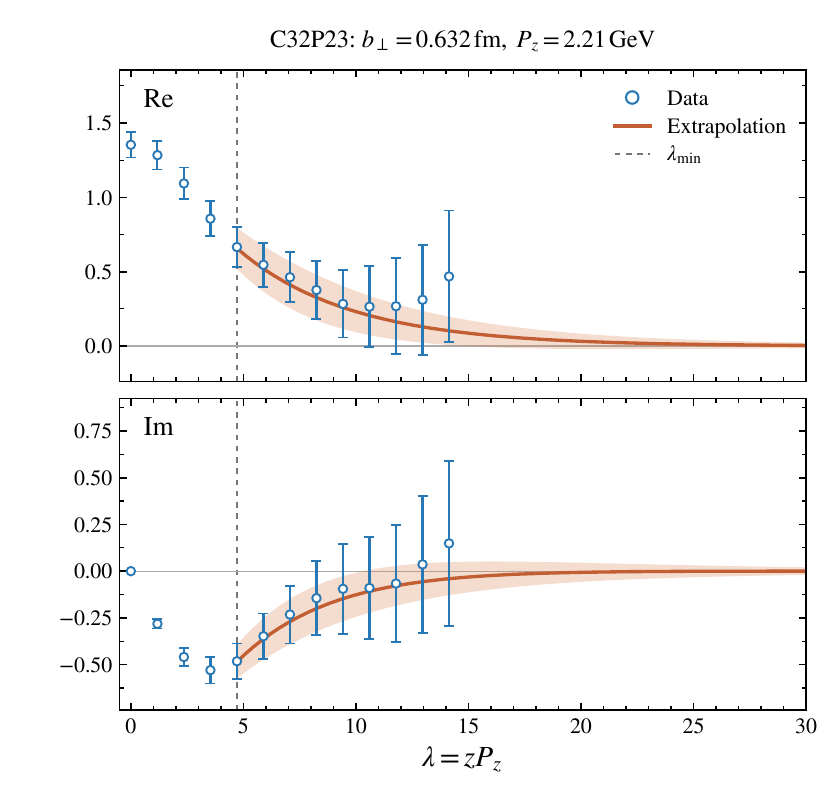}
    \caption{Large-$\lambda$ fits and extrapolations of the renormalized matrix elements. From top to bottom, the rows correspond to G36P29, F32P30, C32P29, and C32P23. Each pair of panels shows the real and imaginary parts. Symbols denote lattice data, and curves show the NLA fits and extrapolations.}
\label{fig:large-lambda-examples}
\end{figure}

\begin{figure}[htbp]
    \centering
    \includegraphics[width=0.32\linewidth]{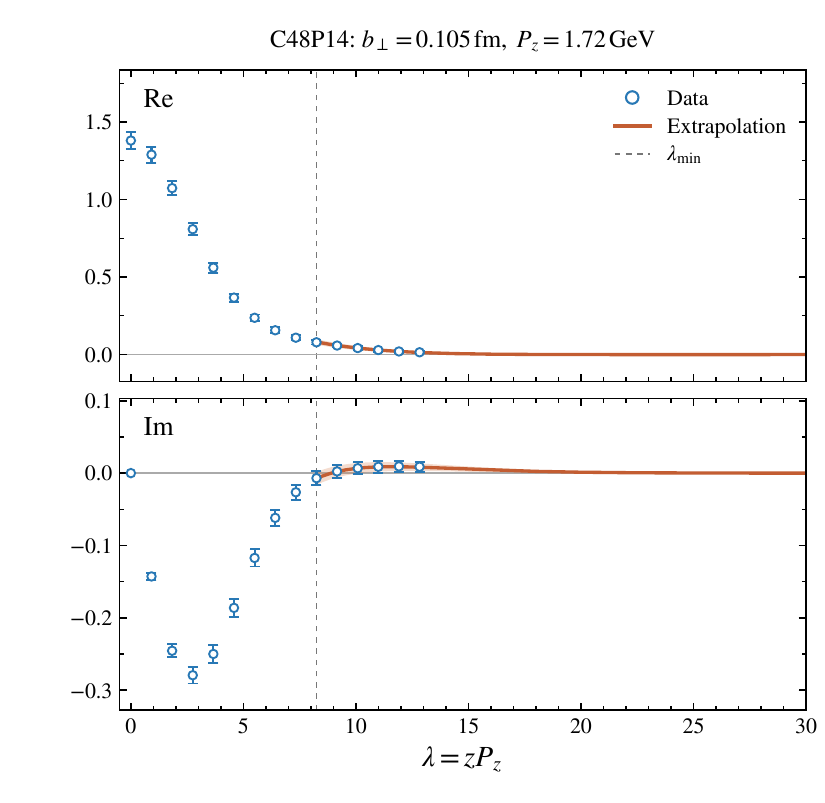}
    \includegraphics[width=0.32\linewidth]{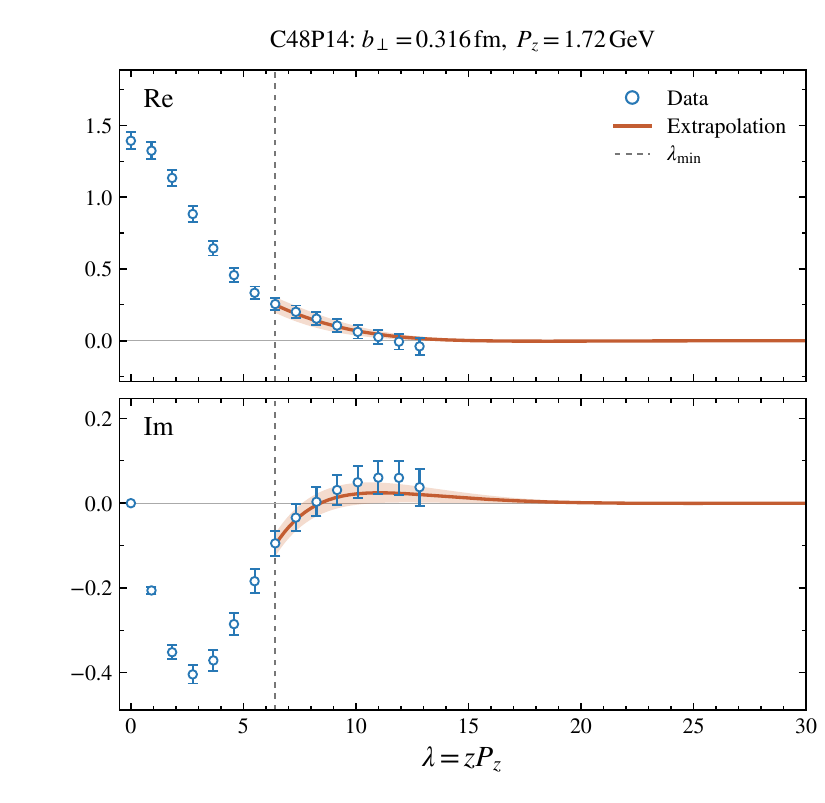}
    \includegraphics[width=0.32\linewidth]{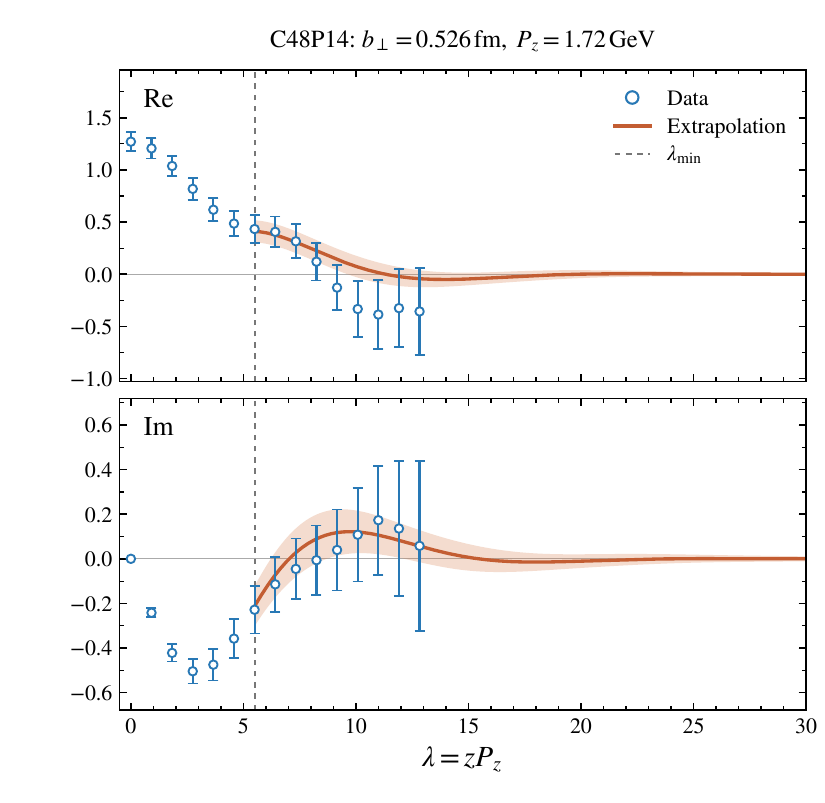}
    \caption{Same as Fig.~\ref{fig:large-lambda-examples}, but for the physical-pion-mass ensemble C48P14.}
\label{fig:large-lambda-examples-phys}
\end{figure}

Representative fits and extrapolations for all five ensembles are shown in Figs.~\ref{fig:large-lambda-examples} and \ref{fig:large-lambda-examples-phys}. The NLA parametrization describes the long-distance behavior of both the real and imaginary parts and extends the matrix elements smoothly toward zero. The uncertainties become larger where the long-distance lattice data are less precise, particularly at larger transverse separations.

\begin{figure}
    \centering
    \includegraphics[width=0.32\linewidth]{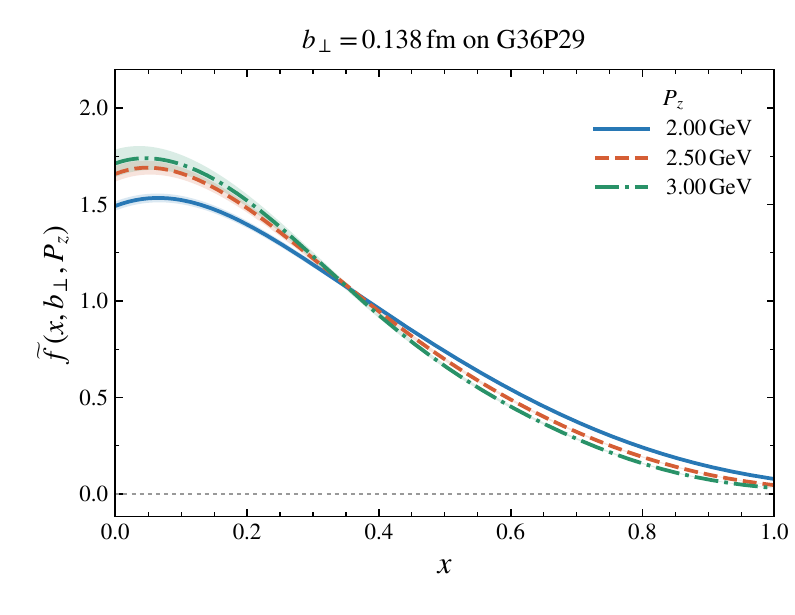}
    \includegraphics[width=0.32\linewidth]{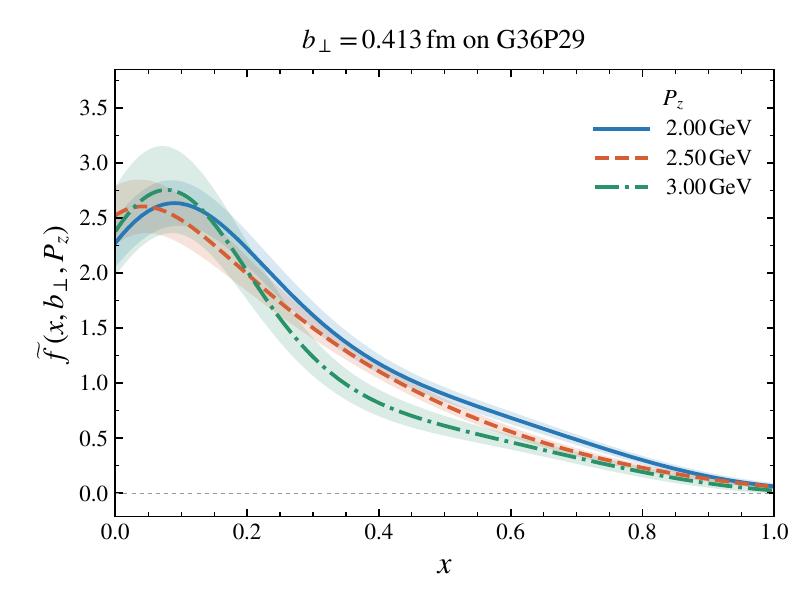}
    \includegraphics[width=0.32\linewidth]{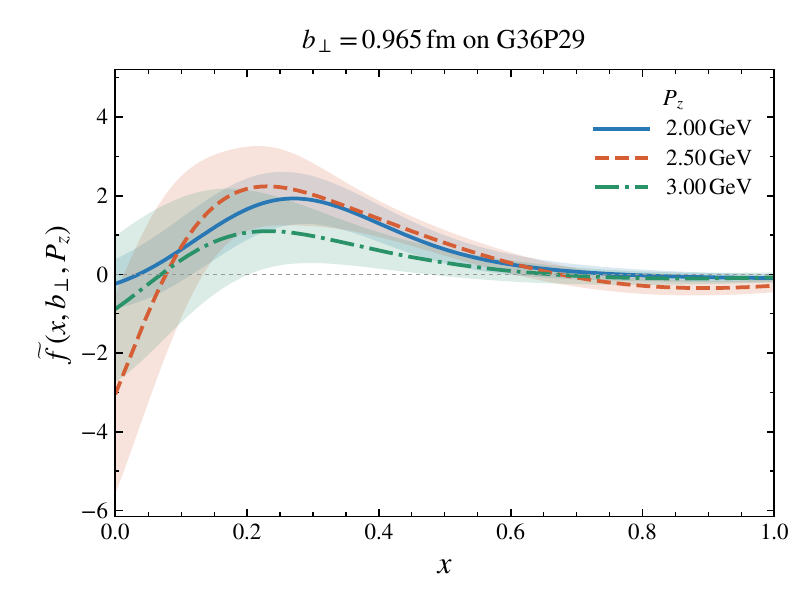}
    \includegraphics[width=0.32\linewidth]{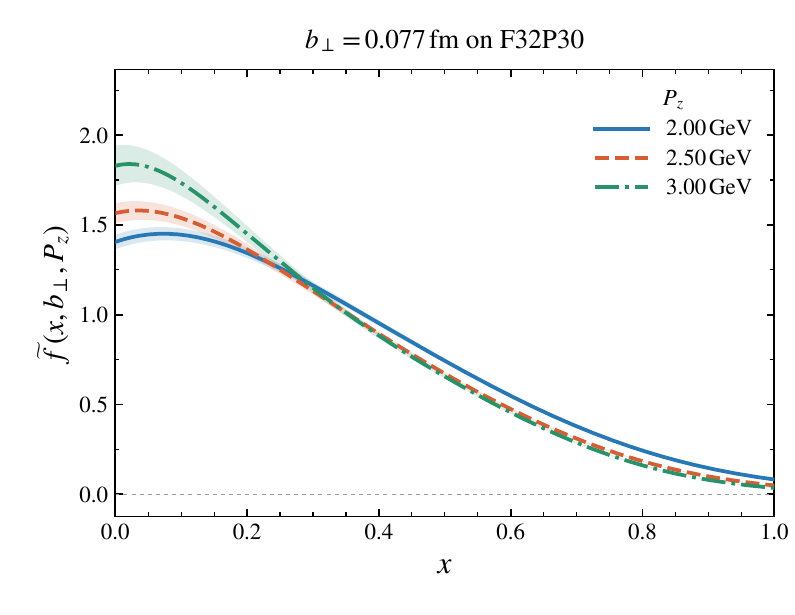}
    \includegraphics[width=0.32\linewidth]{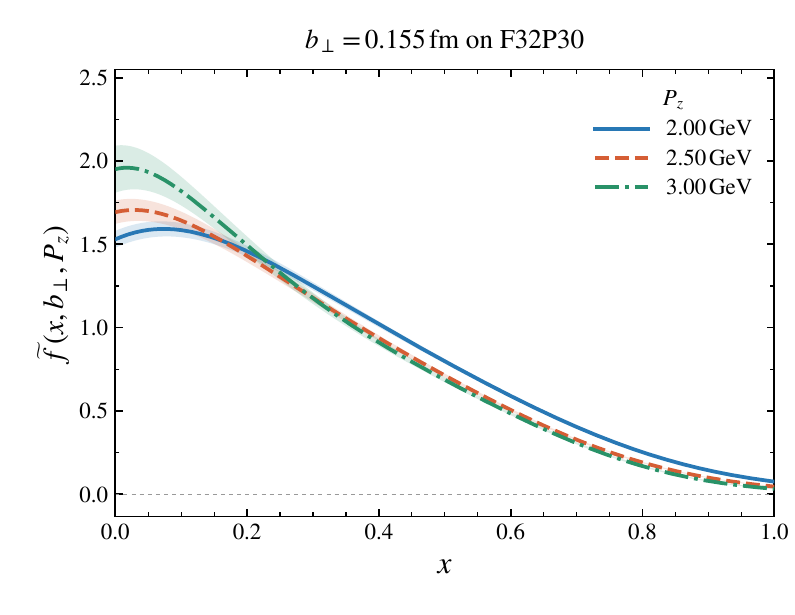}
    \includegraphics[width=0.32\linewidth]{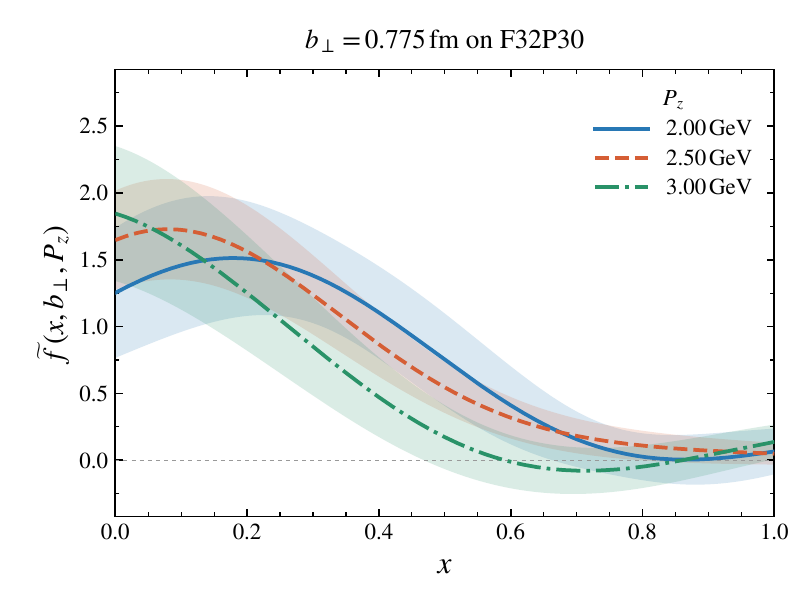}
    \includegraphics[width=0.32\linewidth]{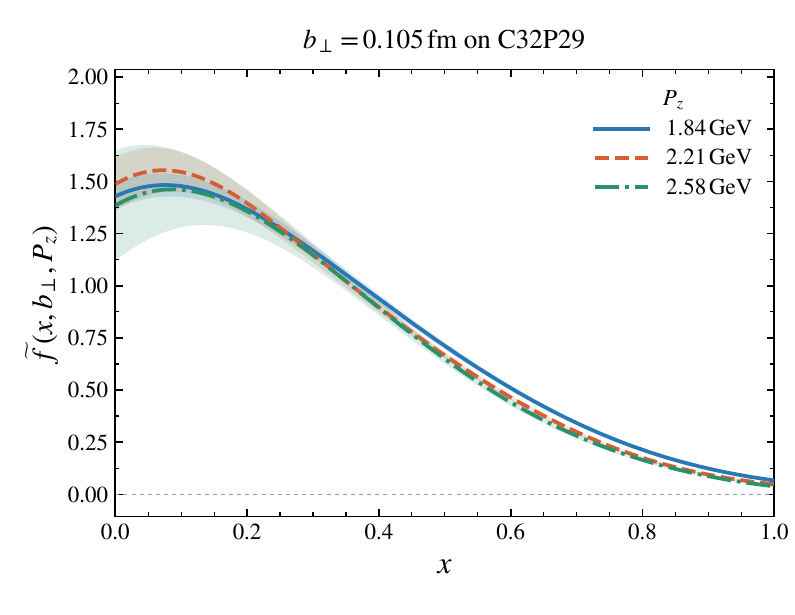}
    \includegraphics[width=0.32\linewidth]{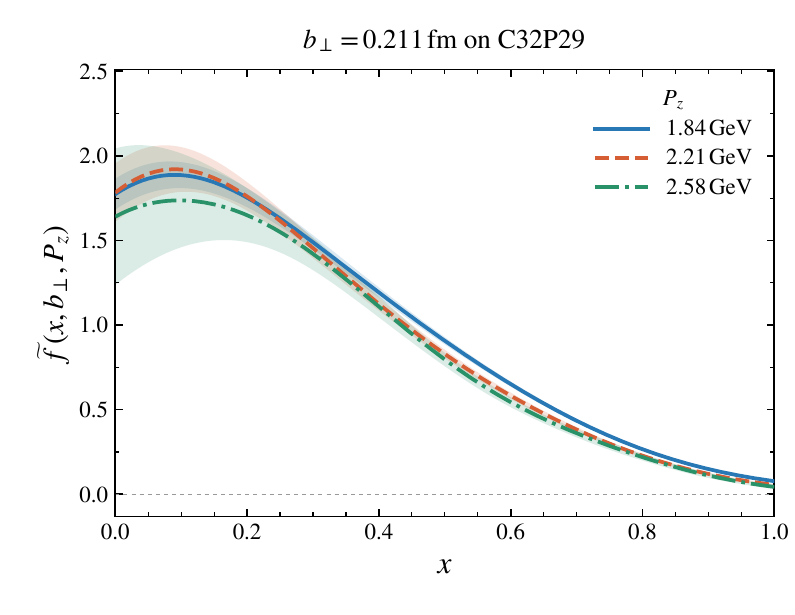}
    \includegraphics[width=0.32\linewidth]{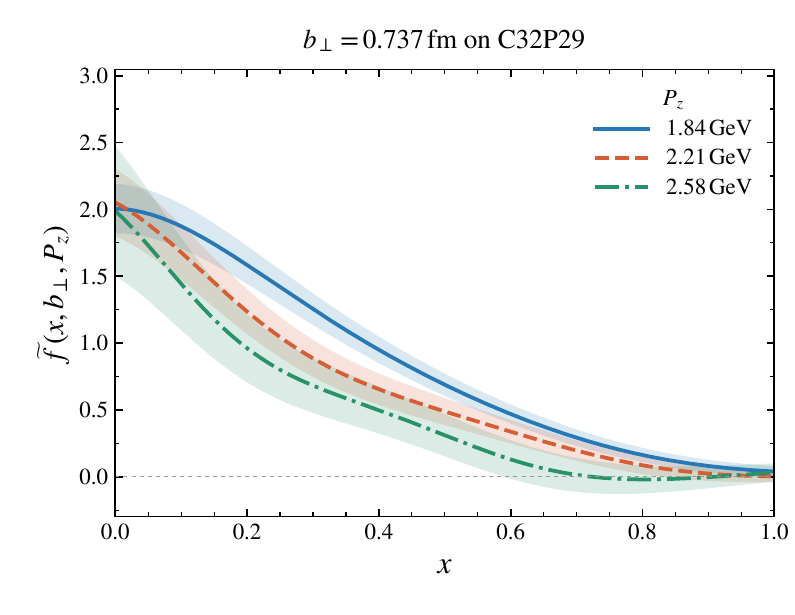}
    \includegraphics[width=0.32\linewidth]{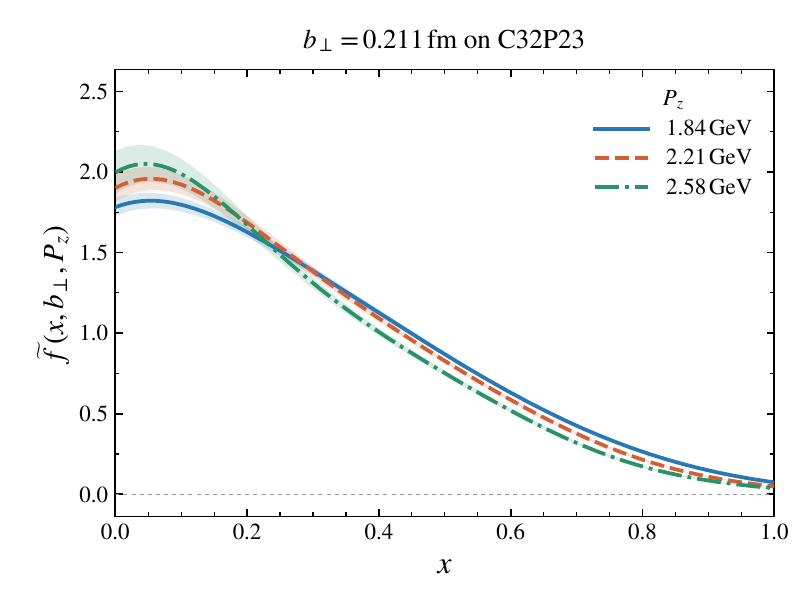}
    \includegraphics[width=0.32\linewidth]{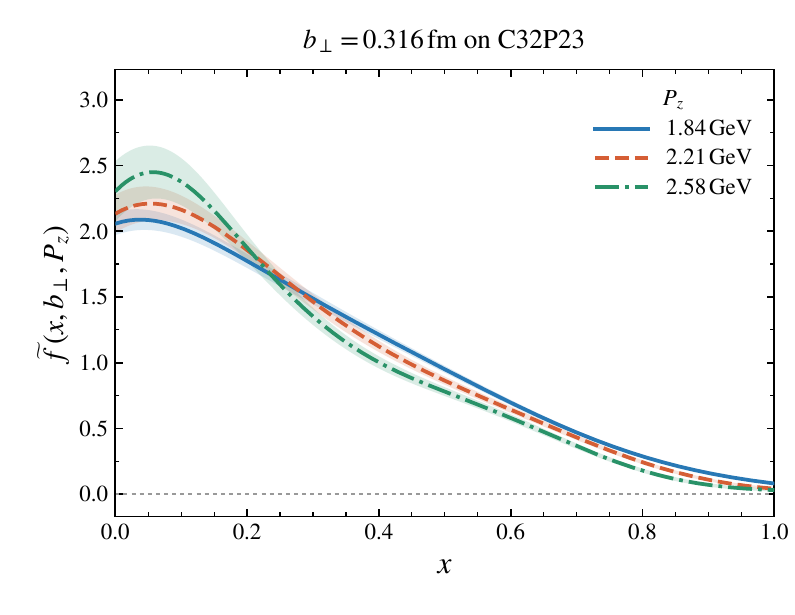}
    \includegraphics[width=0.32\linewidth]{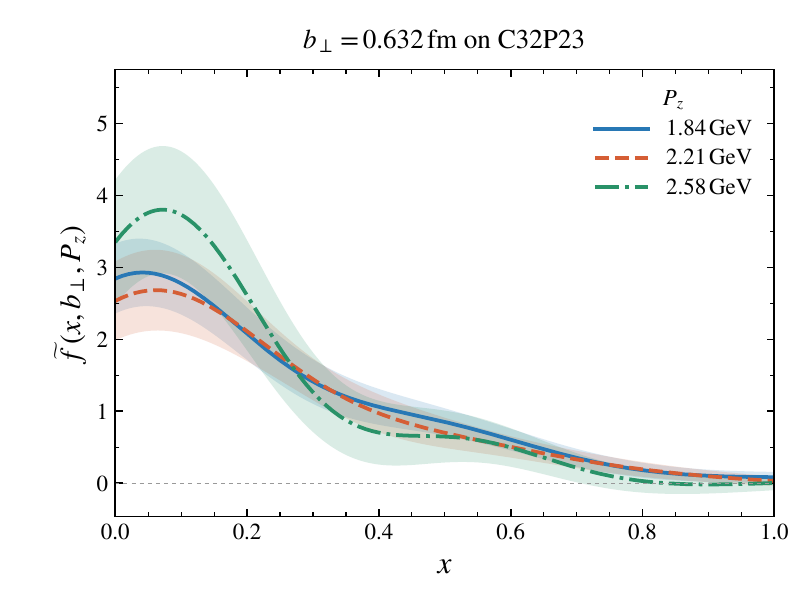}
    \includegraphics[width=0.32\linewidth]{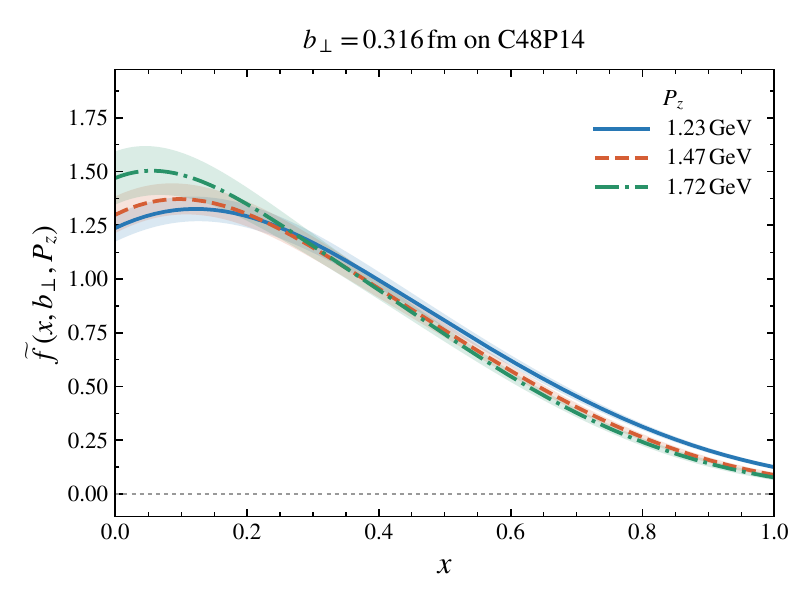}
    \includegraphics[width=0.32\linewidth]{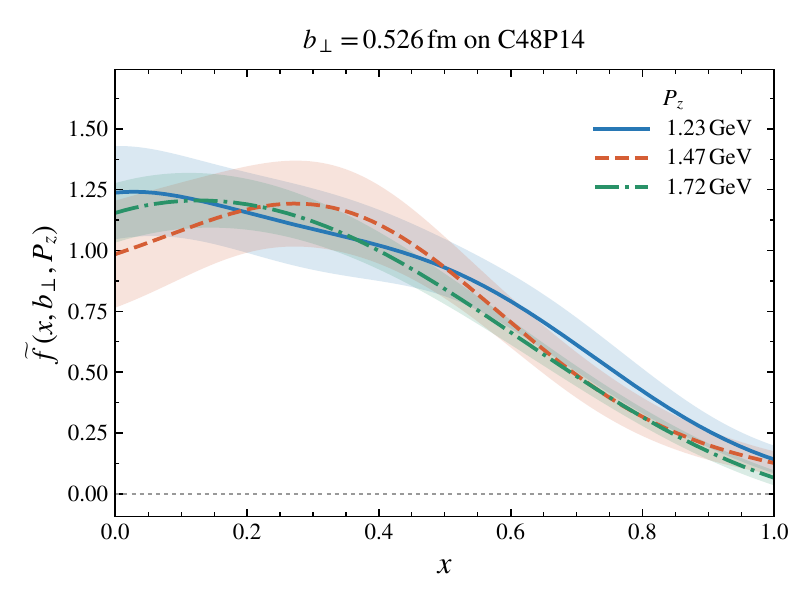}
    \includegraphics[width=0.32\linewidth]{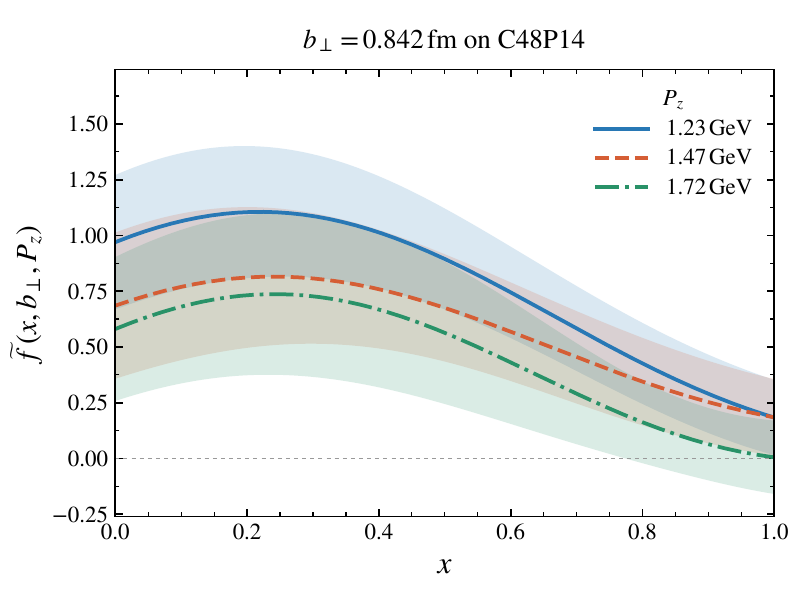}
    \caption{Unpolarized quasi-TMDPDFs in the positive-$x$ region at different transverse separations and nucleon momenta. From top to bottom, the rows correspond to G36P29, F32P30, C32P29, C32P23, and C48P14. Colors distinguish nucleon momenta, and bands indicate statistical uncertainties.}
\label{fig:quasi-tmdpdf-fourier}
\end{figure}

\begin{figure}
    \centering
    \includegraphics[width=0.32\linewidth]{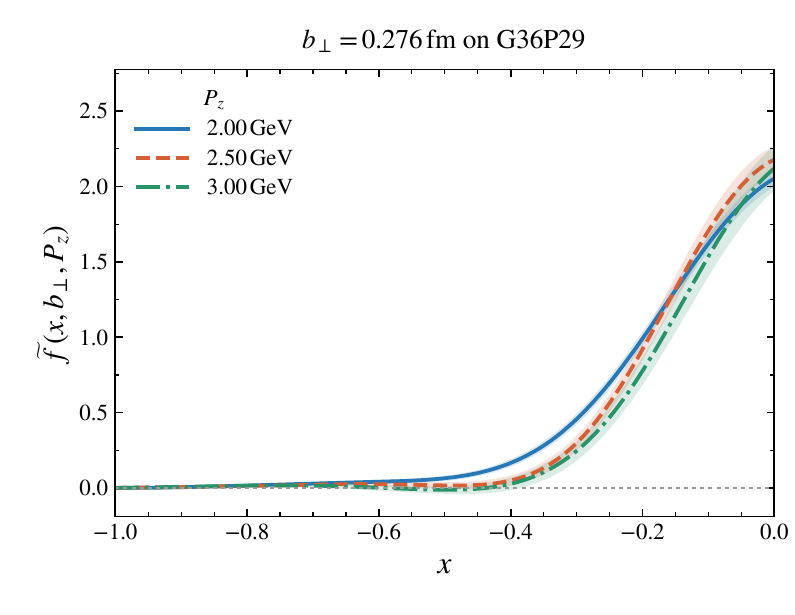}
    \includegraphics[width=0.32\linewidth]{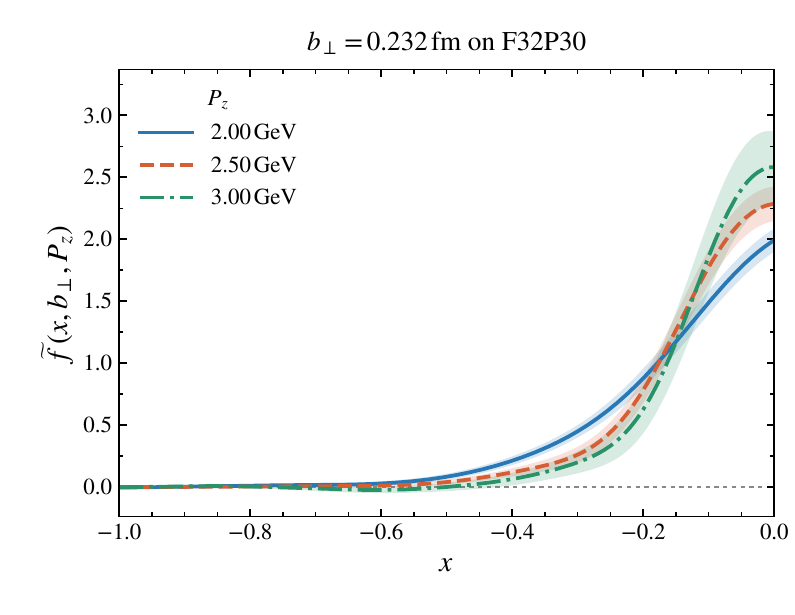}
    \includegraphics[width=0.32\linewidth]{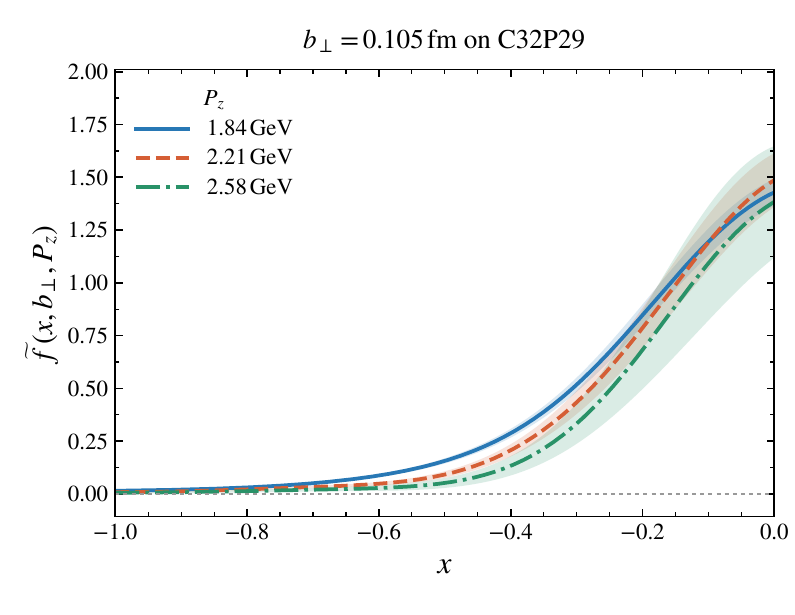}
    \caption{Unpolarized quasi-TMDPDFs in the negative-$x$ region for G36P29, F32P30, and C32P29 (left to right). Colors distinguish nucleon momenta, and bands indicate statistical uncertainties.}
\label{fig:quasi-tmdpdf-fourier-neg}
\end{figure}

We then Fourier transform the renormalized matrix elements, including their fitted long-distance tails, following the convention in Eq.~\eqref{eq:quasi-definition}. The resulting quasi-TMDPDFs are shown in Figs.~\ref{fig:quasi-tmdpdf-fourier} and \ref{fig:quasi-tmdpdf-fourier-neg}. The positive-$x$ distributions generally decrease toward $x=1$, while the negative-$x$ contributions are smaller and concentrated at relatively small $|x|$. The uncertainties increase at larger $b_\perp$, reflecting the reduced precision of the coordinate-space matrix elements. These quasi-TMDPDFs are subsequently matched to the physical distributions using Eq.~\eqref{eq:matching}. The extraction near $x=0$ remains limited by finite-momentum effects and the validity of the LaMET expansion~\cite{Ji:2013dva,Ji:2020ect}.

\subsubsection{Collins--Soper kernel on the G36P29 ensemble}
\label{sec:g36-csk}

\begin{figure}[htbp]
\centering
\includegraphics[width=0.5\linewidth]{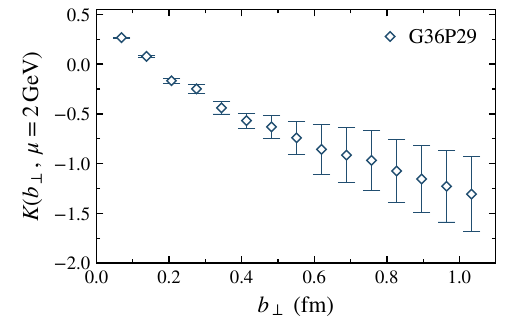}
\caption{Collins--Soper kernel $K(b_\perp,\mu)$ on the G36P29 ensemble at $\mu=2\,\mathrm{GeV}$, extrapolated to $P^z\to\infty$.}
\label{fig:g36-csk}
\end{figure}

We extract the Collins--Soper kernel on the G36P29 ensemble from the quasi-TMD wave-function data of Ref.~\cite{LPC:2026yzr}, following the analysis and finite-momentum extrapolation procedure described in Ref.~\cite{Tan:2025ofx}. The resulting kernel at $\mu=2\,\mathrm{GeV}$, extrapolated to $P^z\to\infty$, is shown in Fig.~\ref{fig:g36-csk}. This result is used in the LaMET matching of the quasi-TMDPDFs on the same ensemble.

\FloatBarrier

\subsection{Lattice results for light-cone TMDPDFs}
\label{sec:light-cone-results}

\subsubsection{Light-cone TMDPDFs on individual ensembles}

We obtain the light-cone TMDPDFs on each ensemble by applying the LaMET matching relation in Eq.~\eqref{eq:matching} to the quasi-TMDPDFs. The matching incorporates the NNLO hard coefficient~\cite{delRio:2023pse,Ji:2023pba}, together with the nonperturbatively determined intrinsic soft function and Collins--Soper kernel~\cite{Tan:2025ofx}. The resulting distributions are evaluated at common renormalization and rapidity scales, but still contain finite lattice-spacing, pion-mass, and nucleon-momentum effects.

\begin{figure}
    \centering
    \includegraphics[width=0.32\linewidth]{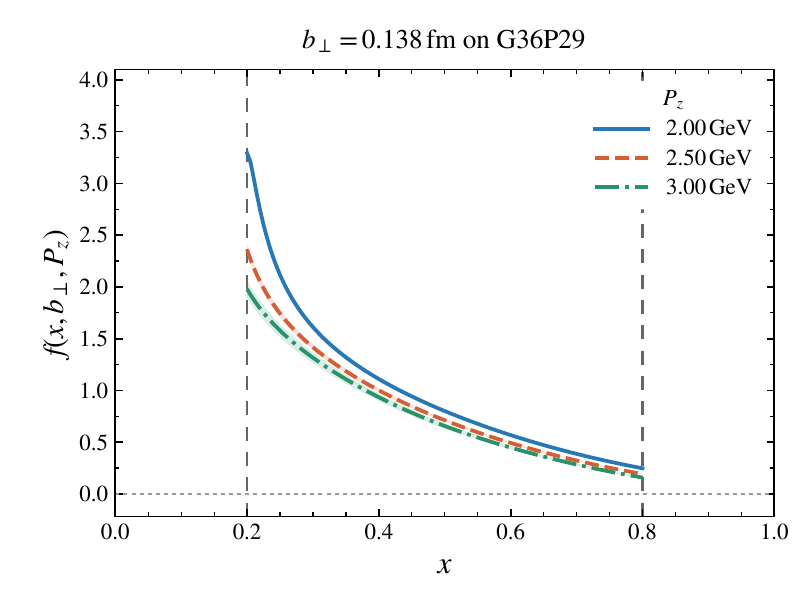}
    \includegraphics[width=0.32\linewidth]{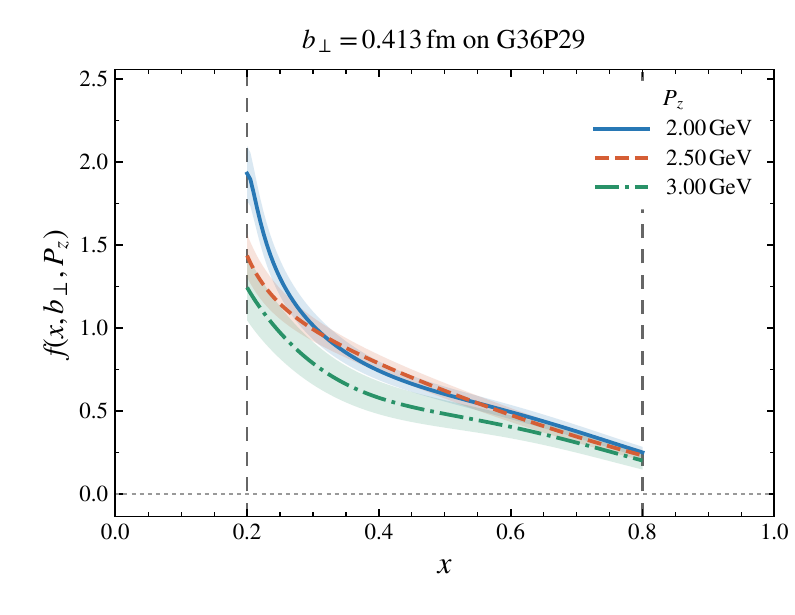}
    \includegraphics[width=0.32\linewidth]{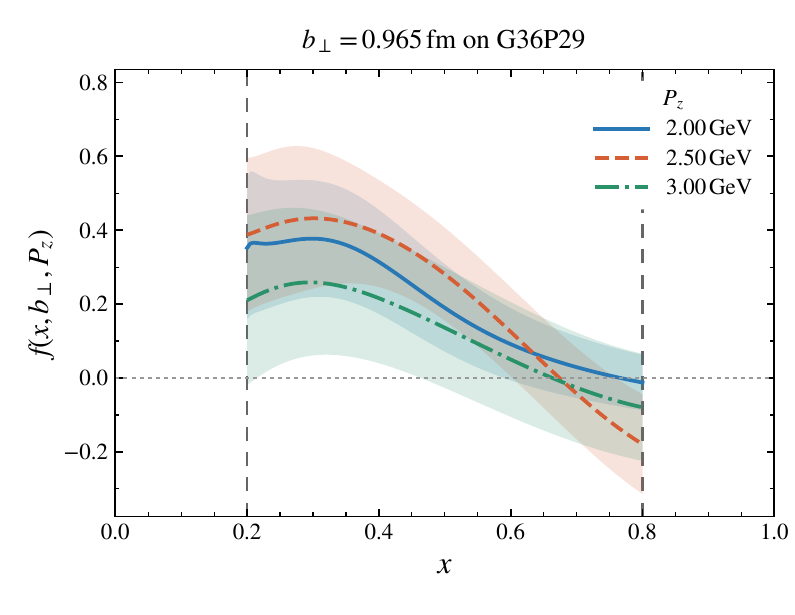}
    \includegraphics[width=0.32\linewidth]{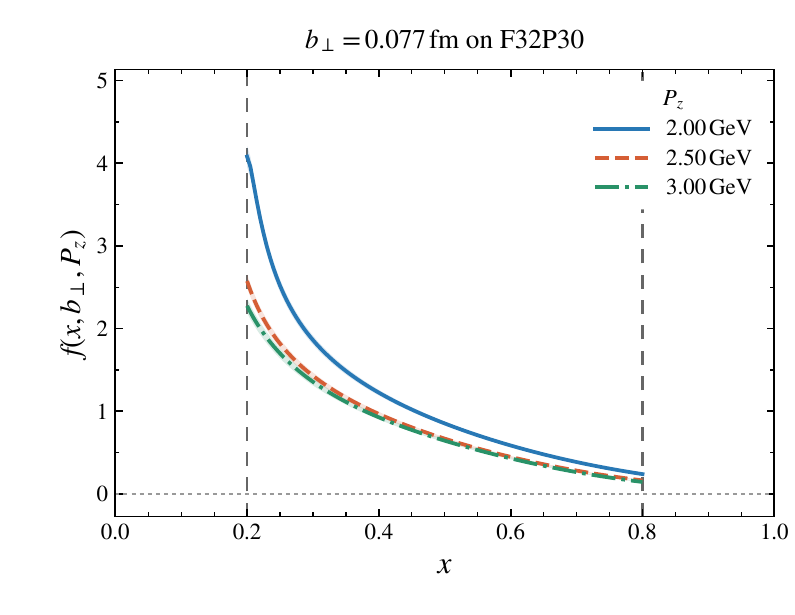}
    \includegraphics[width=0.32\linewidth]{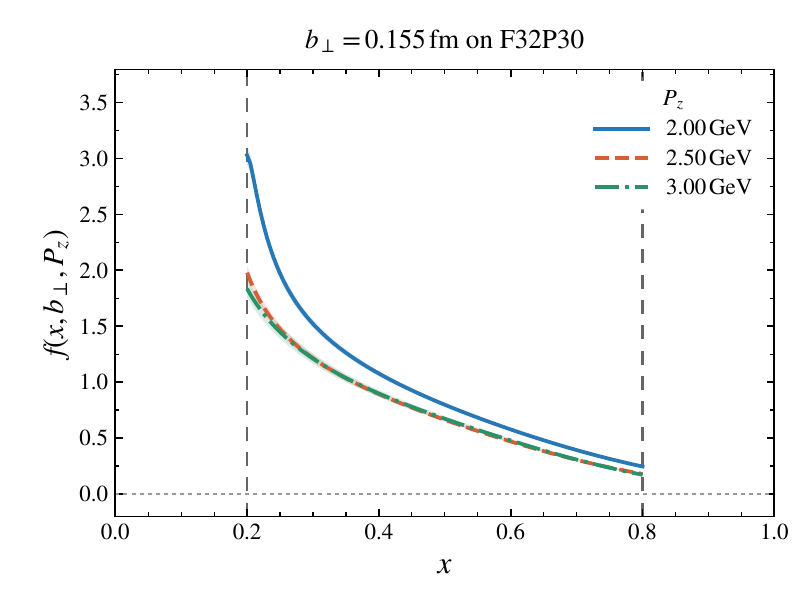}
    \includegraphics[width=0.32\linewidth]{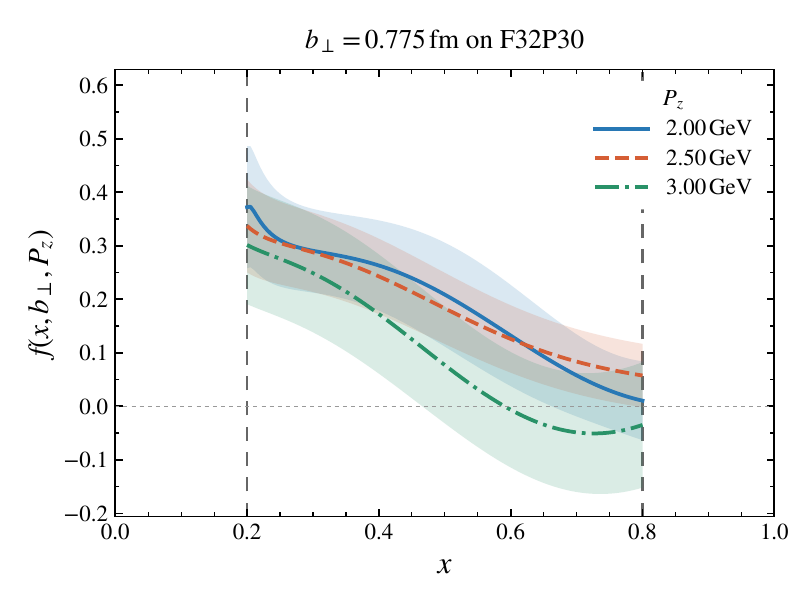}
    \includegraphics[width=0.32\linewidth]{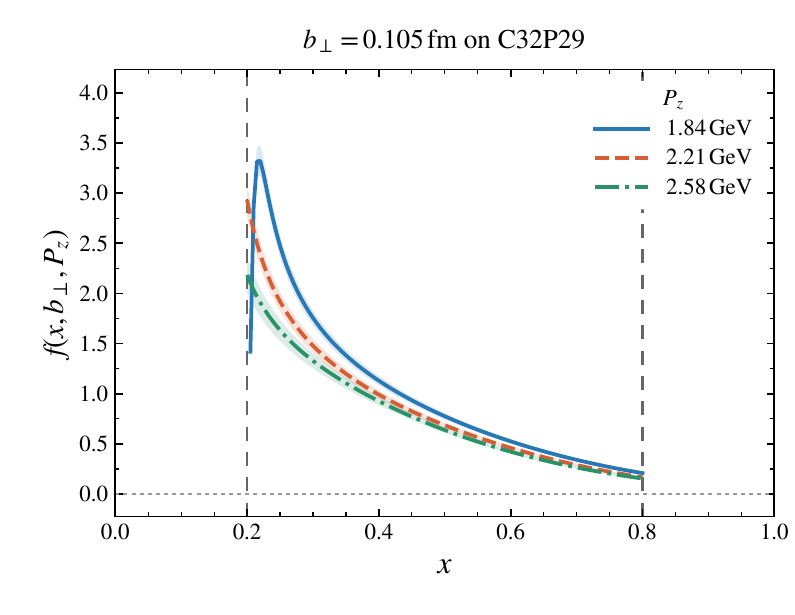}
    \includegraphics[width=0.32\linewidth]{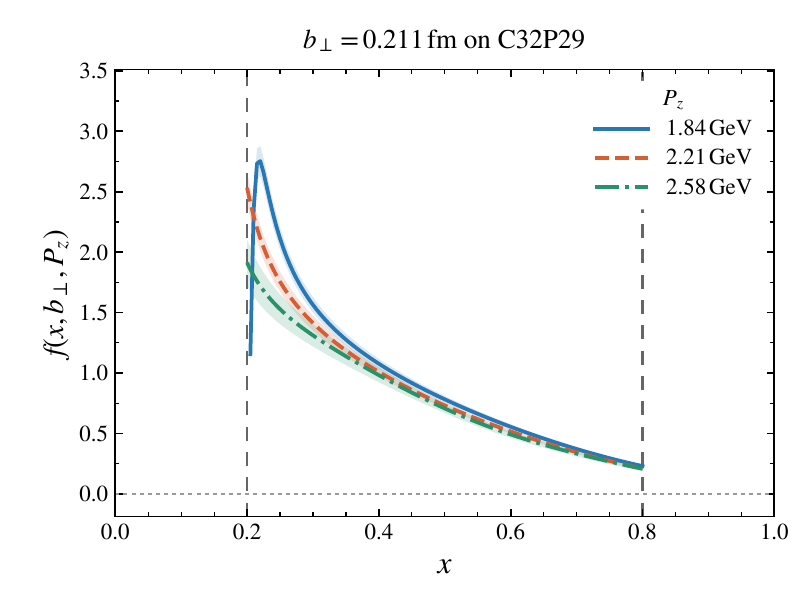}
    \includegraphics[width=0.32\linewidth]{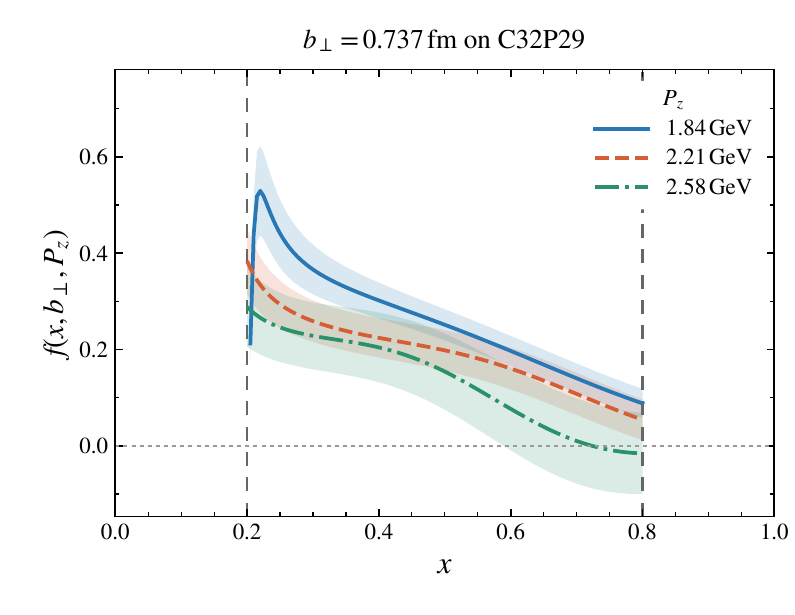}
    \includegraphics[width=0.32\linewidth]{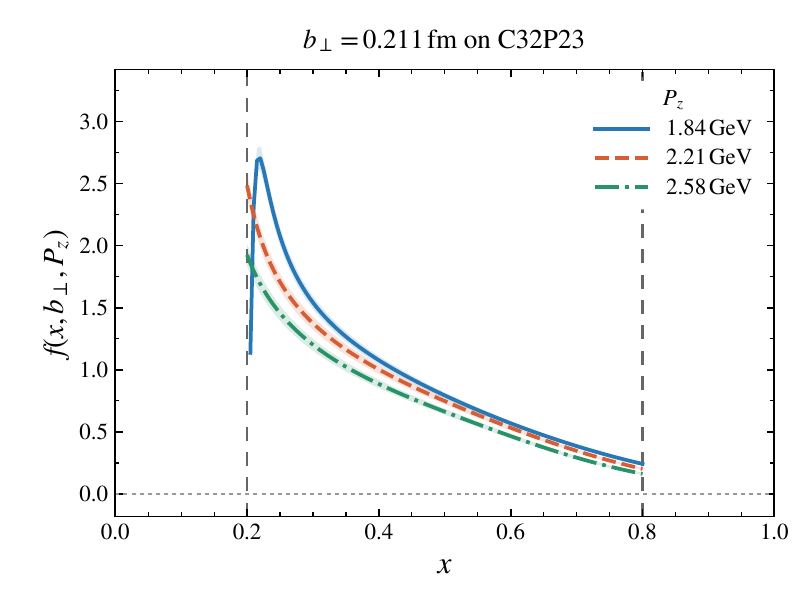}
    \includegraphics[width=0.32\linewidth]{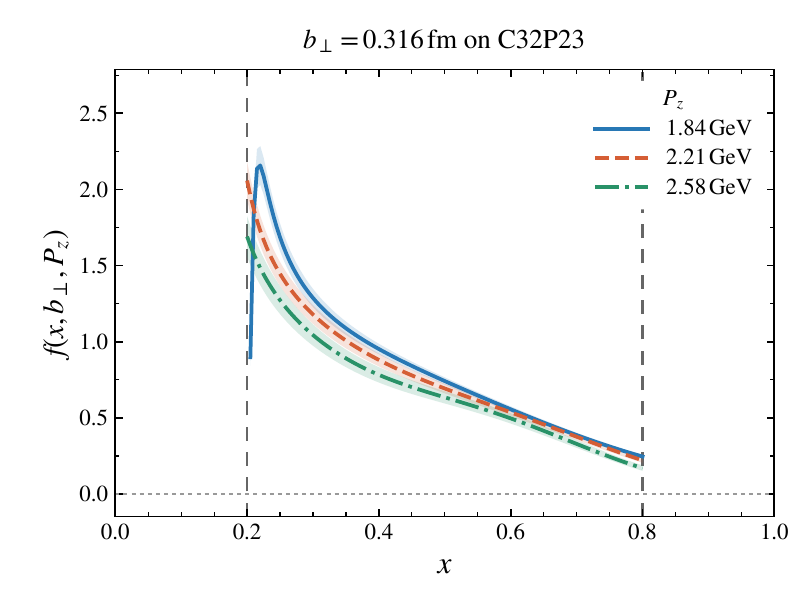}
    \includegraphics[width=0.32\linewidth]{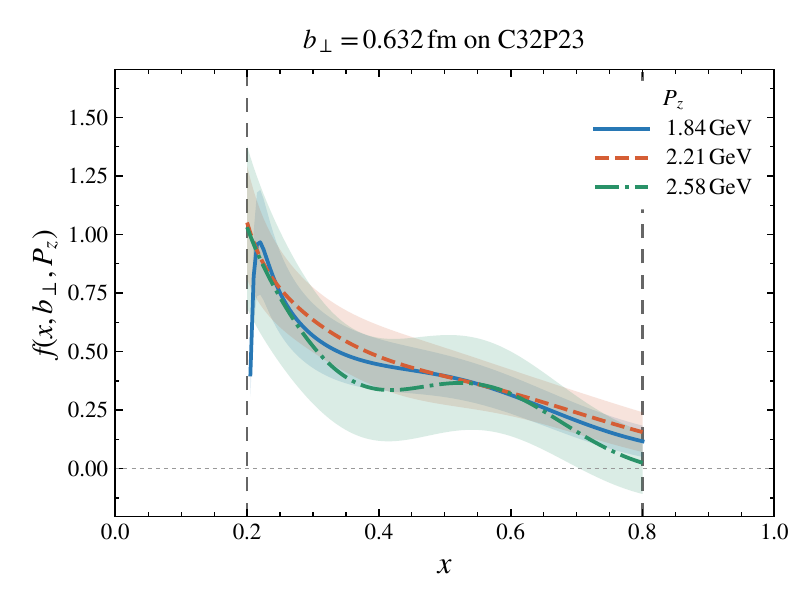}
    \includegraphics[width=0.32\linewidth]{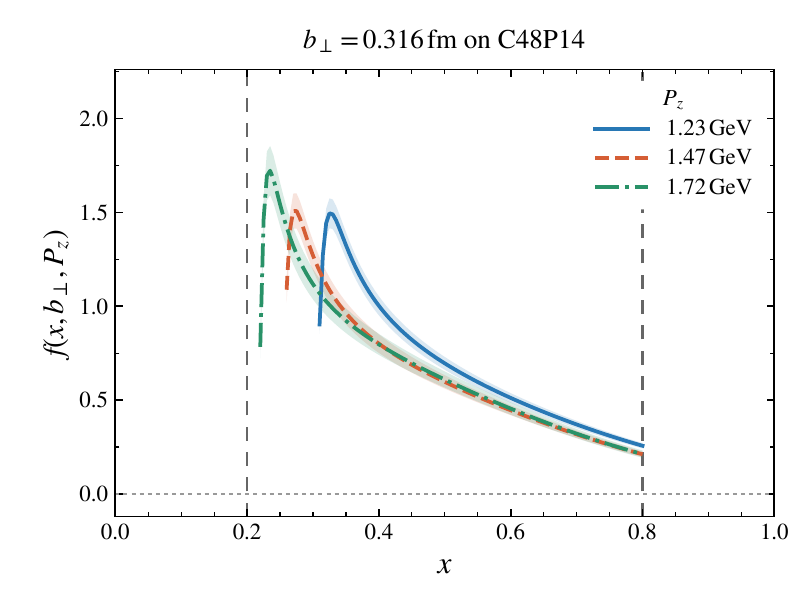}
    \includegraphics[width=0.32\linewidth]{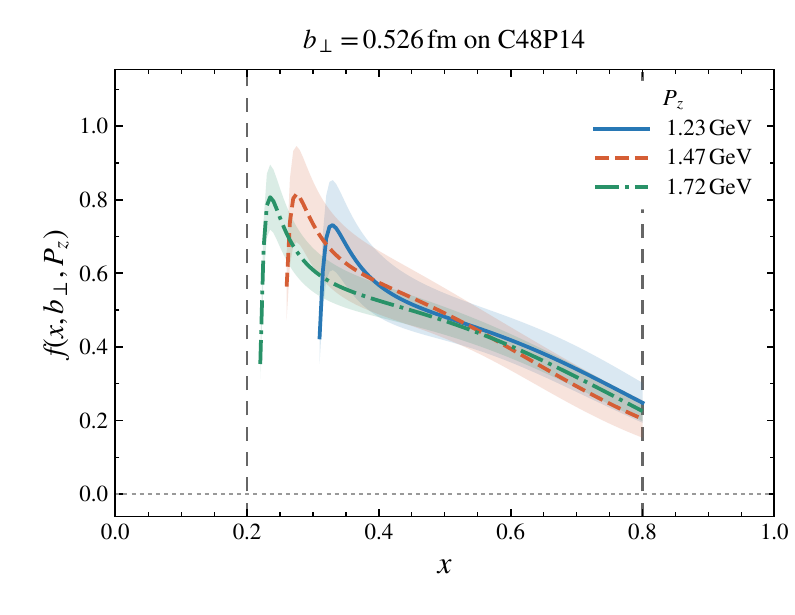}
    \includegraphics[width=0.32\linewidth]{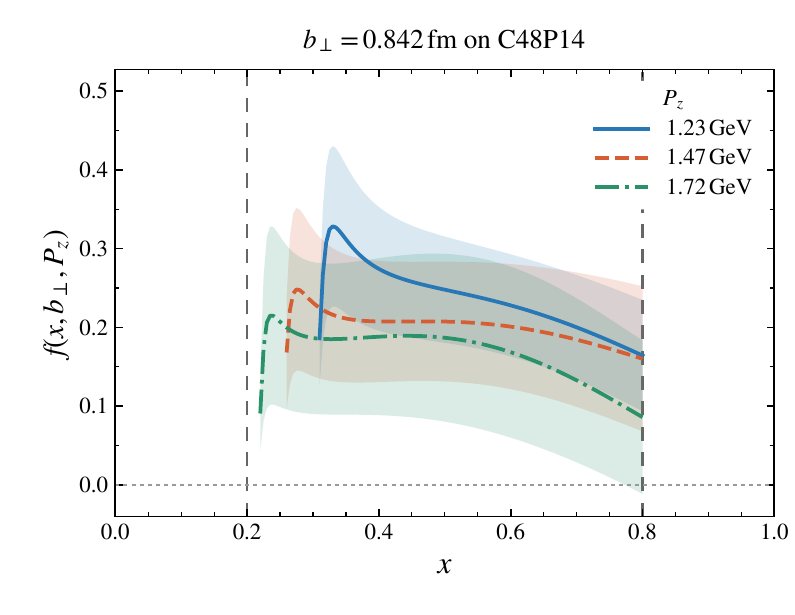}
    \caption{Matched light-cone TMDPDFs in the positive-$x$ region at different transverse separations and nucleon momenta. From top to bottom, the rows correspond to G36P29, F32P30, C32P29, C32P23, and C48P14. Colors distinguish nucleon momenta, and bands indicate uncertainties.}
\label{fig:light-cone-tmdpdf}
\end{figure}

\begin{figure}
    \centering
    \includegraphics[width=0.32\linewidth]{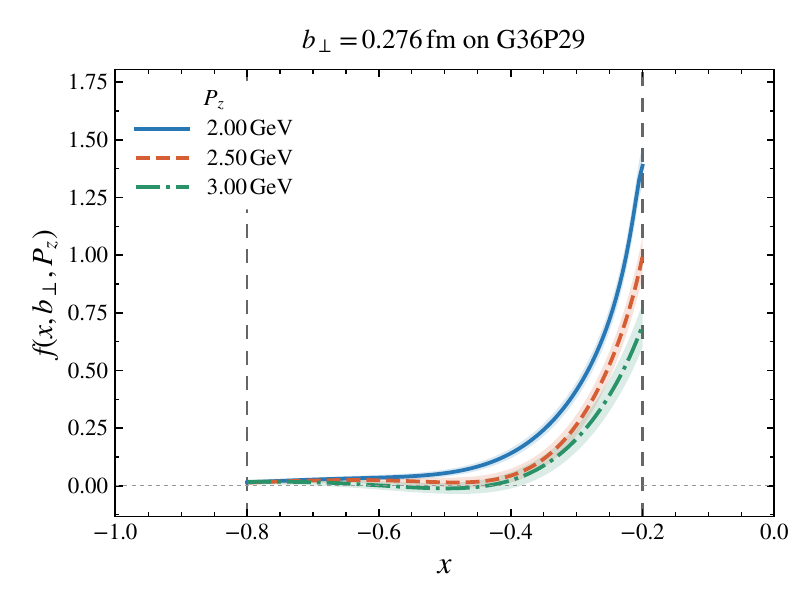}
    \includegraphics[width=0.32\linewidth]{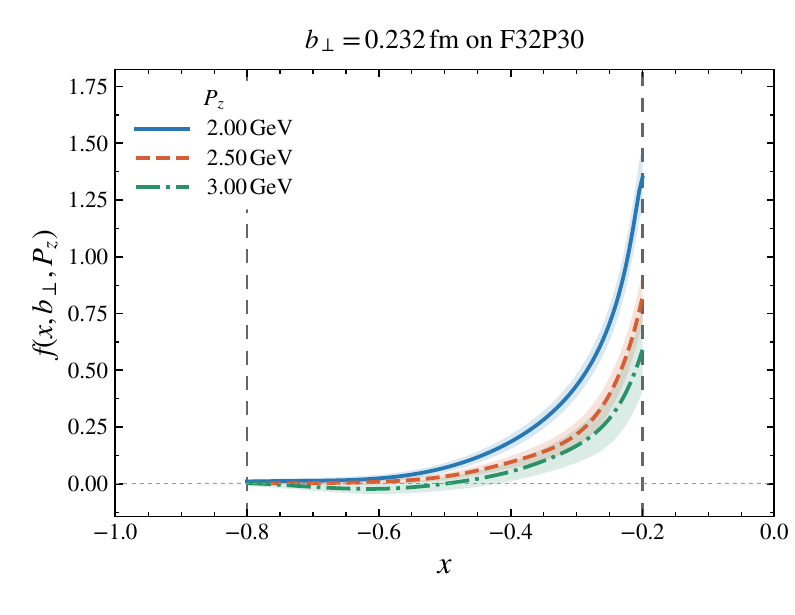}
    \includegraphics[width=0.32\linewidth]{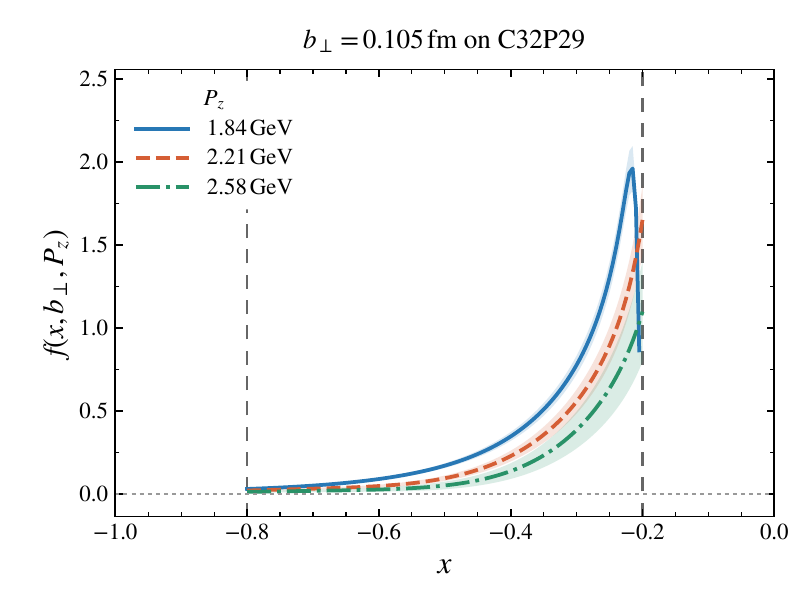}
    \caption{Matched light-cone TMDPDFs in the negative-$x$ region for G36P29, F32P30, and C32P29 (left to right). Colors distinguish nucleon momenta, and bands indicate uncertainties.}
\label{fig:light-cone-tmdpdf-neg}
\end{figure}

Representative results are shown in Figs.~\ref{fig:light-cone-tmdpdf} and \ref{fig:light-cone-tmdpdf-neg}. In the positive-$x$ region, the distributions generally decrease with increasing $x$ and are suppressed at larger $b_\perp$. Results obtained at different nucleon momenta are broadly consistent in parts of the intermediate-$x$ region, although noticeable momentum dependence remains, particularly at smaller $x$ and larger transverse separations. Similar momentum dependence is observed in the negative-$x$ distributions. Since the LaMET power corrections become enhanced at small $|x|$, we restrict the analysis to the region where the large-momentum expansion remains under control. The remaining finite-momentum effects, together with the lattice-spacing and pion-mass dependence, are addressed through the joint extrapolation discussed below.

\subsubsection{Extrapolation to physical limits}
\label{sec:physical-limits}

We combine the matched TMDPDFs from the five ensembles at common physical values of $(x,b_\perp)$, with $\mu=2\,\mathrm{GeV}$ and $\zeta=4\,\mathrm{GeV}^2$. At each $(x,b_\perp)$, we perform a joint fit of the lattice-spacing, pion-mass, and nucleon-momentum dependence using
\begin{equation}
f_{\mathrm{lat}}(x,b_\perp;a,m_\pi,P^z)
=f_{\mathrm{phys}}(x,b_\perp)
+\frac{A(x,b_\perp)}{(P^z)^2}
+B(x,b_\perp)a^2
+C(x,b_\perp)\bigl(m_\pi^2-m_{\pi,\mathrm{phys}}^2\bigr).
\label{eq:physical-limit-extrapolation}
\end{equation}
Here $A$, $B$, and $C$ describe the finite-momentum, discretization, and pion-mass corrections, respectively. The $1/(P^z)^2$ term accounts for the leading finite-momentum correction in the LaMET expansion~\cite{Ji:2013dva,Ji:2020ect}. We apply the same fit form to the quark and antiquark distributions, with the negative-$x$ region related to the antiquark distribution by $f_1^{u-d}(-x,b_\perp)=-f_1^{\bar u-\bar d}(x,b_\perp)$ for $x>0$. The fitted intercept $f_{\mathrm{phys}}$ gives the TMDPDF in the continuum, physical-pion-mass, and infinite-momentum limits.

\begin{figure}
\centering
\includegraphics[width=0.9\linewidth]{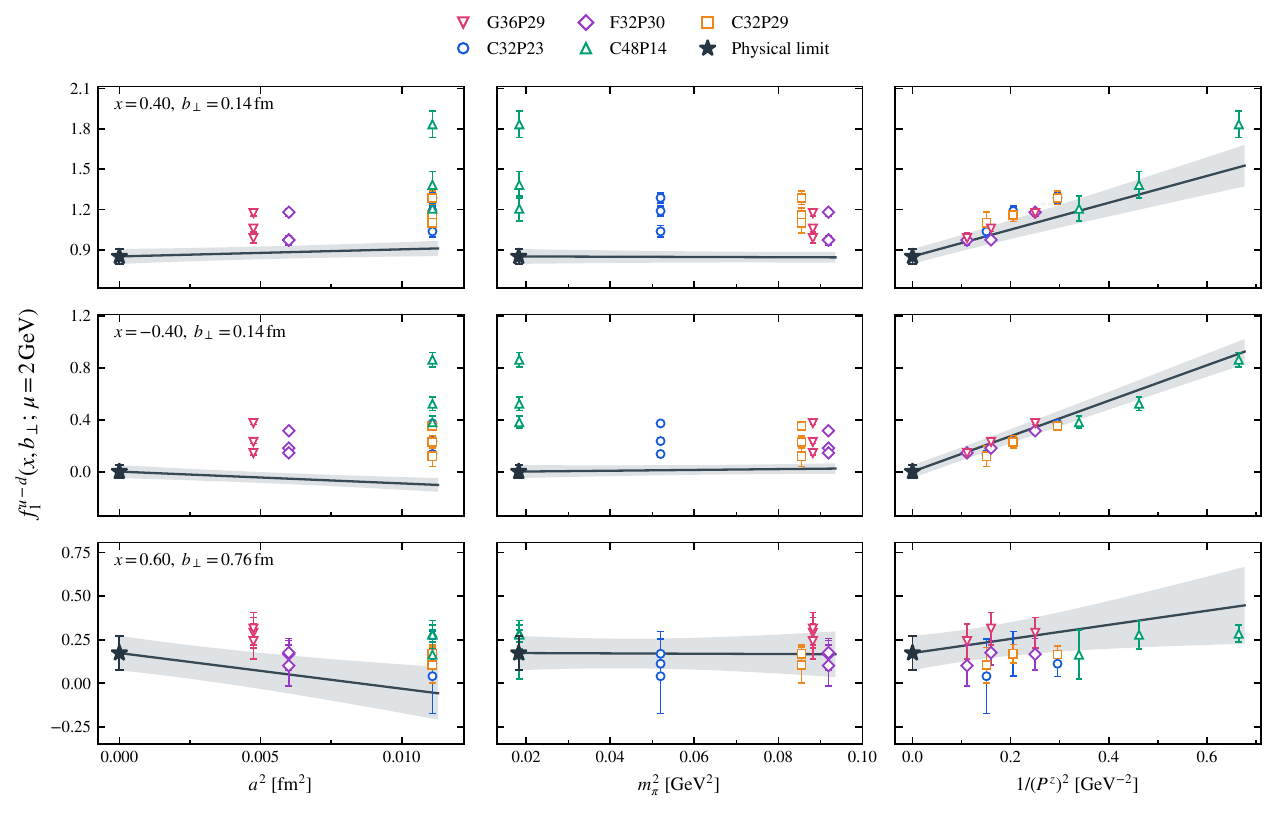}
\caption{Joint extrapolation of the TMDPDFs to the physical limits. Columns show the dependence on $a^2$, $m_\pi^2$, and $1/(P^z)^2$, while rows correspond to $(x,b_\perp/\mathrm{fm})=(0.40,0.14)$, $(-0.40,0.14)$, and $(0.60,0.76)$. Symbols denote the unshifted lattice results. Curves and bands show slices of the joint fit with the other two variables fixed at their physical limits. Stars mark the extrapolated results. The negative-$x$ distribution is the negative of the corresponding antiquark TMDPDF.}
\label{fig:physical-limits}
\end{figure}

To examine the dependence on each extrapolation variable, Fig.~\ref{fig:physical-limits} shows three slices of the joint fit, with the other two variables fixed at their physical limits:
\begin{align}
f_a(a^2)&=f_{\mathrm{phys}}+Ba^2,\\
f_m(m_\pi^2)&=f_{\mathrm{phys}}+C(m_\pi^2-m_{\pi,\mathrm{phys}}^2),\\
f_P\bigl(1/(P^z)^2\bigr)&=f_{\mathrm{phys}}+\frac{A}{(P^z)^2}.
\label{eq:physical-limit-slices}
\end{align}
The lattice data are shown at their simulated parameters, without shifting them to the physical limits of the other variables. Consequently, the data points need not lie directly on the displayed curves, which represent different slices of the same joint fit.

The momentum dependence is the most pronounced in the examples at $b_\perp=0.14\,\mathrm{fm}$, while the lattice-spacing and pion-mass corrections are relatively small over the simulated ranges. At $b_\perp=0.76\,\mathrm{fm}$, the larger statistical uncertainties allow a stronger lattice-spacing dependence, which is retained in the joint fit. We examine the stability of the physical-limit results under variations of the extrapolation procedure in Sec.~\ref{sec:Systematic-uncertainty}.

\subsubsection{Estimation of systematic uncertainties}
\label{sec:Systematic-uncertainty}

We estimate the systematic uncertainties by varying the physical-limit extrapolation and the large-$\lambda$ reconstruction. Taking the standard analysis as the reference, we calculate the change in the physical-limit TMDPDF for each variation $v$,
\begin{equation}
\Delta_v(x,b_\perp)
=\left|f_v(x,b_\perp;\mu,\zeta)
-f_{\rm ref}(x,b_\perp;\mu,\zeta)\right|,
\label{eq:systematic-shift}
\end{equation}
where all results are evaluated at the same $(x,b_\perp)$ and at $\mu=2\,\mathrm{GeV}$ and $\zeta=4\,\mathrm{GeV}^2$.

The variations considered in our analysis are summarized in Table~\ref{tab:systematic-uncertainties}. We examine the discretization and finite-momentum effects by modifying the joint extrapolation ansatz and momentum selection. We also compare the physical-limit results with those obtained from individual ensembles after extrapolation to infinite momentum. Since these ensembles retain finite lattice spacings and, in some cases, unphysical pion masses, such comparisons probe the overall stability of the extrapolation rather than isolating a single correction. The uncertainty from the large-$\lambda$ reconstruction is estimated by shifting the lower boundary of the fit window by $\pm a$ and repeating the extraction~\cite{Ji:2020ect,Ji:2020brr}.

\begin{table}[htbp]
\centering
\caption{Variations used to estimate the systematic uncertainties in the TMDPDF extraction.}
\label{tab:systematic-uncertainties}
\renewcommand{\arraystretch}{1.25}
\begin{ruledtabular}
\begin{tabular}{ll}
\textbf{Source} & \textbf{Variation}\\
\parbox[t]{0.20\linewidth}{Discretization} &
\parbox[t]{0.72\linewidth}{Add an $(aP^z)^2$ term to the joint fit; compare with the C48P14 result extrapolated to $P^z\to\infty$.}\\[3pt]
\parbox[t]{0.20\linewidth}{Finite momentum} &
\parbox[t]{0.72\linewidth}{Omit the lowest momentum on each ensemble; compare with results at the largest available momentum without extrapolation to $P^z\to\infty$.}\\[3pt]
\parbox[t]{0.20\linewidth}{Pion mass / extrapolation} &
\parbox[t]{0.72\linewidth}{Compare with the G36P29 result extrapolated to $P^z\to\infty$, retaining its finite lattice spacing and pion mass.}\\[3pt]
\parbox[t]{0.20\linewidth}{Large-$\lambda$ continuation} &
\parbox[t]{0.72\linewidth}{Shift the lower boundary of the long-distance fit window by $\pm a$ and repeat the extraction.}\\
\end{tabular}
\end{ruledtabular}
\end{table}

For each source $s$, we take the largest deviation among its variations, $\Delta_s=\max_{v\in s}\Delta_v$. These contributions are added in quadrature with the statistical uncertainty to obtain
\begin{equation}
\sigma_{\rm tot}^2(x,b_\perp)
=\sigma_{\rm stat}^2(x,b_\perp)
+\sum_s\Delta_s^2(x,b_\perp).
\label{eq:total-uncertainty}
\end{equation}
where the statistical uncertainty includes the correlated bootstrap propagation of the intrinsic soft function and Collins--Soper kernel.

\begin{figure}[htbp]
\centering
\includegraphics[width=0.95\linewidth]{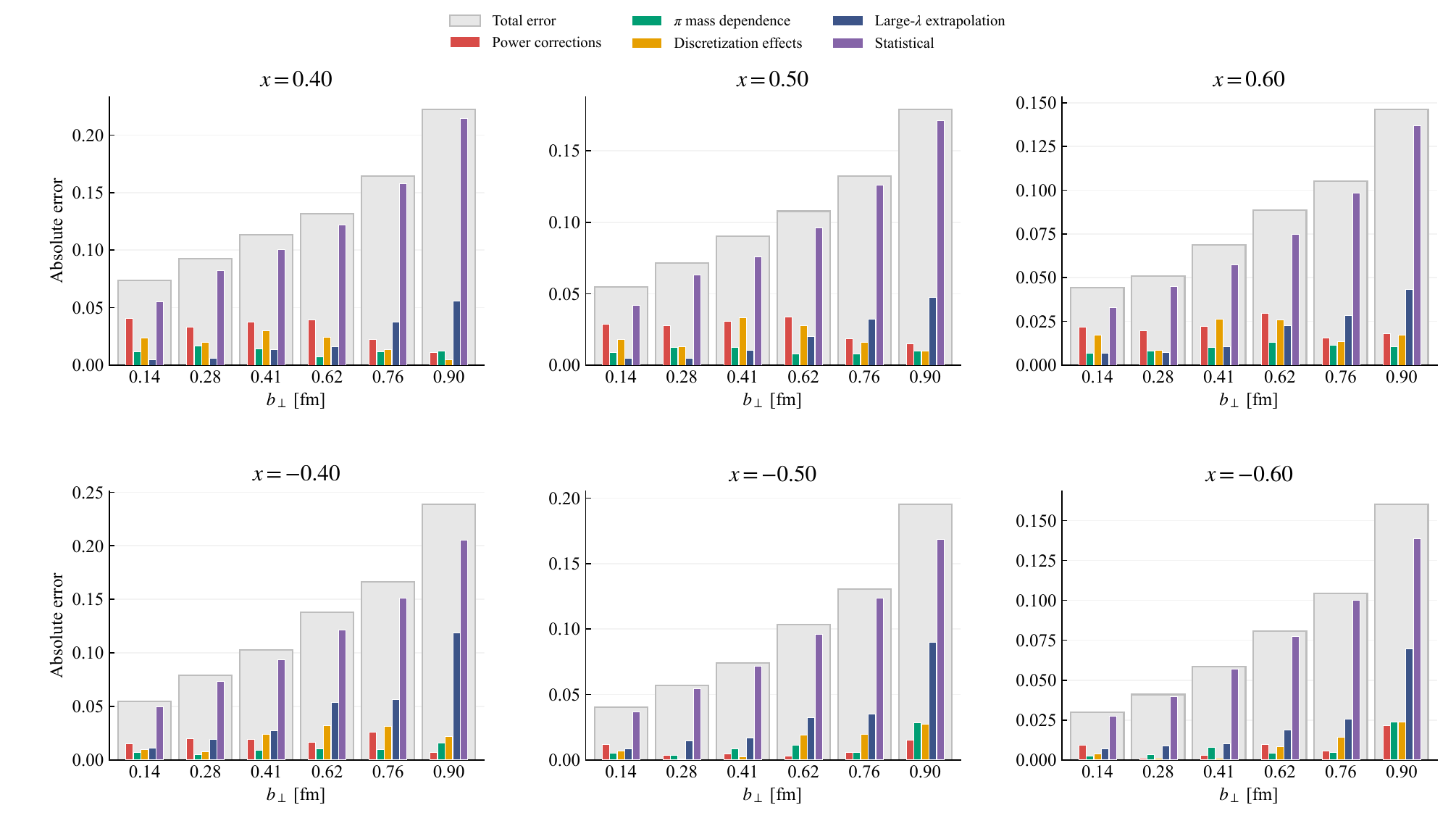}
\caption{Statistical and systematic uncertainties of the TMDPDFs as functions of $b_\perp$. Columns correspond to $|x|=0.4$, $0.5$, and $0.6$, with positive-$x$ results in the upper panels and negative-$x$ results in the lower panels. Colored bars show individual contributions, and gray bars denote the total uncertainty.}
\label{fig:systematic-contributions}
\end{figure}

The individual uncertainty contributions are shown in Fig.~\ref{fig:systematic-contributions}. Statistical uncertainties dominate in many cases, particularly at larger $b_\perp$. Finite-momentum effects contribute noticeably at smaller transverse separations, while the uncertainty from the large-$\lambda$ continuation becomes more important as the coordinate-space signal deteriorates. The antiquark distributions have larger relative uncertainties and remain primarily limited by statistics.

\FloatBarrier

\subsection{Phenomenological analysis}
\label{sec:phenomenology}

\subsubsection{Collinear matching and transverse parametrization}
\label{sec:lattice-tmd-fit}

To calculate the lepton--jet cross sections, we construct continuous representations of the lattice-determined TMDPDFs in $(x,b_\perp)$. We consider the two isovector channels $\chi=u-d$ and $\bar u-\bar d$, with $b_\perp=|\boldsymbol b_\perp|$, at the reference scales $\mu_0=\sqrt{\zeta_0}=2\,\mathrm{GeV}$. The antiquark distribution is related to the negative-$x$ region by $f_1^{\bar u-\bar d}(x,b_\perp)=-f_1^{u-d}(-x,b_\perp)$ for $x>0$.

Following the treatment of perturbative matching and nonperturbative transverse dependence in global TMD analyses~\cite{Bertone:2019nxa,Moos:2023yfa,Moos:2025sal}, we parametrize the physical-limit TMDPDFs as
\begin{equation}
\begin{aligned}
f_1^\chi(x,b_\perp;\mu_0,\zeta_0) ={}&U_{\mathrm{m}\to0}(b_\perp) F_{\rm NP}^\chi(x,b_\perp) \int_x^1\frac{d\xi}{\xi}\, C_{\rm NS} (\xi,b_{\perp,\mathrm{eff}};\mu_{\mathrm m},\zeta_{\mathrm m})
f_\chi^{\rm lat}(x/\xi;\mu_{\mathrm m}).
\end{aligned}
\label{eq:tmd-parameterization}
\end{equation}
Here $f_\chi^{\rm lat}$ denotes the collinear isovector PDFs from the updated MSULat20 analysis~\cite{Lin:2020fsj,Ji:2026pen}, which are used as external inputs. The factor $U_{\mathrm{m}\to0}$ evolves the matched distribution from $(\mu_{\mathrm m},\zeta_{\mathrm m})$ to the reference scales $(\mu_0,\zeta_0)$, as described in Sec.~\ref{sec:phenomenological-evolution}.

The gluon contributions cancel in the flavor-nonsinglet combinations. The one-loop matching coefficient is~\cite{Echevarria:2016scs}
\begin{equation}
\begin{aligned}
C_{\rm NS}(\xi,b_\perp;\mu,\zeta) ={}&\delta(1-\xi) +\frac{\alpha_s(\mu)C_F}{4\pi} \Biggl\{ -2L_\perp \left[ 2\left(\frac{1}{1-\xi}\right)_{\!+}-1-\xi \right] +2(1-\xi) \\[-2pt] 
&\hspace{14mm} +\delta(1-\xi) \left[ -L_\perp^2 +2L_\perp\ln\frac{\mu^2}{\zeta}
-\frac{\pi^2}{6} \right] \Biggr\}
+\mathcal O(\alpha_s^2), \\
L_\perp ={}&\ln\frac{\mu^2b_\perp^2}{b_0^2}, \qquad 
b_0=2e^{-\gamma_E}, \qquad C_F=\frac43.
\end{aligned}
\label{eq:tmd-nonsinglet-matching}
\end{equation}
We evolve the collinear PDFs using the leading-order nonsinglet DGLAP equation and choose the matching scales
\begin{equation}
\mu_{\mathrm m}(b_\perp)
=\sqrt{\left(\frac{b_0}{b_\perp}\right)^2+\mu_0^2},
\qquad
b_{\perp,\mathrm{eff}}=\frac{b_0}{\mu_{\mathrm m}},
\qquad
\zeta_{\mathrm m}=\mu_{\mathrm m}^2.
\label{eq:tmd-matching-scales}
\end{equation}
With this choice, the logarithmic terms in the matching coefficient vanish, and the convolution reduces to
\begin{equation}
\begin{aligned}
(C_{\rm NS}\otimes f_\chi^{\rm lat})(x) ={}& \left[
1-\frac{\alpha_s(\mu_{\mathrm m})C_F}{4\pi} \frac{\pi^2}{6}
\right] f_\chi^{\rm lat}(x;\mu_{\mathrm m}) +\frac{\alpha_s(\mu_{\mathrm m})C_F}{2\pi} \int_x^1\frac{d\xi}{\xi}\, (1-\xi)f_\chi^{\rm lat}(x/\xi;\mu_{\mathrm m}).
\end{aligned}
\label{eq:tmd-canonical-convolution}
\end{equation}

For the nonperturbative transverse dependence, we adopt a parametrization inspired by ART25~\cite{Moos:2025sal},
\begin{equation}
F_{\rm NP}^\chi(x,b_\perp) = \frac{1+\kappa_\chi b_\perp^2(1-x)^\eta} {\cosh\!\left\{ b_\perp\left[ \lambda_1(1-x)^{\lambda_3}+\lambda_2x \right] \right\}}.
\label{eq:tmd-transverse-profile}
\end{equation}
The parameters $\lambda_1$, $\lambda_2$, $\lambda_3$, and $\eta$ are common to the quark and antiquark channels, while $\kappa_{u-d}\equiv\kappa_q$ and $\kappa_{\bar u-\bar d}\equiv\kappa_{\bar q}$ are determined independently. The parametrization thus contains six parameters and satisfies $F_{\rm NP}^\chi(x,b_\perp)\to1$ as $b_\perp\to0$, preserving the perturbative small-$b_\perp$ limit. Transverse distances in the parametrization are expressed in $\mathrm{GeV}^{-1}$, with $\hbar c=0.19732698\,\mathrm{GeV\,fm}$ used for conversion.

\begin{figure}[htbp]
\centering
\includegraphics[width=0.98\linewidth]{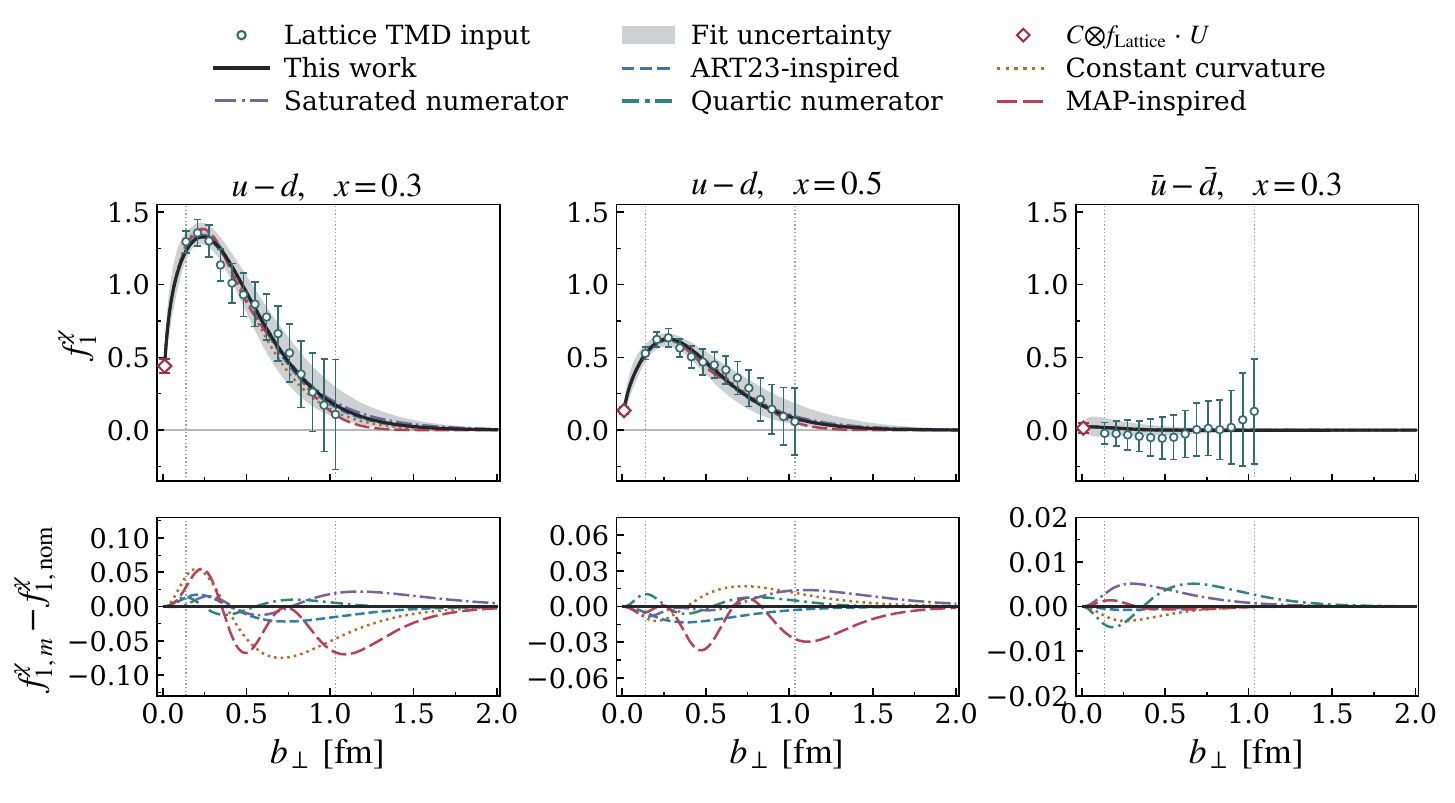}
\caption{Fits to the lattice TMDPDFs and comparisons with alternative transverse parametrizations at $\mu_0=\sqrt{\zeta_0}=2\,\mathrm{GeV}$. From left to right, the columns show $u-d$ at $x=0.30$ and $0.50$, and $\bar u-\bar d$ at $x=0.30$. Error bars denote the lattice uncertainties, while bands show the pointwise 16th--84th percentile intervals. Open red diamonds represent the small-$b_\perp$ matching results obtained from the MSULat20 collinear PDFs~\cite{Lin:2020fsj,Ji:2026pen}. The lower panels show the differences between each alternative parametrization and the nominal fit.}
\label{fig:phenomenological-fit}
\end{figure}

We fit the two TMDPDF channels together with the Collins--Soper kernel using seven parameters in total, as detailed in Sec.~\ref{sec:phenomenological-evolution}. The lattice inputs and their kinematic coverage are listed in Table~\ref{tab:phenomenology-lattice-inputs}. The fitted distributions provide the continuous $x$ and $b_\perp$ dependence needed for the lepton--jet calculation, including transverse separations outside the lattice range. Representative fits and comparisons with alternative transverse parametrizations are shown in Fig.~\ref{fig:phenomenological-fit}.

\begin{table}[htbp]
\centering
\caption{Lattice inputs for the joint fit of the Collins--Soper kernel and the isovector quark and antiquark TMDPDFs.}
\label{tab:phenomenology-lattice-inputs}
\begin{ruledtabular}
\begin{tabular}{lccc}
Fitted quantity
& Number of points
& $b_\perp\,[\mathrm{fm}]$
& $x$ range
\\
Collins--Soper kernel $K$
& $N_{b_\perp} = 18$
& $0.1556$--$1.0374$
& ---
\\
$u-d$ TMDPDF
& $N_{b_\perp}\times N_x = 14\times121=1694$
& $0.1378$--$1.0335$
& $0.20$--$0.80$
\\
$\bar u-\bar d$ TMDPDF
& $N_{b_\perp}\times N_x = 14\times121=1694$
& $0.1378$--$1.0335$
& $0.20$--$0.80$
\\
\end{tabular}
\end{ruledtabular}
\end{table}

\subsubsection{Collins--Soper kernel and scale evolution}
\label{sec:phenomenological-evolution}

We parametrize the Collins--Soper kernel following the convention $K=-2\mathcal D$~\cite{Collins:1984kg,Bertone:2019nxa,Scimemi:2018xaf},
\begin{align}
K(b_\perp;\mu)
&=-2\int_{b_0/b_{\perp,*}}^\mu
\frac{d\mu'}{\mu'}\,
\frac{\alpha_s(\mu')C_F}{\pi}
-2c_0b_\perp b_{\perp,*},
\label{eq:csk-parameterization}\\
b_{\perp,*}
&=\frac{b_\perp}{\sqrt{1+(b_\perp/B_{\rm NP})^2}},
\qquad
B_{\rm NP}=1.5\,\mathrm{GeV}^{-1}.
\label{eq:csk-bstar}
\end{align}
We fit the kernel and the two isovector TMDPDFs using a common set of seven parameters,
\begin{equation*}
\boldsymbol\theta
=
(c_0,\lambda_1,\lambda_2,\lambda_3,\kappa_q,\kappa_{\bar q},\eta).
\end{equation*}
The fit includes all 18 physical-limit CS-kernel points from Ref.~\cite{Tan:2025ofx}, together with the TMDPDF data listed in Table~\ref{tab:phenomenology-lattice-inputs}. The parameter $c_0$ enters both the kernel and the TMD evolution, introducing correlations between the kernel and the transverse-profile parameters. We distinguish the effective separation $b_{\perp,\mathrm{eff}}$ used in the perturbative matching from the $b_{\perp,*}$ prescription adopted for the CS kernel. The resulting TMDPDFs remain functions of the physical transverse separation $b_\perp$.

The evolution factor $U_{\mathrm{m}\to0}$ in Eq.~\eqref{eq:tmd-parameterization}, which connects the matching scales to the reference scales, is given by~\cite{Scimemi:2018xaf}
\begin{equation}
\begin{aligned}
\ln U_{\mathrm{m}\to0}(b_\perp)
={}&
K(b_\perp;\mu_{\mathrm m})
\ln\frac{\mu_0}{\mu_{\mathrm m}}
+\int_{\mu_{\mathrm m}}^{\mu_0}
\frac{d\mu'}{\mu'}\,
\frac{\alpha_s(\mu')C_F}{\pi}
\left[
\ln\frac{\mu'^2}{\mu_0^2}+\frac32
\right].
\end{aligned}
\label{eq:tmd-matching-evolution}
\end{equation}
For the lepton--jet calculation, we further evolve the TMDPDFs from $(\mu_0,\mu_0^2)$ to $(Q,Q^2)$,
\begin{equation}
\begin{aligned}
f_1^\chi(x,b_\perp;Q,Q^2)
={}&
f_1^\chi(x,b_\perp;\mu_0,\mu_0^2)
\exp\Biggl\{
K(b_\perp;\mu_0)\ln\frac{Q}{\mu_0}
+\int_{\mu_0}^{Q}
\frac{d\mu'}{\mu'}\,
\frac{\alpha_s(\mu')C_F}{\pi}
\left[
\ln\frac{\mu'^2}{Q^2}+\frac32
\right]
\Biggr\}.
\end{aligned}
\label{eq:lattice-tmd-evolution}
\end{equation}
Both steps use the same CS kernel and one-loop anomalous dimensions.

\begin{figure}[htbp]
\centering
\includegraphics[width=0.50\linewidth]
{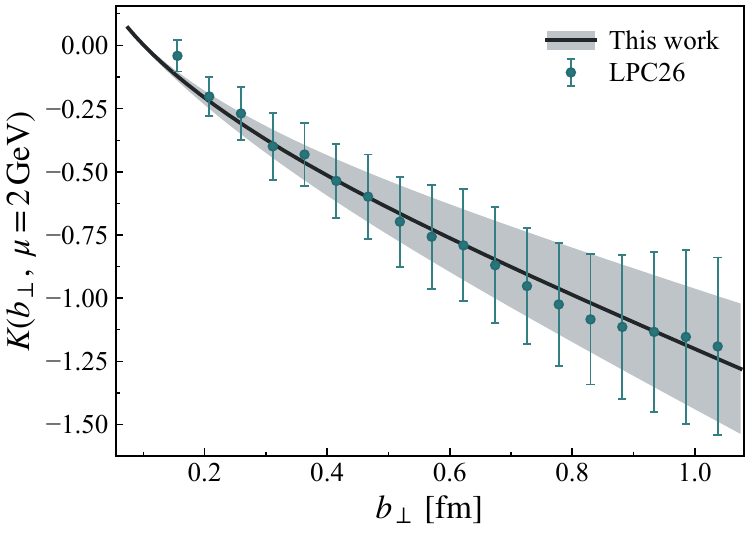}
\includegraphics[width=0.43\linewidth]
{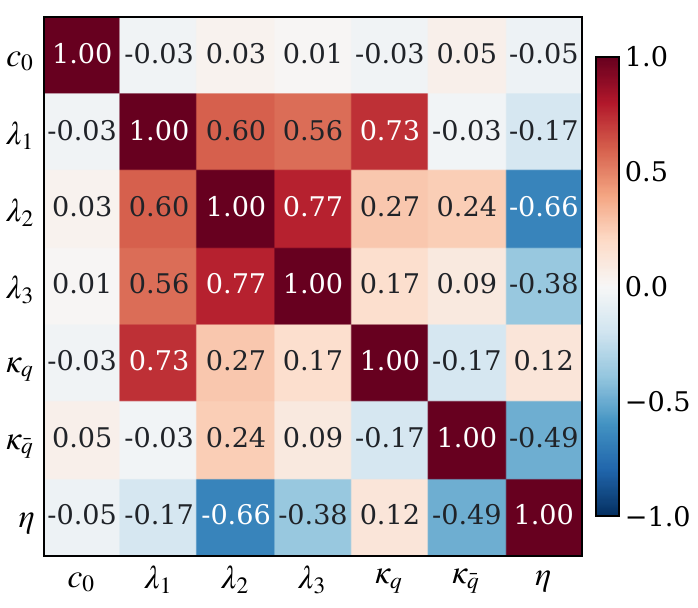}
\caption{Left panel: Fit to the physical-limit CS kernel of Ref.~\cite{Tan:2025ofx} at $\mu=2\,\mathrm{GeV}$. The gray band indicates the fit uncertainty. Right panel: Pearson correlation matrix of the seven parameters listed in Table~\ref{tab:tmd-parameters}.}
\label{fig:parameter-correlations}
\end{figure}

The correlations among the seven parameters are retained in the joint parameter samples. In each sample, the same value of $c_0$ is used in the CS kernel and both evolution steps, and the resulting TMDPDFs are propagated to the lepton--jet cross sections. The fitted parameters and their uncertainties are listed in Table~\ref{tab:tmd-parameters}. Fig.~\ref{fig:parameter-correlations} shows the fitted CS kernel and the corresponding parameter correlation matrix.

\begin{table}[htbp]
\centering
\caption{Parameters of the joint CS-kernel and TMDPDF fit. The upper and lower errors correspond to the 84th and 16th percentiles of the parameter samples relative to the best-fit values.}
\label{tab:tmd-parameters}
\begin{ruledtabular}
\begin{tabular}{ccccccc}
$c_0\,[\mathrm{GeV}^2]$
& $\lambda_1\,[\mathrm{GeV}]$
& $\lambda_2\,[\mathrm{GeV}]$
& $\lambda_3$
& $\kappa_q\,[\mathrm{GeV}^2]$
& $\kappa_{\bar q}\,[\mathrm{GeV}^2]$
& $\eta$
\\
$0.0653^{+0.0172}_{-0.0175}$
& $1.23^{+0.46}_{-0.21}$
& $1.62^{+0.47}_{-1.00}$
& $1.83^{+0.86}_{-0.96}$
& $0.65^{+0.64}_{-0.27}$
& $-0.107^{+0.253}_{-0.419}$
& $-1.04^{+0.98}_{-0.44}$
\\
\end{tabular}
\end{ruledtabular}
\end{table}

\subsubsection{Perturbative accuracy and scale choices for lepton--jet production}
\label{sec:lab-perturbative-accuracy}

We calculate the lepton--jet cross section using the DIS hard function $H_{\rm DIS}$ and the soft-subtracted quark TMD jet function $\mathcal J_q$ defined with the winner-take-all (WTA) axis~\cite{Gutierrez-Reyes:2019vbx,Fang:2024auf}. The hard function, jet-function boundary condition, running coupling, and cusp and noncusp anomalous dimensions are evaluated at one-loop accuracy. For the lattice-based prediction, we evolve the TMDPDFs and jet function using the Collins--Soper kernel in Eq.~\eqref{eq:csk-parameterization}, with the final scales chosen as
\begin{equation}
\mu=Q,
\qquad
\zeta_F=\zeta_J=Q^2,
\qquad
\zeta_F\zeta_J=Q^4.
\label{eq:lab-canonical-scales}
\end{equation}
The perturbative accuracy of this cross-section calculation is distinct from the NNLO LaMET matching used in the lattice extraction of the TMDPDFs.

For predictions based on global extractions, we use the corresponding TMDPDFs and their associated CS kernels, with the same kernel applied to the evolution of the jet function. The differences among the predictions therefore reflect both the TMDPDF inputs and their rapidity evolution. We use a perturbative boundary condition for the jet function and neglect additional nonperturbative jet corrections.


\subsubsection{Laboratory-frame lepton--jet angular distribution}
\label{sec:lab-jet-sidis}

We consider lepton--jet production,
$eN\to e'+\mathrm{jet}+X$, in the one-photon-exchange approximation and calculate the proton--neutron cross-section difference $\Delta\sigma=\sigma(ep)-\sigma(en)$ for free nucleon targets in the isospin limit. Jets are reconstructed with the $k_T$ algorithm and a winner-take-all (WTA) axis. In the laboratory frame, we define the azimuthal decorrelation angle as
\begin{equation}
\delta\phi=\pi-\Delta\phi_{eJ},
\qquad
0\leq\Delta\phi_{eJ}\leq\pi,
\qquad
|k_{\rm out}|\simeq p_T\delta\phi,
\label{eq:lab-acoplanarity}
\end{equation}
where $\Delta\phi_{eJ}$ is the azimuthal separation between the scattered electron and the jet, and $k_{\rm out}$ is the signed out-of-plane momentum imbalance. The last relation holds in the nearly back-to-back limit, $\delta\phi\ll1$~\cite{Fang:2024auf}.

For electron and proton beam energies $E_e=18\,\mathrm{GeV}$ and $E_p=275\,\mathrm{GeV}$, respectively, we use the Born-level relations
\begin{equation}
s=4E_eE_p,
\qquad
y=\frac{Q^2}{xs},
\qquad
p_T=Q\sqrt{1-y},
\qquad
Y_J=\ln\frac{p_T}{2E_e y}.
\label{eq:lab-born-mapping}
\end{equation}
The cross section is integrated over the fiducial region $\Omega$,
\begin{equation}
\begin{gathered}
0.2<x<0.8,
\qquad
0.01<y<0.20,
\qquad
15<Q<40\,\mathrm{GeV},
\\
p_{T,J}>15\,\mathrm{GeV},
\qquad
1<Y_J<2.5,
\end{gathered}
\label{eq:lab-cuts}
\end{equation}
where $p_{T,J}=p_T$ at Born level. We restrict the angular range to $0\leq\delta\phi\leq\phi_m=0.05\,\mathrm{rad}$, corresponding to $p_T\delta\phi<2\,\mathrm{GeV}$ throughout the selected phase space. For $\delta\phi\ll R$ with a fixed jet radius $R=\mathcal O(1)$, the soft-subtracted WTA TMD jet function is independent of $R$ at one loop~\cite{Fang:2024auf}. We neglect finite-radius power corrections.

In the isospin limit, the proton--neutron difference isolates the charge-even isovector combination
\begin{equation}
F_{\rm IV}(x,b_\perp;\mu,\zeta)
=
f_1^{u-d}(x,b_\perp;\mu,\zeta)
+
f_1^{\bar u-\bar d}(x,b_\perp;\mu,\zeta),
\qquad
e_u^2-e_d^2=\frac13.
\label{eq:lab-isovector}
\end{equation}
For small transverse imbalance, we use the leading-power factorized expression~\cite{Fang:2024auf}
\begin{equation}
\begin{aligned}
S(\delta\phi)
\equiv\frac{d\Delta\sigma_{\rm fid}}{d\delta\phi}
={}&
\int_\Omega dx\,dQ^2\,
\mathcal B(x,Q^2)H_{\rm DIS}(Q,Q)\,
\frac{2p_T}{\pi}
\\
&\times\int_0^\infty db_\perp\,
\cos(b_\perp p_T\delta\phi)\,
F_{\rm IV}(x,b_\perp;Q,Q^2)
\mathcal J_q(b_\perp;Q,Q^2),
\end{aligned}
\label{eq:lab-jet-cross-section}
\end{equation}
with
\begin{equation}
\mathcal B(x,Q^2)
=
\frac{2\pi\alpha_{\rm em}^2}{Q^4}
\bigl[1+(1-y)^2\bigr](e_u^2-e_d^2).
\label{eq:lab-born-prefactor}
\end{equation}
The cosine transform follows from the one-dimensional Fourier projection of the out-of-plane momentum, with the factor $2p_T$ accounting for the Jacobian and the folding of positive and negative $k_{\rm out}$ into $\delta\phi\geq0$.

We consider both the absolute angular spectrum $S(\delta\phi)$ and its normalized distribution,
\begin{align}
\Delta\sigma_{\rm win}
&=\int_0^{\phi_m}d\delta\phi\,S(\delta\phi),
\label{eq:lab-fiducial}\\
P(\delta\phi)
&=\frac{S(\delta\phi)}{\Delta\sigma_{\rm win}},
\qquad
\int_0^{\phi_m}d\delta\phi\,P(\delta\phi)=1.
\label{eq:lab-normalized-shape}
\end{align}
For the nominal lattice-based parametrization, we obtain
\begin{equation}
\Delta\sigma_{\rm win}
=
23.71^{+3.88}_{-3.06}\,\mathrm{pb}.
\label{eq:lab-window-result}
\end{equation}
This result is obtained within the leading-power approximation for the specified fiducial region.


\subsubsection{Uncertainty estimation and model dependence of lepton--jet cross sections}
\label{sec:jet-uncertainty}

We propagate the joint fit uncertainties to the lepton--jet cross sections using the sampled parameter vectors $\boldsymbol\theta$. For each sample, the TMDPDFs and CS kernel are evaluated with the same parameter set throughout the matching, evolution, and Fourier transform. The resulting distributions determine the uncertainty bands shown in the figures. For the normalized angular spectrum, the normalization integral is calculated separately for each sample, preserving its correlation with the differential cross section.

To examine the dependence on the transverse parametrization, we repeat the TMDPDF fits using five alternative forms: an ART23-inspired parametrization~\cite{Moos:2023yfa}, constant curvature, saturated numerator, quartic numerator, and a MAP-inspired parametrization~\cite{Bacchetta:2024qre}. Their central results are compared with the nominal fit in Fig.~\ref{fig:phenomenological-fit}. These variations test the parametrization dependence of our lattice-based extraction and should not be confused with the independent global-fit results presented in the main text. We use the nominal parametrization for the central predictions, while the differences among the alternative forms are not included in the fit-uncertainty bands.

\subsubsection{Breit-frame lepton--jet transverse-momentum distribution}
\label{sec:breit-jet-sidis}

We also calculate the transverse-momentum distribution of jets in the current region of the Breit frame. Jets are reconstructed using the angular $k_T$ algorithm with winner-take-all (WTA) recombination, with the requirement $z_J>0.25$. The transverse momentum and jet energy fraction are defined as
\begin{equation}
q_T=\frac{|\boldsymbol P_{J\perp}|}{z_J},
\qquad
z_J=\frac{2E_J}{Q},
\label{eq:breit-jet-kinematics}
\end{equation}
where $\boldsymbol P_{J\perp}$ is measured relative to the virtual-photon direction and $E_J$ is the jet energy in the Breit frame. For $2q_T/Q\ll R$ and a fixed jet radius $R=\mathcal O(1)$, the WTA TMD jet function becomes proportional to $\delta(1-z_J)$ and is independent of $R$ at leading power~\cite{Gutierrez-Reyes:2019vbx}. Integrating over $z_J>0.25$ then gives the same soft-subtracted jet function $\mathcal J_q$ used in the laboratory-frame calculation.

For the proton--neutron cross-section difference $\Delta\sigma_B=\sigma(ep)-\sigma(en)$, the leading-power factorization formula, after integration over the jet azimuth, reads~\cite{Gutierrez-Reyes:2019vbx}
\begin{equation}
\begin{aligned}
\frac{\mathrm d\Delta\sigma_B}{\mathrm d q_T}
={}&
q_T\int_{\Omega_B}\mathrm d x\,\mathrm d Q^2\,
\mathcal B(x,Q^2)H_{\rm DIS}(Q,Q)
\\
&\times\int_0^\infty b_\perp\,\mathrm d b_\perp\,
J_0(b_\perp q_T)\,
F_{\rm IV}(x,b_\perp;Q,Q^2)\,
\mathcal J_q(b_\perp;Q,Q^2).
\end{aligned}
\label{eq:breit-jet-cross-section}
\end{equation}
Here $\mathcal B$, $H_{\rm DIS}$, and $\mathcal J_q$ are defined as in the laboratory-frame calculation, and $F_{\rm IV}=f_1^{u-d}+f_1^{\bar u-\bar d}$. For the lattice-based prediction, the TMDPDFs and jet function are evolved to $\mu=Q$ and $\zeta_F=\zeta_J=Q^2$ using the fitted CS kernel.

Unlike the laboratory-frame angular distribution, which measures one component of the transverse imbalance, the Breit-frame observable depends on its magnitude. The two-dimensional Fourier transform therefore gives the Bessel function $J_0(b_\perp q_T)$ and a phase-space factor $q_T$. Provided the transverse-momentum distribution remains finite at the origin, the spectrum vanishes as $q_T\to0$.

We use the same beam energies as in the laboratory-frame analysis, $E_e=18\,\mathrm{GeV}$ and $E_p=275\,\mathrm{GeV}$, and integrate over
\begin{equation}
0.2<x<0.8,
\qquad
0.01<y<0.20,
\qquad
15<Q<40\,\mathrm{GeV},
\label{eq:breit-dis-cuts}
\end{equation}
with $s=4E_eE_p$ and $y=Q^2/(xs)$. Together with the current-region jet selection and $z_J>0.25$, these cuts define the fiducial region $\Omega_B$.

\begin{figure}
    \centering
    \includegraphics[width=0.5\linewidth]{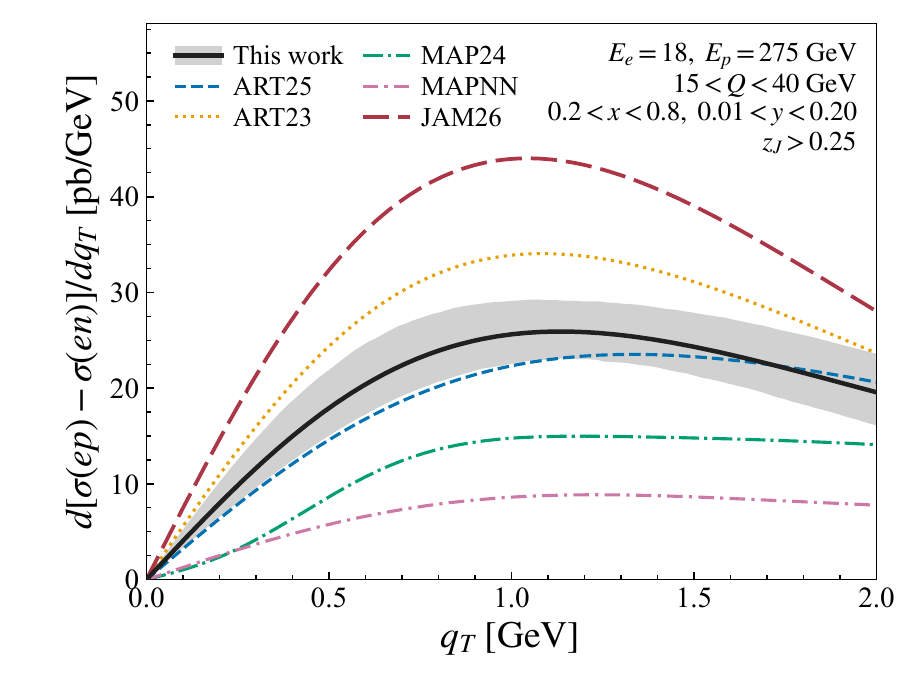}
    \caption{Proton--neutron lepton--jet cross-section difference in the Breit frame at $E_e=18\,\mathrm{GeV}$ and $E_p=275\,\mathrm{GeV}$. Jets are reconstructed with the angular $k_T$ algorithm and WTA recombination, with $z_J>0.25$. The DIS cuts are $0.2<x<0.8$, $0.01<y<0.20$, and $15<Q<40\,\mathrm{GeV}$.}
    \label{fig:breit-jet-spectrum}
\end{figure}

The resulting spectrum is shown in Fig.~\ref{fig:breit-jet-spectrum} for $0\leq q_T\leq2\,\mathrm{GeV}$. The central lattice-based prediction peaks at $q_T\simeq1.13\,\mathrm{GeV}$. As in the laboratory-frame calculation, we work at leading power in the small transverse imbalance and neglect finite-$q_T/Q$, finite-radius, and additional nonperturbative jet corrections.

\end{document}